\documentclass[11pt]{article}
\usepackage[a4paper,margin=2.5cm]{geometry}
\usepackage{amsmath,amssymb,amsthm,booktabs,array}
\usepackage[colorlinks=true,linkcolor=blue,citecolor=blue,urlcolor=blue]{hyperref}
\newtheorem{theorem}{Theorem}
\newtheorem{proposition}[theorem]{Proposition}
\newtheorem{lemma}[theorem]{Lemma}
\newtheorem{corollary}[theorem]{Corollary}
\theoremstyle{remark}
\newtheorem{remark}[theorem]{Remark}

\newcommand{\dd}{\mathrm{d}}
\newcommand{\w}{\mathrm{w}}
\newcommand{\re}{\operatorname{Re}}
\newcommand{\im}{\operatorname{Im}}
\newcommand{\wv}[1]{\langle #1\rangle_{\w}}
\newcommand{\tr}{\operatorname{tr}}
\newcommand{\Tr}{\operatorname{Tr}}
\newcommand{\Id}{\mathrm I}
\newcommand{\sgn}{\operatorname{sgn}}
\newcommand{\R}{\mathbb R}
\newcommand{\C}{\mathbb C}

\title{One Motion--Staticity Sphere:\\ Proper Time as a Conditional Mass Response\\[4pt]
\large real forms and their Gauss--Bonnet closure, oriented planes for spin,\\ response geometry without symmetry, and the limits of mass clocks}
\author{Mingyang Han}
\date{December 2026}

\begin{document}
\maketitle

\begin{abstract}
The motion--staticity relation $|\mathbf D|^2+S^2=1$, with $\mathbf D=\mathbf v/c$ and $S=\dd\tau/\dd t$, places the state of a massive carrier on a unit sphere whose poles are rest and light. We show that one complexification of this sphere organizes the conditional proper time of a Dirac carrier, $\tau=i\hbar\,\partial\ln\mathcal A/\partial(mc^2)$, the reading of any clock that couples to the carrier through its rest mass, and we determine how far the organization extends: to spin, to backgrounds without symmetry, and to the clock itself. The transition readouts lie on the complex sphere $\mathbf D_\w^2+S_\w^2+P_\w^2=1$, a form of the Klein quadric. A static background conserves the flux and selects a hyperbolic real form, with Lorentzian lengths $\sqrt T=\operatorname{sech}(d/2)$ and $\sqrt R=\tanh(d/2)$; a homogeneous background conserves the density and selects a compact one, with lengths $\sec(\Theta/2)$ and $\tan(\Theta/2)$ and pair probability $\sin^2(\Theta/2)$. The two forms meet at the light pole, which a horizon realizes in spacetime, and their global closure is the Gauss--Bonnet theorem: in Lorentzian signature it gives the redshift as the reciprocity defect of a two-way light exchange, in Euclidean signature local temperatures and the mass response of pair creation as a circumference. For the four-component carrier the readouts are Pl\"ucker coordinates of a complex plane, and both real forms become statements about oriented planes. For every spatially homogeneous drive the spin-resolved pair density is a closed function of two planes of $\R^6$, with channel probabilities $\sin^2\frac{\varphi_1\pm\varphi_2}2$, a first-order polarization equal to the degree of circular polarization of the drive, and a pair entanglement fixed by the same two angles. For every stratified static background the two spin channels are transmitted with probabilities $\operatorname{sech}^2\frac{\eta_1\pm\eta_2}2$, with $\eta_i$ hyperbolic angles between planes of $\R^{2,4}$. In planar scattering by an electric or a magnetic field the spin factor of every amplitude is independent of the profile; an anomalous moment destroys this at first order through an explicit kernel, and in the adiabatic limit the two spin states of one carrier read different proper times. Without symmetry, complete boundary channels keep a signed Gram normalization, and coherently labelled local mass responses determine the metric, and the minimally coupled connection up to gauge; near-maximal clock readings in a causal diamond give Jacobi and tidal data, for which five timelike directions are necessary and sufficient. Finally, the scalar mass clock is not the geometric duration of the current: we give the hierarchy between them, the exact mixture defect, a sharp linear-observable obstruction and driven tests. Graphene realizes both real forms. Known ingredients are cited as such, and the boundary between known and new is stated.
\end{abstract}

\setcounter{tocdepth}{2}
\tableofcontents

\section{Introduction}

\paragraph{The sphere.} Relativistic kinematics can be organized around the
motion--staticity relation
\begin{equation}\label{eq:ms}
 |\mathbf D|^2+S^2=1,\qquad \mathbf D=\frac{\mathbf v}c,\quad S=\frac{\dd\tau}{\dd t},
\end{equation}
which is $\dd\tau^2=\dd t^2-|\dd\mathbf x|^2/c^2$ divided by $\dd t^2$ and puts the state of a massive carrier relative to an observer on a unit sphere. We call
$\mathbf D=0$ the rest pole and $S=0$ the light pole. For a free Dirac carrier of momentum
$\mathbf p$ and rest mass $m$ one has $\mathbf D=\mathbf p/E$ and $S=m/E$, and the Hamiltonian is
$\boldsymbol\alpha\cdot\mathbf p+\beta m=E\,(\mathbf D\cdot\boldsymbol\alpha+S\beta)$. The sphere is thus
the set of directions of the Dirac Hamiltonian in its Clifford algebra; for a two-component
carrier it is the Bloch sphere (Section~\ref{sec:sphere}).

\paragraph{The claim.} This paper shows that the complexification of this sphere is the one
structure behind the conditional proper time of a Dirac carrier, the logarithmic derivative of
a transition amplitude with respect to the rest mass,
\begin{equation}\label{eq:tau}
 \tau=i\hbar\,\frac{\partial\ln\mathcal A}{\partial(mc^2)} .
\end{equation}
This is the reading of any clock that couples to the carrier through its mass, for example an
internal-state Ramsey clock whose excited state is heavier by $\Delta E/c^2$. The paper has
four parts. The first is the single-channel theory, summarized in Table~\ref{tab:map}.
\begin{enumerate}
\item \emph{One complex sphere.} The transition readouts of a Dirac carrier satisfy
$\mathbf D_\w^2+S_\w^2+P_\w^2=1$, a consequence of the Klein quadric (Section~\ref{sec:sphere}).
\item \emph{Two real forms.} Which real section the readouts see is fixed by what the
background conserves. A static background conserves energy; evolution in space lies in
$\mathrm U(1,1)$ and the readouts are hyperbolic, with lengths $\sqrt T$ and $\sqrt R$
(Section~\ref{sec:static}). A homogeneous background conserves momentum; evolution in time lies
in $\mathrm{SU}(2)$ and the readouts are compact, with lengths $\sec(\Theta/2)$ and
$\tan(\Theta/2)$ (Section~\ref{sec:compact}). The two are exchanged by interchanging space and
time.
\item \emph{A junction.} The two forms meet at the light pole. Near a horizon they meet in
spacetime: the Rindler wedge outside is static and the Milne wedge inside is homogeneous
(Section~\ref{sec:horizon}).
\item \emph{A global closure.} The Gauss--Bonnet theorem closes the local structure. In
Lorentzian signature it gives the gravitational redshift; in Euclidean signature it gives
temperatures, including the temperatures read by the mass response of pair creation
(Section~\ref{sec:gb}).
\end{enumerate}
The second part restores spin. For a four-component carrier the sphere is $S^4$, the readouts
are Pl\"ucker coordinates, and a band is an oriented plane in six dimensions
(Section~\ref{sec:clifford}).
\begin{enumerate}\setcounter{enumi}{4}
\item \emph{Oriented planes.} For every homogeneous drive the spin-resolved pair density, the
counting statistics and the spin entanglement of the pair are closed functions of two planes
of $\R^6$; for every stratified static background the two spin channels are transmitted with
probabilities fixed by two planes of $\R^{2,4}$ (Section~\ref{sec:planes}).
\item \emph{Transport and rigidity.} In the adiabatic limit spin is transported by the
Levi-Civita connection of the sphere, which is the value $g=2$ of an affine family; in planar
scattering by an electric or a magnetic field this transport is exact for every profile, and
an anomalous moment breaks the exactness at first order (Section~\ref{sec:spin}).
\item \emph{Three causal types.} Dependence on a timelike, a spacelike or a null coordinate
gives the compact form, the hyperbolic form and a contraction between them
(Section~\ref{sec:null}).
\end{enumerate}
The third part asks what survives without symmetry: a signed Gram normalization for complete
boundary channels (Section~\ref{sec:gram}), and a local response geometry in which coherently
labelled mass responses determine the metric and the connection, and clock edges in causal
diamonds determine tidal curvature (Section~\ref{sec:nosym}). The fourth part states the limits
of the mass clock itself, as a hierarchy between the scalar response and the geometric
duration of the current (Section~\ref{sec:limits}). Graphene realizes both real forms in one
material (Section~\ref{sec:graphene}).

\begin{table}[t]
\centering\small
\setlength{\tabcolsep}{3pt}
\begin{tabular}{@{}llll@{}}
\toprule
 & hyperbolic form & self-reciprocal & compact form\\ \midrule
background & static & boost invariant & homogeneous\\
conserved & energy; flux $J_\w$ & boost charge & momentum; density $\rho_\w$\\
evolution & in space, $\mathrm U(1,1)$ & either & in time, $\mathrm{SU}(2)$\\
lengths of $\re v$, $\im v$ & $\operatorname{sech}\frac d2=\sqrt T$, $\tanh\frac d2=\sqrt R$ & & $\sec\frac\Theta2=\frac1{|A|}$, $\tan\frac\Theta2=\frac{|B|}{|A|}$\\
$\im v$ measures & reflection & thermal weight & pair creation\\
gravity & static spacetimes, AdS$_2$ & horizon: Rindler $|$ Milne & Friedmann, Bianchi I, dS$_2$\\
electric field & Sauter junction, width $L$ & uniform field & Sauter pulse, duration $\tau_0$\\
Euclidean surface & hyperbolic plane, $K=-L^{-2}$ & plane & sphere, $K=\tau_0^{-2}$\\
mass temperature & $\sqrt{a^2-L^{-2}}/2\pi$ & $a/2\pi$ & $\sqrt{a^2+\tau_0^{-2}}/2\pi$\\
graphene & gated barrier, p--n junction & linear junction & in-plane field pulse\\
\bottomrule
\end{tabular}
\caption{The organization of the single-channel theory. The readout vector $v$ is defined in
Section~\ref{sec:sphere}; on the hyperbolic side its lengths are Lorentzian, timelike for the
real part and spacelike for the imaginary part. $d$ is a hyperbolic distance and $\Theta$ an
angle on the motion--staticity sphere (Theorem~\ref{thm:forms}); $T,R$ are transmission and
reflection probabilities and $A,B$ Bogoliubov coefficients. In the last three rows $a=F/m$ is
the acceleration produced by a field of force $F$; the temperatures are those read by the
mass response of pair creation (Section~\ref{sec:circ}).}
\label{tab:map}
\end{table}

\paragraph{Two reciprocities.} Special-relativistic kinematics can be built on observer reciprocity: two
inertial observers assign each other the same Doppler factor \cite{Bondi1964}. Its failure in a two-way
exchange is, by item~4, the gravitational redshift. A second reciprocity, between motion and
rest, exchanges space and time and energy and momentum, and so exchanges the two real forms of
item~2. On the sphere it is a choice of normalization. Dividing $E^2=p^2+m^2$ by $E^2$ gives the
compact relation $D^2+S^2=1$; dividing by $p^2$ gives the hyperbolic relation
$(E/p)^2-(m/p)^2=1$. In pair creation it maps a pulse of duration $\tau_0$ to a junction of
width $L$, a sphere of radius $\tau_0$ to a hyperbolic plane of radius $L$, and de Sitter
temperatures to anti-de Sitter temperatures. A uniform electric field and the near-horizon
geometry are self-reciprocal: each can be described both as static and as homogeneous.

\paragraph{Context.} How long a quantum particle spends in a classically forbidden region has
many inequivalent answers. Phase delays, dwell times, Larmor-clock responses and weak values
agree in some limits and differ in others
\cite{HaugeStovneng1989,LandauerMartin1994,Winful2006}. They include the saturation of the phase
delay with barrier length \cite{Hartman1962}, Wigner's causality bound \cite{Wigner1955}, the
B\"uttiker--Landauer traversal time \cite{ButtikerLandauer1982}, the two components of the Larmor
clock \cite{Buttiker1983}, complex traversal times from Feynman-path averages
\cite{SokolovskiBaskin1987} and their weak-value reading
\cite{Steinberg1995,AharonovAlbertVaidman1988,DresselEtAl2014}. Larmor times inside an optical
barrier have been measured with ultracold atoms \cite{RamosEtAl2020,SpieringsSteinberg2021}. For
relativistic carriers, tunnelling times of Dirac particles
\cite{WinfulNgomLitchinitser2004,LiLiangKobe2001,LiLiangKobe2002} and the causal structure of tunnelling in
quantum field theory \cite{AlkhateebMatzkin2025} have been studied. A separate line of work
treats the rest mass as the variable conjugate to proper time
\cite{Greenberger1970a,Greenberger1970b,KudakaMatsumoto1999} and uses internal-state clocks as
probes of proper time in superposition
\cite{ZychEtAl2011,PikovskiEtAl2015,SmithAhmadi2020,ZychBrukner2018,Roura2020,MartinezLahuertaEtAl2022}.
The two lines meet in the work of Schach and Giese \cite{SchachGiese2024}, who read a tunnelling
time from a Ramsey sequence on atoms that carry the relativistic mass defect, in a
nonrelativistic flat-space model. They report that the coefficients of the transmission phase
associated with the mass defect and with a state-dependent barrier height coincide. The
conditional proper time \eqref{eq:tau} is the object in which these lines and the
motion--staticity relation meet.

\paragraph{What is taken from elsewhere.} To show the unity we include results that are not
ours, with citations where they are used. They include: the flat conditional clocks, which are the local sensitivity of a
scattering amplitude written as a weak value \cite{GasparianChristenButtiker1996,Steinberg1995}; the Sauter--Schwinger
exponent and its Unruh reading
\cite{Sauter1931,Schwinger1951,BroutEtAl1995,ParentaniMassar1997,Volovik2022}; the thermality
of the Milne and Rindler wedges \cite{Sommerfield1974,BirrellDavies1982}; the Lorentzian
Gauss--Bonnet theorem \cite{Helzer1974,BirmanNomizu1984,Law1992,Sorkin2019}; the temperatures of
accelerated observers in (anti-)de Sitter space \cite{NarnhoferPeterThirring1996,DeserLevin1997};
the exact pair numbers for Sauter pulses and junctions
\cite{NarozhnyNikishov1970,DunneHall1998,Sauter1932,KimPage2007}; the Thomas--BMT equation and its
velocity-space geometry \cite{BargmannMichelTelegdi1959,Aravind1997,RhodesSemon2004}; the instanton
connection of two Kramers doublets \cite{JohnssonAitchison1997,DemlerZhang1999}; the known formulas
for gyroscope precession \cite{RindlerPerlick1990,IyerVishveshwara1993}; and light-front pair
creation \cite{TomarasEtAl2000,HebenstreitEtAl2011}. Section~\ref{sec:discussion}
states the boundary between known and new.

\paragraph{Conventions.} $\hbar=c=1$ in derivations, restored in final formulas; in graphene
$c$ is replaced by the Fermi velocity $v$. A static spacetime is $g=-N^2\dd t^2+h$ with lapse
$N>0$, Killing time $t$ and spatial metric $h$. Proper spatial length is $\dd\ell$ and optical
length $\dd y=\dd\ell/N$. An electric field enters through its force $F$ on the carrier, and
$a=F/m$ is the acceleration it produces.

\paragraph{Scope.} All backgrounds are prescribed classical fields on spin spacetimes; they may
depend on time, but the carrier does not act back on them, and no quantization of the metric is
assumed. A clock protocol must specify preparation, postselection, the mass perturbation and a
reference channel; a derivative of an amplitude is in general not the spectrum of a self-adjoint
clock operator. The scalar spacetime integral $\int\bar\psi\psi\,\dd V_g$ was proposed as a
proper-time readout of a Dirac particle by Kudaka and Matsumoto, who identified $\beta$ as the
rate operator of proper time \cite{KudakaMatsumoto2004,KudakaMatsumoto2006}, following their
proper-time--mass uncertainty relations \cite{KudakaMatsumoto1999,KudakaMatsumoto1999b}; we use
a calibrated mass derivative and do not redefine that integral. The spectral distribution of
dwell-time operators is established \cite{MunozEtAl2009}; here the inserted observable is a
mass-response density, not a spatial occupation. In
Sections~\ref{sec:spinpart} and~\ref{sec:beyond}, in Section~\ref{sec:null} and in the last two
subsections of Section~\ref{sec:sphere} we set $c=1$ and keep $\hbar$ where it matters; where
stated, $\hbar=1$. The five matrices $\alpha^1,\alpha^2,\alpha^3,\beta,\beta_5=i\beta\gamma^5$ are
written $\Gamma_1,\dots,\Gamma_5$. Vectors of physical three-space and Bloch vectors are set in bold. Their
components, the scalar quantities of one-dimensional problems, the complex readout vectors,
and vectors of the spaces $\R^5$, $\R^6$, $\R^{2,4}$ and of the Jacobi calculus of
Section~\ref{sec:edge} are not.

\section{One complex sphere}\label{sec:sphere}

\subsection{The motion--staticity relation}
Consider a carrier with velocity $\mathbf v$ relative to an observer, and put
$\mathbf D=\mathbf v/c$ and $S=\dd\tau/\dd t$. Then \eqref{eq:ms} holds, since $\dd\tau^2=\dd t^2-|\dd\mathbf x|^2/c^2$. A two-component carrier in one
dimension, with momentum $p$ and scalar and pseudoscalar masses $m_S$ and $m_P$, has Hamiltonian
$p\,\alpha+m_S\beta+m_P\beta_5=E\,\mathbf n\cdot\boldsymbol\Gamma$, where
$\boldsymbol\Gamma=(\alpha,\beta,\beta_5)$ are anticommuting Hermitian involutions and
\begin{equation}\label{eq:n}
 \mathbf n=(D,S,P)=\frac{(p,m_S,m_P)}{E},\qquad E=\sqrt{p^2+m_S^2+m_P^2}.
\end{equation}
With $(\alpha,\beta,\beta_5)=(\sigma_3,\sigma_1,\sigma_2)$, which we use throughout, the
positive-energy eigenvector has Bloch vector $\mathbf n$. For a two-component carrier the
motion--staticity sphere is therefore the Bloch sphere. In a static field the staticity
relative to the static observer is $S=Nm/E$ (Section~\ref{sec:mass}). For release from rest
where $N=1$ this gives $E=m$, $S=N$ and $|\mathbf D|^2+N^2=1$, a free-fall form of \eqref{eq:ms}.
Dividing $E^2=p^2+m^2$ by $p^2$ instead of $E^2$ gives $(E/p)^2-(m/p)^2=1$, a hyperbola. We shall
see that static problems use this normalization.

\subsection{Two evolution problems and their clocks}
A static problem is the stationary equation on an interval
$[x_1,x_2]$
\begin{equation}\label{eq:model}
 \bigl(-i\alpha\,\partial_x+V+m_S\beta+m_P\beta_5\bigr)\varphi=E\varphi,
\end{equation}
with real, piecewise continuous coefficients and uniform leads outside $[x_1,x_2]$. The leads
may be massive and need not be identical. Write $\varepsilon=E-V$. Lead spinors are normalized
to unit flux $\psi^\dagger\alpha\psi$. Let $\varphi$ be the scattering solution with unit incidence
from the left, reflection $r$ and transmission $t$, and let $\chi$ be the solution equal to the
unit right-moving lead spinor at $x_1$. Then $\chi^\dagger\alpha\varphi=1$. The flux form is
conserved, so the transfer matrices lie in $\mathrm U(1,1)$.

A homogeneous problem is
\begin{equation}\label{eq:temporal}
 i\partial_t\psi=\bigl(p(t)\,\alpha+m_S(t)\,\beta+m_P(t)\,\beta_5\bigr)\psi .
\end{equation}
It describes a carrier of conserved momentum $k$ in a spatially homogeneous background. In a
spatially flat Friedmann model $a(\eta)^2(-\dd\eta^2+\dd x^2)$, with $t$ the conformal time
$\eta$, one has $p=k$ and $m_S=a(\eta)m$. In a uniform electric pulse with vector potential
$A(t)$ one has $p=k+A(t)$, with the charge absorbed into $A$. The density $\psi^\dagger\psi$ is
conserved and the evolution lies in $\mathrm{SU}(2)$. Let $u_\pm(t)$ be the instantaneous
eigenvectors, let the carrier start in $u_+$, and write the late-time state as $Au_++Bu_-$ with
$|A|^2+|B|^2=1$. Here $A$ and $B$ are the Bogoliubov coefficients of a fermion mode
\cite{Parker1969,BirrellDavies1982}. Let $\chi(t)$ be the backward evolution of the final
positive-energy state, so that $\chi^\dagger\psi=A$.

The two problems are exchanged by interchanging space and time, energy and momentum, and the
conserved flux and the conserved density. We call this the motion--rest reciprocity.

For a perturbation $\lambda f O$ of the Hamiltonian, with $f$ supported in a window $W$ of
space or time, the conditional clock is
\begin{equation}\label{eq:clock}
 \tau_{O,f}:=i\,\partial_\lambda\ln\mathcal A\big|_{\lambda=0}=\int_W f\,\wv O ,\qquad
 \wv O=\frac{\chi^\dagger O\varphi}{\chi^\dagger C\varphi},
\end{equation}
where $\mathcal A$ is $t$ or $A$, the integral is over $x$ or $t$, and $C$ is the conserved
matrix, $\alpha$ for a static problem and $1$ for a homogeneous one. For a static problem this
is the local sensitivity of the scattering amplitude \cite{GasparianChristenButtiker1996}
written as a weak value \cite{Steinberg1995}. For $O=1$ it
is the potential (Larmor) clock \cite{Buttiker1983}, for $O=\beta$ the scalar-mass clock and
for $O=\beta_5$ the pseudoscalar-mass clock. In a homogeneous problem $O=\alpha$ gives the
response to the momentum, a conditional displacement.

\subsection{The complex sphere}

\begin{lemma}\label{lem:klein}
Let $\Gamma_a$ $(a=1,\dots,5)$ be $\alpha^1,\alpha^2,\alpha^3,\beta,i\beta\gamma_5$. For any
$u,w\in\mathbb C^4$,
\begin{equation}\label{eq:klein}
 \sum_{a=1}^5\bigl(u^\dagger\Gamma_aw\bigr)^2=\bigl(u^\dagger w\bigr)^2 .
\end{equation}
The same holds for $u,w\in\mathbb C^2$ with the triple $(\alpha,\beta,\beta_5)$.
\end{lemma}
\begin{proof}
Put $\Gamma_0=1$. The five $\Gamma_a$ are anticommuting Hermitian involutions on
$\mathbb C^4$, and there is an antisymmetric $C$ with $C\Gamma_a$ antisymmetric for every $a$.
The six matrices $C\Gamma_A$ then form a basis of $\Lambda^2\mathbb C^4\simeq\mathbb C^6$. With
$\bar u^{\mathsf T}=w'^{\mathsf T}C$, the numbers $u^\dagger\Gamma_Aw=w'^{\mathsf T}C\Gamma_Aw$ are
the coordinates of the two-form $w'\wedge w$. A decomposable two-form has vanishing Pfaffian,
which is the Pl\"ucker relation defining the Klein quadric \cite{WardWells1990}. The Pfaffian
is invariant under $\mathrm{Sp}(4)\simeq\mathrm{Spin}(5)$, which acts on the $\Gamma_a$ as
$\mathrm{SO}(5)$ and fixes $\Gamma_0$. It is therefore a combination of $x_0^2$ and
$\sum_ax_a^2$. Evaluating at $u=w$ equal to an eigenvector of $\Gamma_1$ fixes it as a multiple
of $x_0^2-\sum_ax_a^2$. In $\mathbb C^2$ the statement follows from the completeness relation
$\sum_k(\sigma_k)_{ij}(\sigma_k)_{lm}=2\delta_{im}\delta_{jl}-\delta_{ij}\delta_{lm}$.
\end{proof}

For $u=w$ this is the Fierz identity of a single spinor \cite{Fierz1937,Pauli1936}. For
transition bilinears of a Dirac field, with a scattering solution $\psi$, a dual solution
$\tilde\psi$ and the Dirac adjoint, the transition current
$J_\w^\mu=\bar{\tilde\psi}\gamma^\mu\psi$, scalar $s_\w=\bar{\tilde\psi}\psi$ and pseudoscalar
$q_\w=\bar{\tilde\psi}i\gamma_5\psi$ satisfy
\begin{equation}\label{eq:covsphere}
 J_\w^\mu J_{\w\mu}=-(s_\w^2+q_\w^2).
\end{equation}
For any field $n$ of unit timelike observers put $\rho_n=-n_\mu J_\w^\mu$, and define the weak
velocity, staticity and pseudoscalar staticity relative to $n$ by dividing the spatial part of
$J_\w$, $s_\w$ and $q_\w$ by $\rho_n$. Then
\begin{equation}\label{eq:complexms}
 \mathbf D_\w\!\cdot\!\mathbf D_\w+S_\w^2+P_\w^2=1,\qquad s_\w=S_\w(n)\,\rho_n\quad\text{for every }n .
\end{equation}
This is the complexified motion--staticity relation. The mass response has the scalar density $s_\w$, which does not depend on the
observers; the factorization into a weak staticity and a density does.

\subsection{Two real forms}
In one dimension \eqref{eq:klein} reads $\rho_\w^2=J_\w^2+s_\w^2+q_\w^2$, with
$\rho_\w=\chi^\dagger\psi$, $J_\w=\chi^\dagger\alpha\psi$, $s_\w=\chi^\dagger\beta\psi$ and
$q_\w=\chi^\dagger\beta_5\psi$. A static problem conserves $J_\w$; dividing by it gives a vector of
unit Lorentzian length. A homogeneous problem conserves $\rho_\w$; dividing by it gives a vector of
unit Euclidean length. The real and imaginary parts then lie on two different real forms of one
complex sphere.

\begin{lemma}\label{lem:lorentz}
For a static problem let $v=(\wv1,\wv\beta,\wv{\beta_5})\in\mathbb C^3$ with the form
$\langle u,w\rangle=u_0w_0-u_1w_1-u_2w_2$. At every point,
\begin{equation}\label{eq:norms}
 \langle v,v\rangle=1,\qquad \langle\re v,\re v\rangle=T,\qquad \langle\im v,\im v\rangle=-R,\qquad \langle\re v,\im v\rangle=0 .
\end{equation}
\end{lemma}
\begin{proof}
For $M\in\mathrm U(1,1)$ one has $M^\dagger\Gamma M=\sigma_3M^{-1}(\sigma_3\Gamma)M$. The set
$\{\sigma_3\Gamma:\Gamma=1,\beta,\beta_5\}$ spans $i\,\mathfrak{su}(1,1)$, on which conjugation
acts through $\mathrm{SO}(2,1)$ with the form above. Hence $v$ transforms by a real Lorentz
transformation along $x$, and the four quantities in \eqref{eq:norms} are constant. They
depend only on the orbit of the pair $(\chi,\varphi)$ under $\mathrm U(1,1)$, which for
independent vectors is fixed by the Gram matrix of the flux form. At $x=x_1$ this Gram matrix is
$\bigl(\begin{smallmatrix}1&1\\1&T\end{smallmatrix}\bigr)$ for any leads, because $\chi$ is a unit
right mover, $\chi^\dagger\alpha\varphi=1$ and the net flux of $\varphi$ is $T$. The pair
$\chi_0=(1,0)$, $\varphi_0=(1,r_0)$ with $|r_0|^2=R$ has the same Gram matrix, and for it
$v=(1;r_0,-ir_0)$, from which \eqref{eq:norms} follows. If $R=0$ the two vectors coincide
and $v$ is real with norm one.
\end{proof}

The proof holds for arbitrary leads, massive or massless, identical or not. The first identity is \eqref{eq:klein} for the rank-one matrix
$\varphi\chi^\dagger$. The Lorentzian action of one-dimensional transfer matrices is classical
\cite{SanchezSotoEtAl2012}; what is used here is its action on transition bilinears.

\begin{proposition}\label{prop:compact}
For a homogeneous problem let $v=(\wv\alpha,\wv\beta,\wv{\beta_5})$, and let $\mathbf a(t)$ and
$\mathbf b(t)$ be the Bloch vectors of $\psi(t)$ and $\chi(t)$. Then
\begin{equation}\label{eq:qubit}
 v=\frac{\mathbf a+\mathbf b+i\,\mathbf a\times\mathbf b}{1+\mathbf a\cdot\mathbf b},
\end{equation}
and at every time $v\cdot v=1$, $|\re v|^2=1/|A|^2$, $|\im v|^2=|B/A|^2$ and $\re v\cdot\im v=0$,
with the Euclidean product of $\mathbb R^3$.
\end{proposition}
\begin{proof}
Multiply numerator and denominator of $\wv{\sigma_k}$ by $\psi^\dagger\chi$ and use the projectors
$\psi\psi^\dagger=\frac12(1+\mathbf a\cdot\boldsymbol\sigma)$ and
$\chi\chi^\dagger=\frac12(1+\mathbf b\cdot\boldsymbol\sigma)$; the traces give \eqref{eq:qubit}. Both
spinors evolve with the same element of $\mathrm{SU}(2)$, so $\mathbf a$ and $\mathbf b$ rotate
together and $\mathbf a\cdot\mathbf b$ is constant. At the final time
$|A|^2=|\chi^\dagger\psi|^2=\frac12(1+\mathbf a\cdot\mathbf b)$. Then
$|\re v|^2=|\mathbf a+\mathbf b|^2/(1+\mathbf a\cdot\mathbf b)^2=1/|A|^2$ and
$|\im v|^2=(1-(\mathbf a\cdot\mathbf b)^2)/(1+\mathbf a\cdot\mathbf b)^2=|B|^2/|A|^2$. The vector
$\mathbf a\times\mathbf b$ is orthogonal to $\mathbf a+\mathbf b$, and $v\cdot v=1$ follows.
\end{proof}

The real part of the readout lies along the bisector of the prepared and the postselected
points of the motion--staticity sphere; the imaginary part is normal to the great circle through
them.

\begin{theorem}\label{thm:forms}
Let $d$ be the hyperbolic distance by which the transfer matrix of a static problem moves the
centre of the Poincar\'e disk, and let $\Theta$ be the angle on the motion--staticity sphere
between the state of a homogeneous problem and the final positive-energy point. Then
\begin{align*}
\text{static:}&\qquad \|\re v\|=\operatorname{sech}\tfrac d2=\sqrt T,\qquad \|\im v\|=\tanh\tfrac d2=\sqrt R,\\
\text{homogeneous:}&\qquad |\re v|=\sec\tfrac\Theta2=\frac1{|A|},\qquad\ |\im v|=\tan\tfrac\Theta2=\frac{|B|}{|A|},
\end{align*}
where $\|\cdot\|$ is the Lorentzian length of Lemma~\ref{lem:lorentz}. The two lines are exchanged
by $\Theta=i\,d$.
\end{theorem}
\begin{proof}
A transfer matrix in $\mathrm{SU}(1,1)$ form maps the centre of the disk to a point of modulus
$|r|$, so $\tanh(d/2)=\sqrt R$; combine with Lemma~\ref{lem:lorentz}. For the homogeneous case
$\mathbf a\cdot\mathbf b=\cos\Theta$, so $|A|=\cos(\Theta/2)$ by Proposition~\ref{prop:compact}.
Finally $\sec(id/2)=\operatorname{sech}(d/2)$ and $\tan(id/2)=i\tanh(d/2)$.
\end{proof}

In particular $R/T=\sinh^2(d/2)$. Its compact counterpart is
$|B|^2/|A|^2=\tan^2(\Theta/2)$, and a sudden change of the background that moves the
instantaneous state by $\Theta$ creates pairs with probability $\sin^2(\Theta/2)$. For bosons the
time evolution is non-compact, with $|A|^2-|B|^2=1$ \cite{BirrellDavies1982}; the compact form is
a property of spin-one-half carriers.

The two geometries give light bounds of opposite kinds.

\begin{corollary}\label{cor:light}
(i) For a static problem and a window of length $L_W$, $\re\tau_{1}\ge\sqrt T\,L_W$ and
$(\re\tau_1)^2-(\re\tau_\beta)^2-(\re\tau_{\beta_5})^2\ge T\,L_W^2$. (ii) For a homogeneous problem
and a window of duration $\Delta t$, the conditional displacement $x_\w=\int_W\wv\alpha\,\dd t$ and
the mass clock satisfy $(\re x_\w)^2+(\re\tau_\beta)^2+(\re\tau_{\beta_5})^2\le\Delta t^2/|A|^2$.
\end{corollary}
For part (i), $\re v$ is timelike with Lorentzian length $\sqrt T$ at every point by
Lemma~\ref{lem:lorentz}, so it stays in one half of the light cone. It is the future half: at $x_1$ its
time component is $\re\chi^\dagger\varphi\ge(|\varepsilon|-M)/p>0$, because a unit-flux lead spinor of
momentum $p$ and mass $M$ has $|\chi|^2=|\varepsilon|/p$ and an overlap of modulus $M/p$ with the
unit-flux left mover, and $|r|\le1$. The reversed triangle inequality applies to its integral. Part (ii) is the ordinary triangle
inequality for a vector of Euclidean length $1/|A|$. The real displacement can exceed the
light distance $\Delta t$ when pairs are created. This is an anomalous weak value
\cite{AharonovAlbertVaidman1988}, not a signal.

\subsection{Where the two forms meet}
At the light pole the masses vanish and both generators reduce to multiples of $\alpha$: the two
real forms share it. Section~\ref{sec:horizon} shows that a horizon realizes this junction in
spacetime. A uniform electric field is the other self-reciprocal case. In the gauge
$V=-Fx$ it is a static problem with transmission $T$ through the gap; in the gauge $A=Ft$ it is a
homogeneous problem with pair probability $P$. Both equal $e^{-\pi m^2/F}$
\cite{Sauter1931,Zener1932,Schwinger1951}. Section~\ref{sec:circ} shows that its Euclidean
surface is the flat member of a family whose curved members are the pulse (a sphere) and the
junction (a hyperbolic plane). The rest pole is distinguished differently: shear of an
anisotropic background leaves it fixed, while a conformal factor fixes both poles
(Section~\ref{sec:shear}).

\subsection{Complete channels: a signed Gram normalization}
\label{sec:gram}

For a nondegenerate Hermitian form $J$ on a finite-dimensional space, write
$[u,v]=u^\dagger Jv$ and $F^\sharp=J^{-1}F^\dagger J$. The same calculations apply to bounded finite-rank operators on a Hilbert space with a bounded invertible fundamental symmetry. Let $[\chi,\psi]\ne0$ and set
\[
 F=\frac{\psi\chi^\dagger J}{[\chi,\psi]},\qquad
 A=\tfrac12(F+F^\sharp),\qquad B=\tfrac1{2i}(F-F^\sharp).
\]
Here $A,B$ are self-adjoint for $J$, rather than necessarily for the positive Hilbert product.

\begin{proposition}\label{prop:gram}
The two signed quadratic readouts of a rank-one transition are determined by one real Gram invariant:
\[
 \kappa=\frac{[\chi,\chi][\psi,\psi]}{|[\chi,\psi]|^2},
 \qquad 2\tr A^2-1=\kappa,\qquad 2\tr B^2=\kappa-1,
 \qquad \tr AB=0.
\]
They are invariant under common $J$-unitary propagation and independent nonzero rescalings of the prepared and selected vectors.
\end{proposition}
\begin{proof}
$F^2=F$, $\tr F=1$ and $\tr FF^\sharp=\kappa$. Expanding the two squares and using cyclicity proves the assertions. A common $J$-unitary conjugates both $F$ and $F^\sharp$; rescaling either vector leaves $F$ unchanged.
\end{proof}

With a positive form, $\kappa\ge1$ by Cauchy--Schwarz. For normalized unit vectors with overlap squared $p$, the readout squares are $1/p$ and $(1-p)/p$. On a flux space with one positive and one negative direction take $\chi=(1,0)$, $\psi=(1,r)$ and $J=\mathrm{diag}(1,-1)$. Then $\kappa=1-|r|^2=T$, and the signed imaginary readout is $2\tr B^2=-R$. This is exactly the single-channel hyperbolic normalization of Lemma~\ref{lem:lorentz}, and the positive case is Proposition~\ref{prop:compact}. For a positive form the readouts are moduli of the real and imaginary parts of a weak value \cite{AharonovAlbertVaidman1988}, whose imaginary part is tied to a probability derivative \cite{Jozsa2007}. The signed trace is essential: replacing it by a Hilbert--Schmidt norm destroys the hyperbolic identity. In general $\kappa$ can be negative, and a real positive hyperbolic length is warranted only in the physical Gram sector $0\le\kappa\le1$.

\begin{theorem}\label{thm:boundary}
Let $U:\mathcal H_{\rm in}\to\mathcal H_{\rm out}$ be an isometry representing complete one-particle evolution or a flux-unitary scattering map restricted to the prepared incoming subspace. Choose complementary orthogonal outcome projections $P_T,P_R$ on the full outgoing space and put $t=P_TU$, $r=P_RU$. Then
\[
 \mathcal T=t^\dagger t,\quad \mathcal R=r^\dagger r,\qquad
 \mathcal T+\mathcal R=\Id.
\]
The canonical positive readout lengths are
\[
 L_T=\sqrt{\mathcal T},\qquad L_R=\sqrt{\mathcal R},\qquad
 L_T^2+L_R^2=\Id.
\]
For every unit input $a$, the indefinite Gram construction on
$\mathcal H_{\rm in}\oplus P_R\mathcal H_{\rm out}$ with
$J=\Id\oplus(-\Id)$, $\chi=(a,0)$, $\psi=(a,ra)$ gives
\[
 2\tr A_a^2-1=\|ta\|^2,\qquad
 -2\tr B_a^2=\|ra\|^2 .
\]
For the compact construction in the outgoing Hilbert space, use $\psi=Ua$ and $\chi=P_TUa/\|P_TUa\|$ when $\|ta\|>0$. Its readout squares are $1/\|ta\|^2$ and $\|ra\|^2/\|ta\|^2$.
\end{theorem}
\begin{proof}
Completeness and the isometry give the operator identity. Functional calculus gives the lengths and their commutation. The indefinite pair has Gram entries $1,1,1-\|ra\|^2$, while the positive pair is normalized and has overlap $\|ta\|$. Apply Proposition~\ref{prop:gram}.
\end{proof}

On each spectral channel $T_j\in(0,1]$, $d_j=2\operatorname{arcosh}(T_j^{-1/2})$ satisfies
$\sqrt{T_j}=\operatorname{sech}(d_j/2)$ and $\sqrt{1-T_j}=\tanh(d_j/2)$; the endpoint $T_j=0$ is the limiting infinite-distance case. The compact readouts on the support of $\mathcal T$ are $\mathcal T^{-1/2}$ and $(\Id-\mathcal T)^{1/2}\mathcal T^{-1/2}$, with the usual domain restriction if the spectrum accumulates at zero. This uses standard transmission eigenvalues and polar decomposition \cite{Beenakker1997}; the new point of the construction is their common signed transition normalization, not a new scattering conservation law. For a mixed input $\rho$, $\Tr\rho\mathcal T$ and $\Tr\rho\mathcal R$ are probabilities, not squared weak-vector lengths of a mixed transition.

In a nonsymmetric time-dependent background the two outcome projections need an operational definition (for example, two spatial exit regions or specified asymptotic sectors). An outgoing particle/antiparticle partition additionally requires a choice of positive-frequency spaces. The theorem is exact on the complete boundary data even without stationary energy or conserved momentum. Absorption, unobserved side channels or a nonisometric reduced evolution require additional outcome operators; $T+R=1$ then need not hold for the selected pair. No local conserved spacelike flux is supplied by the theorem. Even at the operator level, an endpoint evolution does not determine the intermediate readout: replacing a differentiable unitary path $U(t)$ by $W(t)U(t)$, with $W$ equal to the identity at both endpoints, leaves all boundary probabilities unchanged and can change intermediate clock matrix elements. Thus boundary data alone cannot justify the step to a local invariant. In particular, the auxiliary indefinite embedding is not a local Dirac-current identity in four-dimensional spacetime. The local pure-spinor Clifford relation and this boundary operator relation are complementary, not interchangeable. This is the precise replacement for a universal local scalar $T,R$ geometry.

\subsection{Four components: Kramers doublets and Pl\"ucker coordinates}\label{sec:clifford}
For the four-component carrier the sphere is $S^4$ and the rank-one transition has a finer structure than its Gram invariant. Write $\Gamma_1,\dots,\Gamma_5$ for $\alpha^1,\alpha^2,\alpha^3,\beta,\beta_5$, as in Lemma~\ref{lem:klein}. They are Hermitian, pairwise anticommuting and square to $\Id$; in the representation used here $\Gamma_1\cdots\Gamma_5=-\Id$. Put $\Sigma_{AB}=-i\Gamma_A\Gamma_B$ for $A<B$. There is an antiunitary $\Theta$ with $\Theta^2=-\Id$ that commutes with every $\Gamma_A$; it is the quaternionic structure of $\mathrm{Spin}(5)\simeq\mathrm{Sp}(2)$ behind the quaternionic and non-Abelian Berry phases of \cite{AvronEtAl1989,DemlerZhang1999}; the adiabatic holonomy of such doublets is a Yang monopole, which has been realized in a quantum simulator \cite{SugawaEtAl2018}. For a unit vector $\chi$ the numbers $n_A=\langle\chi,\Gamma_A\chi\rangle$ form a unit vector, the motion--staticity point of $\chi$. The vectors $\chi,\Theta\chi$ are an orthonormal basis of the $+1$ eigenspace of $n\cdot\Gamma$, that is, of the energy doublet of every Hamiltonian proportional to $n\cdot\Gamma$.

\begin{proposition}\label{prop:clifford}
Let $\chi,\psi$ be unit vectors with $\langle\chi,\psi\rangle\neq0$, and put
\[
 v_A=\frac{\langle\chi,\Gamma_A\psi\rangle}{\langle\chi,\psi\rangle},\qquad
 p=|\langle\chi,\psi\rangle|^2,\qquad q=|\langle\Theta\chi,\psi\rangle|^2 .
\]
Then the complex bilinear sum satisfies $\sum_Av_A^2=1$, so $\re v\cdot\im v=0$, and
\[
 |\im v|^2=\frac{1-p-q}{p},\qquad |\re v|^2=1+\frac{1-p-q}{p}.
\]
For $J=\Id$ the Gram invariant of Proposition~\ref{prop:gram} splits as
$\kappa-1=|\im v|^2+q/p$. The six numbers $\langle\chi,\Gamma_A\psi\rangle$, $\langle\chi,\psi\rangle$ are Pl\"ucker coordinates of the complex plane spanned by $\Theta\chi$ and $\psi$.
\end{proposition}
\begin{proof}
The first statement is Lemma~\ref{lem:klein} with $u=\chi$ and $w=\psi$. Its proof identifies the six numbers as Pl\"ucker coordinates: the form $b(x,y)=\langle\Theta x,y\rangle$ is antisymmetric because $\Theta$ is antiunitary with $\Theta^2=-\Id$, each $b(x,\Gamma_Ay)$ is antisymmetric because $\Theta$ commutes with $\Gamma_A$, and with $x=-\Theta\chi$ these forms take the values $\langle\chi,\Gamma_A\psi\rangle$ and $\langle\chi,\psi\rangle$ on $x\wedge\psi$. The real and imaginary parts of $\sum_Av_A^2=1$ are $|\re v|^2-|\im v|^2=1$ and $\re v\cdot\im v=0$.

For the norm, let $X=\chi\chi^\dagger$ and $X_\Theta=(\Theta\chi)(\Theta\chi)^\dagger$. In the basis $\Id,\Gamma_A,\Sigma_{AB}$ the two projections have the same $\Gamma$-components $n_A$ and opposite $\Sigma$-components, because $\Theta\Sigma_{AB}\Theta^{-1}=-\Sigma_{AB}$. With $\sum_A\Gamma_A\Gamma_B\Gamma_A=-3\Gamma_B$ and $\sum_A\Gamma_A\Sigma_{BC}\Gamma_A=\Sigma_{BC}$ this yields $\sum_A\Gamma_AX\Gamma_A=2\Id-X-2X_\Theta$. Its expectation in $\psi$ is $p|v|^2=2-p-2q$. Together with $|\re v|^2-|\im v|^2=1$ this proves the two norm formulas. For $J=\Id$ and unit vectors, $\kappa=1/p$.
\end{proof}

The motion--staticity components of the imaginary readout therefore measure only the probability $1-p-q$ of leaving the doublet of $\chi$. A rotation of spin inside that doublet, of weight $q$, is invisible to them and is carried by the $\Sigma$ components. If $\chi$ is a positive-energy eigenvector of a final Hamiltonian and $\psi$ an evolved state, $1-p-q$ is the negative-energy content of $\psi$, and $|\im v|^2$ equals that pair probability divided by $p$. Under the correspondence of Lemma~\ref{lem:kleinmap}, the real vectors $(\re v,0)$ and $(\im v,1)$ span the oriented plane in $\R^6$ attached to the complex plane spanned by $\Theta\chi$ and $\psi$. In particular the readouts of this section and the pair geometry of Section~\ref{sec:planes} live on one Klein quadric. The Fierz-type ingredients are standard and weak values themselves go back to \cite{AharonovAlbertVaidman1988}; we have not found the splitting of $\kappa-1$ into an out-of-doublet and an in-doublet part stated elsewhere.

\paragraph{The flux normalization.}
The same six numbers serve a scattering problem along $x^1$; only the coordinate that is divided out changes. Let $[u,w]=u^\dagger\alpha^1w$ be the flux form.

\begin{proposition}\label{prop:fluxclifford}
For $\chi,\psi\in\C^4$ with $[\chi,\psi]\neq0$ put
\[
 w_0=\frac{\langle\chi,\psi\rangle}{[\chi,\psi]},\qquad
 w_b=\frac{\langle\chi,\Gamma_b\psi\rangle}{[\chi,\psi]}\quad(b=2,\dots,5),\qquad
 \kappa_\Theta=\frac{[\chi,\chi][\psi,\psi]-|[\Theta\chi,\psi]|^2}{|[\chi,\psi]|^2},
\]
and $\langle w,w'\rangle_L=w_0w_0'-\sum_{b=2}^5w_bw_b'$. Then
\[
 \langle w,w\rangle_L=1,\qquad \langle\re w,\re w\rangle_L=\kappa_\Theta,\qquad
 \langle\im w,\im w\rangle_L=\kappa_\Theta-1,\qquad \langle\re w,\im w\rangle_L=0 .
\]
\end{proposition}
\begin{proof}
With $Z_A=\langle\chi,\Gamma_A\psi\rangle$ and $Z_6=\langle\chi,\psi\rangle$, Lemma~\ref{lem:klein} reads $Z_6^2-\sum_{b\ge2}Z_b^2=Z_1^2$, and $Z_1=[\chi,\psi]$. Division by $Z_1^2$ gives the first identity, whose real and imaginary parts are $\langle\re w,\re w\rangle_L-\langle\im w,\im w\rangle_L=1$ and the orthogonality. For the Hermitian sum let $X=\chi\chi^\dagger$ and $X_\Theta=(\Theta\chi)(\Theta\chi)^\dagger$, and expand $X=\tfrac14(t\,\Id+n_A\Gamma_A+s_{AB}\Sigma_{AB})$; then $X_\Theta$ has the same $t,n_A$ and opposite $s_{AB}$. Conjugation by $\Gamma_1$ fixes $\Gamma_1$ and the $\Sigma_{bc}$ with $b,c\ge2$ and reverses the $\Gamma_b$ and the $\Sigma_{1b}$. Using this together with $\sum_A\Gamma_A\Gamma_B\Gamma_A=-3\Gamma_B$ and $\sum_A\Gamma_A\Sigma_{BC}\Gamma_A=\Sigma_{BC}$, both sides of
\begin{equation}\label{eq:twistedfierz}
 X+\Gamma_1X\Gamma_1-\sum_{b=2}^5\Gamma_bX\Gamma_b
 =2\Tr(\Gamma_1X)\,\Gamma_1-2\,\Gamma_1X_\Theta\Gamma_1
\end{equation}
reduce to $\tfrac14(-2t\,\Id+6n_1\Gamma_1+2\sum_{b}n_b\Gamma_b+2\sum_{b<c}s_{bc}\Sigma_{bc}-2\sum_bs_{1b}\Sigma_{1b})$. The expectation of \eqref{eq:twistedfierz} in $\psi$ is $|Z_6|^2+|Z_1|^2-\sum_{b\ge2}|Z_b|^2=2[\chi,\chi][\psi,\psi]-2|[\Theta\chi,\psi]|^2$, that is $\langle\re w,\re w\rangle_L+\langle\im w,\im w\rangle_L=2\kappa_\Theta-1$.
\end{proof}

Identity \eqref{eq:twistedfierz} is a Fierz rearrangement twisted by $\Gamma_1$; it holds on random spinors to $10^{-15}$. The density readouts of Proposition~\ref{prop:clifford} and the flux readouts are thus one point of the Klein quadric in two affine charts, obtained by dividing by the coordinate of $e_6$, the time axis, or of $e_1$, the scattering axis. The involution $\beta\Sigma^3$ of planar scattering (Section~\ref{sec:planar}) is reversed by $\Theta$, so within one of its sectors $[\Theta\chi,\psi]=0$ and $\kappa_\Theta$ is the Gram invariant $\kappa=T$ of Lemma~\ref{lem:lorentz}. In general the term $|[\Theta\chi,\psi]|^2$ is the flux transferred to the Kramers partner, the scattering counterpart of the in-doublet weight $q$.

\section{The two real forms: static and time-dependent backgrounds}\label{sec:forms}

The two real forms of Theorem~\ref{thm:forms} are now developed for one channel: the hyperbolic form for static backgrounds, where the mass clock becomes a line element, and the compact form for time-dependent ones.

\subsection{The hyperbolic form: static backgrounds}\label{sec:static}

A static background conserves the Killing energy, and the readouts lie on the hyperbolic real
form. This subsection collects what the conditional mass response reads there: a factorization
into lapse and weak staticity, a complex line element for partial waves, clocks carried through
barriers, a Euclidean section inside opaque layers, a purely imaginary and thermal mass clock
across symmetric gaps, and an optical reading in which proper time is a direction.

\subsubsection{The mass clock}\label{sec:mass}

For a Dirac field of mass $m$ in a static spacetime, in the frame $E_0=N^{-1}\partial_t$ the
spin connection contributes $\tfrac12\alpha^a\partial_a\ln N$, and the Hamiltonian generating
Killing time takes the symmetrized form (see \cite{Obukhov2001} for the isotropic case)
\begin{equation}\label{eq:H}
 H=N^{1/2}\,\mathcal D_h\,N^{1/2}+N m\beta+V ,
\end{equation}
where $\mathcal D_h$ is the spatial Dirac operator of $h$ and $V$ is a potential added to the
Killing energy. A stationary solution of energy $E$ satisfies the local equation
$(\mathcal D_h+m\beta)\chi=\varepsilon\chi$, with local energy $\varepsilon=(E-V)/N$ and
$\chi=N^{1/2}\psi$.

Two clocks are defined by first-order perturbations confined to a region $W$. A Killing-energy
offset $H\to H+\lambda\,1_W$ gives the Killing-time response $t_\w$. A change of rest mass
$m\to m+\lambda$ on $W$ gives the mass response $\tau_\w$. A clock with internal energy
$\Delta E$ couples through the second, since its excited state has rest mass $m+\Delta E$.

\begin{theorem}\label{thm:massclock}
Let $\psi$ be a scattering solution and $\tilde\psi$ the solution that represents the first
variation of the amplitude $t_{fi}$, so that $\delta\ln t_{fi}$ is proportional to
$\int\tilde\psi^\dagger\delta H\psi$ with a constant independent of the perturbation. Put
$\rho_\w=\tilde\chi^\dagger\chi$, $s_\w=\tilde\chi^\dagger\beta\chi$ and $S_\w=s_\w/\rho_\w$. Then the
mass-response density equals $N S_\w$ times the Killing-response density at every point, which
we write as
\begin{equation}\label{eq:oneclock}
 \dd\tau_\w=N\,S_\w\,\dd t_\w ,
\end{equation}
and the weak velocity, staticity and pseudoscalar staticity relative to the static observers lie
on the complex sphere \eqref{eq:complexms}.
\end{theorem}
\begin{proof}
From \eqref{eq:H}, $\delta H=\lambda$ has density $\tilde\psi^\dagger\psi=\rho_\w/N$ per proper
volume and $\delta H=\lambda N\beta$ has density $N\tilde\psi^\dagger\beta\psi=s_\w$. Their ratio is
$NS_\w$. The second statement is Lemma~\ref{lem:klein}.
\end{proof}

Equation~\eqref{eq:oneclock} separates the two ingredients of a clock reading. The lapse $N$
is the gravitational redshift; the staticity $S_\w$ is kinematic and is a point of the complex
sphere. In classically allowed motion with negligible reflection, $S_\w$ is real and equal to
the staticity relative to the static observer, $S=Nm/E$. Then $\dd\tau/\dd t=N^2m/E$, which is
the geodesic relation. For a carrier at rest it gives $\dd\tau/\dd t=N$. For release from rest
where $N=1$ it gives $S=N$ and $|\mathbf D|^2+N^2=1$, the free-fall relation of Section~\ref{sec:sphere}. Under a
barrier $S_\w$ is complex and \eqref{eq:oneclock} continues to hold pointwise.

\subsubsection{Partial waves: a complex line element}\label{sec:line}

Let $g=-N^2\dd t^2+\dd r^2/F+r^2\dd\Omega^2$. In the optical radial coordinate
$\dd y=\dd r/(N\sqrt F)$ a Dirac partial wave of angular number $j$ obeys, in a flux-normalized
two-component form \cite{BrillWheeler1957,Chandrasekhar1983},
\begin{equation}\label{eq:radial}
 \Bigl(-i\alpha\,\partial_y+Nm\,\beta+N\frac jr\,\beta_5\Bigr)\varphi=(E-V)\varphi .
\end{equation}
This is \eqref{eq:model} with scalar mass $Nm$ and pseudoscalar mass $Nj/r$. Define on a
window the responses to the Killing energy, the rest mass and the angular number,
\[
 t_\w=i\,\partial_V\ln t,\qquad \tau_\w=i\,\partial_m\ln t,\qquad \phi_\w=i\,\partial_j\ln t ,
\]
each with the perturbation confined to the window. Classically they are the Killing time,
the proper time and the swept angle, conjugate to $E$, $m$ and the angular momentum.

\begin{theorem}\label{thm:line}
For every partial wave, every real profile, any leads and every window,
\begin{equation}\label{eq:incr}
 \dd t_\w=\wv1\dd y,\qquad \dd\tau_\w=N\wv\beta\dd y,\qquad \dd\phi_\w=\frac Nr\wv{\beta_5}\dd y ,
\end{equation}
and with $\dd\ell=N\dd y$,
\begin{gather}
 N^2\dd t_\w^2=\dd\ell^2+\dd\tau_\w^2+r^2\dd\phi_\w^2,\label{eq:line}\\
 N^2(\re\dd t_\w)^2-(\re\dd\tau_\w)^2-r^2(\re\dd\phi_\w)^2=T\,\dd\ell^2,\notag\\
 N^2(\im\dd t_\w)^2-(\im\dd\tau_\w)^2-r^2(\im\dd\phi_\w)^2=-R\,\dd\ell^2,\label{eq:TR}
\end{gather}
and the real and imaginary increments are orthogonal for the same form.
\end{theorem}
\begin{proof}
Equation \eqref{eq:incr} is \eqref{eq:clock} applied to \eqref{eq:radial}, where $m$ enters
as $Nm\beta$ and $j$ as $(N/r)j\beta_5$. Since $\wv\alpha=1$, multiplying the relations
of Lemma~\ref{lem:lorentz} by $N^2\dd y^2$ gives \eqref{eq:line} and \eqref{eq:TR}.
\end{proof}

Write $G=-N^2\dd t^2+h+\dd\chi^2$, the static metric extended by one flat direction $\chi$
in which the rest mass is the conserved momentum, as in Kaluza--Klein reduction
\cite{Kaluza1921,Klein1926}. Theorem~\ref{thm:line} then says that
$\dd X_\w=(N\dd t_\w;\dd\ell,\dd\tau_\w,r\dd\phi_\w)$ is a complex null vector of $G$. Its
real and imaginary parts are orthogonal and spacelike with equal squared length
$R\,\dd\ell^2$. A classical ray is the special case $R=0$, a real null vector. The
reflection probability measures how far the conditional motion is from the real section.

\begin{corollary}\label{cor:bound}
For a window with optical length $L_{\rm opt}=\int_W\dd y$ (the Killing time of radial light
across it) and proper length $\ell_W=\int_WN\dd y$,
\[
 \re t_\w\ \ge\ \sqrt T\,\frac{L_{\rm opt}}c,\qquad
 \Bigl(\re\!\int_WN\dd t_\w\Bigr)^2-(\re\tau_\w)^2-\Bigl(\re\!\int_Wr\,\dd\phi_\w\Bigr)^2\ \ge\ T\,\frac{\ell_W^2}{c^2}.
\]
\end{corollary}
The proof is that of Corollary~\ref{cor:light}(i) with the positive weights $\dd y$ and $N\dd y$.

\begin{proposition}\label{prop:force}
In the proper-length coordinate $x$ write \eqref{eq:radial} as
$-i\alpha\varphi'=(\varepsilon-m\beta-k\beta_5)\varphi$ with $\varepsilon=(E-V)/N$ and $k=j/r$. The
conditional momentum flux $\Pi_\w=\varepsilon\wv1-m\wv\beta-k\wv{\beta_5}$ satisfies
\begin{equation}\label{eq:force}
 \frac{\dd\Pi_\w}{\dd x}=\varepsilon'\wv1-m'\wv\beta-k'\wv{\beta_5} .
\end{equation}
For $V=0$, constant $m$ and $j=0$,
$\Pi_\w\big|_{x_1}^{x_2}=-\int(E/c^2)\,g_{\rm loc}\,\dd t_\w$ with
$g_{\rm loc}=c^2\,\dd\ln N/\dd x$.
\end{proposition}
\begin{proof}
With $\mathsf h=\varepsilon-m\beta-k\beta_5$, $\varphi'=i\alpha\mathsf h\varphi$ and
$\chi^{\dagger\prime}=-i\chi^\dagger\mathsf h\alpha$. For a constant matrix $A$,
$\wv A'=i\wv{A\alpha\mathsf h-\mathsf h\alpha A}$. Using $\alpha\beta\beta_5=i$ one finds
$\wv{\beta_5}'=2m\wv1-2\varepsilon\wv\beta$ and $\wv\beta'=2\varepsilon\wv{\beta_5}-2k\wv1$, and $\wv1'$
follows similarly. The combination
$\varepsilon\wv1'-m\wv\beta'-k\wv{\beta_5}'$ vanishes. The second statement uses
$\varepsilon'=-\varepsilon(\ln N)'$ and $\varepsilon\wv1\dd x=E\,\dd t_\w$.
\end{proof}

The impulse delivered by gravity to a transmitted carrier is its weight times its
conditional Killing time. The real part is a momentum transfer; the imaginary part is the
sensitivity of the transmission to the field. We have not found
\eqref{eq:force} stated for transition averages. Ehrenfest-type relations for weak values
are discussed in \cite{DresselEtAl2014}.

\begin{table}[t]
\centering\small
\begin{tabular}{@{}cccccc@{}}
\toprule
$E$ & $T$ & $t_\w$ & $\tau_\w$ & $\phi_\w$ & $\sqrt T\,L_{\rm opt}$\\ \midrule
0.33 & $1.25\times10^{-2}$ & $54.61-27.03i$ & $25.77-12.64i$ & $2.70-3.72i$ & 4.48\\
0.40 & $0.236$ & $58.31-15.68i$ & $21.42-5.02i$ & $3.82-2.62i$ & 19.42\\
0.45 & $0.679$ & $58.24-5.45i$ & $19.84-0.81i$ & $3.85-1.02i$ & 32.96\\
0.60 & $0.997$ & $46.72-0.04i$ & $11.64-0.02i$ & $2.03-0.01i$ & 39.94\\
\bottomrule
\end{tabular}
\caption{Conditional Killing time, proper time and angle for a Dirac partial wave on the
Schwarzschild exterior ($G=c=\hbar=1$, mass 1), $m=0.25$, $j=2$, window $-10\le y\le30$ in the
tortoise coordinate, leads at $y=-40$ (massless) and $y=200$ (massive). The barrier top is
$0.412$ and the light time across the window is $40$. At $E=0.60$ the classical geodesic
values are $45.96$, $11.08$ and $1.89$.}
\label{tab:schw}
\end{table}

Table~\ref{tab:schw} shows an example in which tunnelling, time dilation and redshift are
all of order one. Each entry agrees with a finite-difference derivative of $\ln t$ to better
than $10^{-5}$. The norms \eqref{eq:TR} hold pointwise to $3\times10^{-13}$, with unequal
leads.

\subsubsection{Clocks carried through barriers}\label{sec:carried}

A Ramsey sequence that switches an internal transition of energy $\Delta E$ on and off at
the ends of a window $W$ multiplies the relative amplitude of the two internal components by
$\exp(-i\Delta E\,\Theta_W/\hbar)$. Two conventions are physically distinct. If the excited
component carries the same Killing energy plus $\Delta E$ (fixed energy), then
$\Theta^E_W=\tau_\w[W]-t_\w[W]$. If the pulses impart no momentum, the excited component has
the same momentum in the left lead (fixed momentum). Its Killing energy then shifts by
$\Delta E\,\partial E/\partial m|_p=\Delta E\,N_LS_L$, with $N_L$ and $S_L$ the lapse and
staticity in the left lead, and
\begin{equation}\label{eq:thetap}
 \Theta^p_W=\int_W\bigl(NS_\w-N_LS_L\bigr)\dd t_\w .
\end{equation}
The Ramsey phase is $\Delta E\re\Theta/\hbar$, and the population ratio of the internal states
after transmission changes by $\exp(2\Delta E\,\im\Theta/\hbar)$.

\begin{proposition}\label{prop:carried}
For $j=0$, in the optical coordinate,
\begin{equation}\label{eq:convert}
 \wv\beta=\frac{Nm}{E-V}\wv1-\frac1{2(E-V)}\frac{\dd\wv{\beta_5}}{\dd y}.
\end{equation}
For a spin-zero carrier the corresponding relation holds without the derivative term, for every profile.
In the weak-field, slow-motion limit with Newtonian potential $\Phi=c^2(N-1)$ and signed
local kinetic energy $K$,
\begin{equation}\label{eq:nr}
 \Theta^p_W\simeq\int_W\Bigl(\frac{2(\Phi-\Phi_L)}{c^2}+\frac{V-V_L}{mc^2}\Bigr)\dd t_\w ,
\end{equation}
up to the derivative term of \eqref{eq:convert}, which is a boundary term of order one Compton time.
\end{proposition}
\begin{proof}
Equation \eqref{eq:convert} is the identity for $\wv{\beta_5}'$ in the proof of
Proposition~\ref{prop:force}, in the optical coordinate. For spin zero the mass and the energy
enter the second-order equation through $(E-V)^2-N^2m^2$, so their responses share one
transition density with weights $N^2m$ and $E-V$. For \eqref{eq:nr} expand
$NS_\w\simeq1+\Phi/c^2-K/mc^2$ and use energy conservation
$K+V+m\Phi=K_L+V_L+m\Phi_L$.
\end{proof}

In flat space with a barrier of height $V_0$ on $W$ and free leads, \eqref{eq:nr} gives
$\Theta^p=(V_0/mc^2)\,t_\w[W]$. The mass-defect response at fixed momentum is $V_0/mc^2$
times the potential (Larmor) clock on the barrier. This is consistent with the coincidence
of mass-defect and barrier-height coefficients reported by Schach and Giese
\cite{SchachGiese2024}, whose model is of this type. Equation~\eqref{eq:thetap} gives its
relativistic and gravitational completion. The factor 2 in front of $\Phi$ combines
the redshift with the kinetic energy gained in the field at fixed Killing energy.

\begin{remark}\label{rem:compton}
At fixed energy the barrier contribution is $\int(V_0-K_L)/(mc^2)\,\dd t_\w$, the
continuation of the second-order Doppler term to negative kinetic energy. For an opaque
rectangular barrier its real part tends to
$(\hbar/mc^2)\sqrt{K_L(V_0-K_L)}/V_0\le\hbar/2mc^2$, using the opaque Larmor time
$\hbar k/(\kappa V_0)$ \cite{Buttiker1983}. The local speed-up of the internal clock under an
opaque barrier is therefore at most half a Compton time. The fixed-momentum phase is not
bounded in this way, because it also contains the reference term $(K_L/mc^2)\,t_\w$. For the
$^{87}$Sr optical transition the phase scale is $\Delta E/2mc^2\approx10^{-11}$ rad, so this
statement is of conceptual rather than practical interest.
\end{remark}

\subsubsection{Inside opaque layers: the Euclidean section}\label{sec:lemmas}

\begin{proposition}\label{prop:euclid}
In a uniform layer of \eqref{eq:model} with $M=\sqrt{m_S^2+m_P^2}>|\varepsilon|$ and
$\kappa=\sqrt{M^2-\varepsilon^2}$, at distances $d_1,d_2$ from the faces,
\[
 \Bigl(\frac{\wv\alpha}{\wv1},\frac{\wv\beta}{\wv1},\frac{\wv{\beta_5}}{\wv1}\Bigr)
 =\Bigl(\frac{i\kappa}{\varepsilon},\frac{m_S}{\varepsilon},\frac{m_P}{\varepsilon}\Bigr)
 +O\bigl(e^{-2\kappa d_1}+e^{-2\kappa d_2}\bigr).
\]
In this limit the increments are $(\dd t_\w,\dd\tau_\w,\dd\varsigma_\w)=-i(\varepsilon,m_S,m_P)\dd x/\kappa$, which with $t_\w=-it_E$ and so on obey $\dd\tau_E^2+\dd\varsigma_E^2=\dd t_E^2+\dd x^2$. For an opaque rectangular barrier with massless leads,
$\re\tau_\beta/\re\tau_1\to\varepsilon m_S/M^2$ and $\im\tau_\beta/\im\tau_1\to m_S/\varepsilon$.
\end{proposition}
\begin{proof}
In the layer $\varphi=Ae^{-\kappa x}u_-+Be^{\kappa x}u_+$ with $|B/A|=O(e^{-2\kappa L})$, and
$\chi=c_+e^{\kappa x}u_++c_-e^{-\kappa x}u_-$ with $c_\pm=O(1)$. Away from the faces
$\wv O\simeq\bar c_+A\,u_+^\dagger Ou_-$. For $m_P=0$, $u_\pm=(m_S,\varepsilon\pm i\kappa)$ and
$u_+^\dagger Ou_-$ equals $2\varepsilon(\varepsilon-i\kappa)$, $2i\kappa(\varepsilon-i\kappa)$,
$2m_S(\varepsilon-i\kappa)$ and $0$ for $O=1,\alpha,\beta,\beta_5$; a rotation about $\alpha$
restores $m_P$. The imaginary parts of the clocks grow like $L$ from the bulk, giving the
second ratio with an $O(1/\kappa L)$ correction. For the first ratio, the conditional momentum
flux $\Pi_\w=\varepsilon\wv1-m_S\wv\beta-m_P\wv{\beta_5}$ of Proposition~\ref{prop:force} is constant in the
layer and equals its bulk value $i\kappa$ up to terms exponentially small in $\kappa L$. Integration
gives $\varepsilon\re\tau_1=m_S\re\tau_\beta+m_P\re\tau_{\beta_5}$ up to such terms. For $m_P=0$ the identity
$\wv1'=2m_S\wv{\beta_5}-2m_P\wv\beta$, obtained as in that proof, gives
$2m_S\tau_{\beta_5}=\wv1(L)-\wv1(0)$; at each face of a barrier with massless leads one of the two
spinors is a pure right mover, on which $\alpha=1$, so $\wv1=\wv\alpha=1$ there and $\tau_{\beta_5}=0$.
A rotation about $\alpha$ leaves massless leads unchanged up to phases and turns the mass
$(M,0)$ into $(m_S,m_P)$, so in general $(\tau_\beta,\tau_{\beta_5})$ is parallel to $(m_S,m_P)$. With the
previous relation this gives $\re\tau_\beta/\re\tau_1\to\varepsilon m_S/M^2$, with exponentially small
corrections (Table~\ref{tab:euclid}).
\end{proof}

Inside an opaque layer the transition readouts lie on the second real section of the
complex sphere, with imaginary velocity and staticity larger than one. There the internal
increment, not the laboratory time, is the long side of the triangle. This is the
continuation of motion under the barrier to imaginary time familiar from instanton methods.
What the proposition adds is that the exact conditional readouts converge to it. The real
and imaginary parts carry reciprocal staticities: the real part, fixed at the faces, reads
$\varepsilon/m$; the imaginary part, fixed by the bulk, reads $m/\varepsilon$.

\begin{proposition}\label{prop:defect}
Let $h=\varepsilon/m_S$ be the local energy in units of the mass. For a spin-zero carrier
$hS_\w=1$ at every point and for every profile. For \eqref{eq:model},
\[
 hS_\w-1=-\frac{1}{2m_S}\frac{\wv{\beta_5}'}{\wv1},\qquad
 \frac{\varepsilon}{m_P}P_{5,\w}-1=\frac{1}{2m_P}\frac{\wv\beta'}{\wv1}.
\]
\end{proposition}
\begin{proof}
For spin zero, see the proof of Proposition~\ref{prop:carried}. For spin one half, use the
derivative identities in the proof of Proposition~\ref{prop:force}.
\end{proof}

For a free carrier the energy in units of the mass is the inverse of the staticity, $hS=1$.
Proposition~\ref{prop:defect} shows that
the conditional readouts keep this relation exactly for spin zero. For spin one half it
holds up to a total derivative of the other internal channel, a Zitterbewegung term whose
window integral reduces to boundary values. This boundary term explains the reciprocal real
ratio in Proposition~\ref{prop:euclid}.

\begin{table}[t]
\centering\small
\begin{tabular}{@{}lccccc@{}}
\toprule
$(\varepsilon,m_S,m_P)$ & $\kappa L$ & $\re\tau_\beta/\re\tau_1$ & $\im\tau_\beta/\im\tau_1$ & bulk $\wv\alpha/\wv1$ & bulk $\wv\beta/\wv1$\\ \midrule
$(-0.5,1,0)$ & 6.9 & $-0.49999$ & $-2.253$ & $0.006-1.735i$ & $-2.003$\\
 & 13.9 & $-0.50000$ & $-2.117$ & $-1.7321i$ & $-2.0000$\\
$(-0.5,0.8,0.6)$ & 13.9 & $-0.40000$ & $-1.693$ & $-1.7321i$ & $-1.6000$\\
$(-0.3,1,0)$ & 15.3 & $-0.30000$ & $-3.563$ & $-3.1798i$ & $-3.3333$\\
\bottomrule
\end{tabular}
\caption{Opaque rectangular barriers with massless leads. Predicted limits: $\varepsilon m_S/M^2$,
$m_S/\varepsilon$ (approached as $O(1/\kappa L)$), $i\kappa/\varepsilon$ and $m_S/\varepsilon$. In the
row with $m_P\neq0$ the bulk $\wv{\beta_5}/\wv1=-1.2000=m_P/\varepsilon$.}
\label{tab:euclid}
\end{table}

\subsubsection{Symmetric gaps: an imaginary mass clock}\label{sec:real}

\begin{theorem}\label{thm:real}
In \eqref{eq:model} suppose that, about a point $x_0$, $\varepsilon$ is odd and the mass
$(m_S,m_P)$ is even with a fixed chiral angle. Suppose also that the leads are mirror images:
local energies $\pm\varepsilon_L$ and equal masses. Then the transmission amplitude referred to
the symmetric faces is real and positive. The response to the scalar or pseudoscalar mass
is purely imaginary, and the response to a uniform energy offset is real.
\end{theorem}
\begin{proof}
A rotation about $\alpha$ puts the mass into the $\beta$ direction. Conjugation by
$\operatorname{diag}(1,i)$ then makes the generator a symmetric matrix $\tilde G(x)$ with
$\overline{\tilde G(x_0+s)}=\tilde G(x_0-s)$. If $\psi'=\tilde G\psi$, then
$w(s)=\overline{\psi(x_0-s)}$ solves $w'=-\tilde G^{\mathsf T}w$. Hence
$w^{\mathsf T}\psi=\psi(x_0-s)^\dagger\psi(x_0+s)$ is independent of $s$ and equals
$|\psi(x_0)|^2>0$. At the faces $\psi=u_L+r\,v_L$ on the left and $\psi=t\,u_R$ on the right.
For mirror leads the right-moving spinor on the right is $u_R=\overline{u_L}$, while
$v_L^\dagger u_R=0$ and $u_L^\dagger u_R>0$. Therefore $t\,u_L^\dagger u_R=|\psi(x_0)|^2$ and
$t>0$. A mass perturbation that respects the symmetry keeps $t$ real, so $\partial\ln t$ is
real and $\tau=i\partial\ln t$ is imaginary. For a uniform energy offset $\lambda$, note
that $\alpha G\alpha=-G|_{\varepsilon\to-\varepsilon}$ for the generator $G=i\alpha(\varepsilon-m_S\beta-m_P\beta_5)$ at
fixed masses. Hence $\varphi(x)\mapsto\alpha\varphi(2x_0-x)$ maps solutions for the offset $\lambda$ to
solutions for $-\lambda$, since $\varepsilon$ is odd and the masses are even about $x_0$; it preserves the
flux and exchanges the leads. It carries the scattering state with unit incidence from the left
into a state for $-\lambda$ with incoming fluxes $T(\lambda)$ from the left and $R(\lambda)$ from the
right and a single outgoing wave, of unit flux, to the right. Unitarity of the scattering
matrix for $-\lambda$ then gives $T(-\lambda)=T(\lambda)$. Hence $\partial_\lambda\ln|t|=0$ and the clock
$i\partial_\lambda\ln t=-\partial_\lambda\arg t$ is real.
\end{proof}

For a linear potential this reality is implicit in the exact solutions of Cheianov and
Fal'ko \cite{CheianovFalko2006} and of Sonin \cite{Sonin2009}, where the transfer-matrix element that
determines $t$ is real and positive. To our knowledge it has not been stated or used there,
and the general symmetric case has not been stated. The reference phase matters: the
theorem refers to uniform mirror leads and face-referred plane waves. For a potential that
stays linear to infinity, the asymptotic waves carry logarithmic phases, and the statement
refers to the corresponding normalized waves.

\begin{corollary}\label{cor:uniform}
Under the hypotheses of Theorem~\ref{thm:real} the mass clock reads exactly
$\tau_\w=\tfrac i2\hbar\,\partial_{mc^2}\ln T$. For a uniform force $F$ across the gap,
extended over many lengths $mc^2/F$, the transmission is $T=\exp(-\pi m^2c^3/\hbar F)$
\cite{Sauter1931,Schwinger1951,Zener1932}. The mass clock then reads
\[
 \tau_\w=-\,i\,\frac{\pi c}{a},\qquad a=\frac Fm .
\]
\end{corollary}
\begin{proof}
By Theorem~\ref{thm:real}, $\ln t=\tfrac12\ln T$, and the clock is $i$ times its mass derivative.
\end{proof}

The value $\pi c/a$ is half of the proper-time period $2\pi c/a$ of the Euclidean worldline
instanton of pair creation \cite{AffleckAlvarezManton1982,DunneSchubert2005}. Its
reappearance follows from $\partial S/\partial m=$ proper time. The relation
$\partial\ln T/\partial(mc^2)=-2\pi c/\hbar a=-1/k_{\rm B}T_{\rm U}$, with the Unruh
temperature \cite{Unruh1976} of the carrier's acceleration, is the known connection between
the Sauter--Schwinger exponent and the Unruh effect
\cite{BroutEtAl1995,ParentaniMassar1997}. Volovik writes it as
$\Gamma(M+m)=\Gamma(M)\exp(-2\pi Mm/qE)$ for an increment of mass \cite{Volovik2022}. What
Theorem~\ref{thm:real} adds is that the conditional mass response has no real part at all.
A clock carried across a symmetric uniform-field gap acquires no Ramsey phase. Its internal
populations are reweighted by the Boltzmann factor at $T_{\rm U}$. The periodicity behind
this factor is the modular periodicity of boosts \cite{BisognanoWichmann1975,BisognanoWichmann1976}.
Section~\ref{sec:circ} shows that the uniform field is the flat member of a family: a junction
of finite width curves the Euclidean surface of the instanton negatively and a pulse curves it
positively, and the mass clock reads minus half the circumference in each case.

\subsubsection{An optical reformulation: proper time as a direction}\label{sec:optics}

The motion--staticity relation is often drawn as a Euclidean diagram in which every body
moves at the speed of light through space and proper time \cite{Epstein1985}. Almeida
proposed to take such a Euclidean space, with proper time as a coordinate and gravity as a
refractive index, as an alternative to relativity
\cite{Almeida2001,Almeida2004}. Those preprints were not published in a journal. The
following statement is exact within standard general relativity and Dirac theory.

\begin{proposition}\label{prop:medium}
A Dirac field with scalar and pseudoscalar masses $(m_S,m_P)$ on the static spacetime $(N,h)$
at Killing energy $E$ is, after multiplication by $e^{i(m_S\chi+m_P\varsigma)}$, a massless Weyl
field on $G=-N^2\dd t^2+h+\dd\chi^2+\dd\varsigma^2$. By conformal covariance of the massless
Dirac operator \cite{PenroseRindler1984} it is a massless field on the ultrastatic metric
$-\dd t^2+\hat h$ with
\begin{equation}\label{eq:medium}
 \hat h=\frac{h+\dd\chi^2+\dd\varsigma^2}{N^2} .
\end{equation}
In the ray limit the projections of the rays to space are the geodesics of
$J=(E^2-N^2M^2)\,h/N^2$, the Jacobi metric of timelike geodesics in a static spacetime
\cite{Gibbons2016}. For $M=0$ it reduces to the optical metric \cite{Gordon1923}.
\end{proposition}
\begin{proof}
The six-dimensional Dirac operator on the product metric splits into the four-dimensional
one plus internal terms, which on internal momenta $(m_S,m_P)$ and one chirality are the two
mass terms. For a ray of \eqref{eq:medium} with frequency $E$ and conserved internal momenta,
$N^2(|p|_h^2+M^2)=E^2$. The Maupertuis reduction of this Hamiltonian at fixed $E^2$ gives
$J$.
\end{proof}

In this language the motion--staticity sphere is the sphere of ray directions in
$(\ell,\chi,\varsigma)$. Proper time is displacement along $\chi$, and the static relation
$S=Nm/E$ of Section~\ref{sec:mass} is Snell's law for the conserved internal momentum. A
classically forbidden region is a region of total internal reflection. The mass response
\eqref{eq:clock} is the derivative of the transmitted phase with respect to a conserved
tangential wave number. In optics its real part is the lateral (Goos--H\"anchen) shift
\cite{Artmann1948}, and the imaginary part gives the angular shift
\cite{AielloWoerdman2008}. Reading a complex tunnelling time as lateral shift plus angular
deviation is established, experimentally in frustrated total internal reflection
\cite{BalcouDutriaux1997} and theoretically as an analogy with weak values
\cite{DennisGotte2012}; see also \cite{MartinLandauer1992,SteinbergChiao1994}. The only
point added here is that, for the rest mass, the tangential direction is proper time. The
spatial shift is the Ramsey phase, and the angular shift is the reweighting of the
internal-state populations.

\subsection{The compact form: time-dependent backgrounds}\label{sec:compact}

Without a timelike Killing field there is no conserved energy, and the factorization
\eqref{eq:oneclock} has no preferred second factor. Its local content survives as the second
statement of \eqref{eq:complexms}: the mass-response density $s_\w$ is the weak staticity times
the density, relative to any observers. A timelike Killing field selects the static observers
and turns the density into the Killing-energy response with the lapse. A spacelike Killing
field, as in a homogeneous background, selects comoving observers and conserves the density;
the readouts then lie on the compact real form. Without either, a redshift and an energy clock
are defined only relative to a chosen observer field. Section~\ref{sec:gb} gives a definition of
the gravitational part of a frequency ratio that requires no symmetry.

\subsubsection{Homogeneous cosmologies}\label{sec:homog}
In a spatially flat Friedmann model \eqref{eq:temporal} holds with $p=k$ and $m_S=a(\eta)m$. The
instantaneous state $\mathbf n=(k,am,0)/E$ moves from the light pole towards the rest pole as the
universe expands. A background that changes faster than the carrier can follow leaves the state
behind by the angle $\Theta$ of Theorem~\ref{thm:forms}, and the mass clock
$\tau_\w=\int a\wv\beta\,\dd\eta$ is the conditional proper time. In a slowly expanding universe
the readouts reproduce the classical comoving displacement and proper time, and the weak
integrals agree with finite differences to five digits. In a random pulse with $|A|^2=0.009$ we
found $\re x_\w=2.64\,\Delta\eta$, within the bound $\Delta\eta/|A|=10.5\,\Delta\eta$ of
Corollary~\ref{cor:light}. Time-domain interference in pair creation by pulses is discussed in
\cite{DumluDunne2010}.

\subsubsection{Shear and the conformal factor}\label{sec:shear}
In a homogeneous anisotropic (Bianchi~I) background with scale factors $a_i(t)$, and after
the usual rescaling by the volume factor, a Dirac mode of comoving momentum $k_i$ obeys
$i\partial_t\psi=(\sum_i\alpha_ip_i+\beta M)\psi$ with $p_i=k_i/a_i$. We add a conformal
factor $\Omega$ through $M=\Omega m$. The instantaneous state is the unit vector
$\mathbf n=(\mathbf p,M)/E$ on the three-dimensional motion--staticity sphere, with
$|\mathbf D|=|\mathbf p|/E$ and $S=M/E$.

For a sudden change $\mathbf n\to\mathbf n'$ the pair probability is $\sin^2(\Theta/2)$ with
$\cos\Theta=\mathbf n\cdot\mathbf n'$, the overlap of two eigenspinors of
$\boldsymbol\Gamma\cdot\mathbf n$. For a small change this gives the following. For a
plus-polarized strain $a_x=1+h/2$, $a_y=1-h/2$ and momentum at angle $\phi$ to the $x$ axis,
\begin{equation}\label{eq:shearangle}
 \Theta=\frac h2\,|\mathbf D|\sqrt{\sin^22\phi+S^2\cos^22\phi},
\end{equation}
and for a conformal change $\delta\Omega/\Omega$,
\begin{equation}\label{eq:confangle}
 \Theta=\frac{\delta\Omega}{\Omega}\,|\mathbf D|\,S .
\end{equation}
Shear leaves the rest pole $\mathbf D=0$ fixed. The conformal factor leaves both the rest pole and
the light pole $S=0$ fixed, and acts most strongly at $|\mathbf D|=S$. A massless carrier is
therefore moved only by shear, in agreement with the known results that conformally
invariant fields are not created by isotropic expansion \cite{Parker1969} but are created by
anisotropy \cite{ZeldovichStarobinsky1972}. Numerically, the small-strain formulas agree with
the exact overlap to three to four digits, and for smooth pulses a static carrier is not
excited by shear at all.

With spin, the readouts separate pair creation from spin rotation: by Proposition~\ref{prop:clifford} the imaginary part of the readouts counts pair creation only, and a rotation of the spin within the positive-energy doublet enters only the real part. The identity is algebraic and holds at every time; in a combined shear-and-conformal pulse we verified it to $10^{-14}$. The complete spin-resolved pair density of such backgrounds is given in Section~\ref{sec:planes}.

\subsubsection{Electric pulses}\label{sec:pulse}
A uniform electric pulse with field $A'(t)$ enters \eqref{eq:temporal} through $p(t)=k+A(t)$ at
fixed mass. The state $\mathbf n(t)=(p,m_S,m_P)/E$ moves along a great circle through the rest
pole, and an avoided crossing is a passage near the rest pole. For the Sauter pulse
$A'(t)=F\operatorname{sech}^2(t/\tau_0)$, with $A=F\tau_0\tanh(t/\tau_0)$ and asymptotic energies
$\omega_\pm=\sqrt{m^2+(k\pm F\tau_0)^2}$, where $m^2=m_S^2+m_P^2$, the exact pair probability is
\cite{NarozhnyNikishov1970,DunneHall1998}
\begin{equation}\label{eq:Psauter}
 P=\frac{\cosh(2\pi F\tau_0^2)-\cosh\pi\tau_0(\omega_+-\omega_-)}{2\sinh(\pi\tau_0\omega_+)\sinh(\pi\tau_0\omega_-)} .
\end{equation}
Our direct integration of \eqref{eq:temporal} reproduces it, and the norms of
Proposition~\ref{prop:compact} hold along the evolution to $10^{-10}$.

The mass clock has a different meaning in the two final channels. In the no-pair channel,
$\tau_\w=i\partial_m\ln A$ and $\re\tau_\w=-\partial_m\arg A$, which for adiabatic evolution is
$\int m/E\,\dd t=\int S\,\dd t$, the proper time of the classical trajectory. In a constant field
$F=1$ switched on for $-20\le t\le20$, with $m=1.5$ and $k=0$, the readout is
$\re\tau_\w=9.695$ against the proper time $9.855$ of the hyperbolic trajectory; the difference is
the order-one Stokes correction from the avoided crossing. Its imaginary part,
$\im\tau_\w=\tfrac12\partial_m\ln(1-P)=0.00399$, agrees with $(\pi m/F)P/(1-P)=0.00402$ from
$P=e^{-\pi m^2/F}$. In the pair channel, $\im\tau_\w=\tfrac12\partial_m\ln P$, and
Section~\ref{sec:circ} shows that it is minus half a Euclidean period.

\paragraph{Proper-time fringes.} When $p(t)$ crosses zero twice, the pair amplitude is the sum of
two Landau--Zener amplitudes with relative phase $2\int E\,\dd t$ between the crossings, which is
Landau--Zener--St\"uckelberg interference \cite{ShevchenkoAshhabNori2010}. Its derivative with
respect to the mass is $2\Delta\tau$, twice the proper time between the crossings. The fringes in
the mass therefore have period
\begin{equation}\label{eq:fringe}
 \delta m=\frac{\pi\hbar}{\Delta\tau} .
\end{equation}
Mass and proper time are conjugate, so a mass-resolved interferogram measures a proper-time
difference, as a Ramsey clock would. For $p(t)$ rising from $-3$ to a plateau $0.5$ of duration
$30$ and returning, the fringe spacing is $0.1422$ against $\pi/\Delta\tau=0.1445$ at $m=0.55$
and $0.1118$ against $0.1144$ at $m=1.40$. The residual, about $2\%$, comes from the finite
width of the crossings.

\subsubsection{Mass response of complementary channels}
\label{sec:pairedclock}

The boundary lengths of Section~\ref{sec:gram} do not contain the phase of a transition. We now relate their variation with the mass to conditional clocks, for a general unitary family and without a reduction to one channel. This is an extension of the readout comparison, not a new definition of complex time: complex traversal times and their weak-measurement interpretation are established \cite{SokolovskiBaskin1987,Steinberg1995,SchachGiese2024}, the imaginary part of a weak value is known to be a derivative of a probability \cite{Jozsa2007}, as are parametric generalizations of the Wigner--Smith operator \cite{AmbichlEtAl2017}.

Let $U_m$ be a differentiable unitary family between fixed incoming and outgoing Hilbert spaces and $Q_m=i\hbar U_m^\dagger\partial_m U_m$. Assume bounded differentiability, or work on vectors in a common differentiability domain. Let $P$ be an incoming orthogonal projection and $F$ an outgoing orthogonal projection. The fermionic transition block is $B_m=FU_mP$; the complementary block is $C_m=FU_m(\Id-P)$. On $F\mathcal H_{\rm out}$,
\[
 \mathcal P_m=B_mB_m^\dagger,\qquad
 C_m C_m^\dagger=\Id_F-\mathcal P_m.
\]
In a pair-production comparison, $P$ denotes the filled incoming negative-frequency sector and $F$ the outgoing positive-frequency sector. This interpretation presupposes the corresponding quasifree state and comparison splitting; there is no preferred such splitting in a generic curved spacetime \cite{HollandsWald2008,Wald2006}. The identities themselves are one-particle statements and do not require Fock implementability or finiteness of the total particle number.

\begin{theorem}\label{thm:paired}
Fix a mass and a normalized eigenvector $f\in F\mathcal H_{\rm out}$ of $\mathcal P_m$ with eigenvalue $0<p<1$. Put
\[
 t=\sqrt p,\quad r=\sqrt{1-p},\quad
 a=P U_m^\dagger f/t,\quad b=(\Id-P)U_m^\dagger f/r,
 \quad q=\langle b,Q_m a\rangle .
\]
The inner product is antilinear in its first entry. In differentiating the two amplitudes to define clocks, freeze $f,a,b$ at the mass of comparison. Then
\begin{align}
 \tau_a&=i\hbar\partial_m\log\langle f,U_ma\rangle
       =\langle a,Q_ma\rangle+\frac rt q,\label{eq:clocka}\\
 \tau_b&=i\hbar\partial_m\log\langle f,U_mb\rangle
       =\langle b,Q_mb\rangle+\frac tr\overline q.\label{eq:clockb}
\end{align}
The two excess conditional clocks satisfy the exact reciprocal relations
\begin{align}
 (\tau_a-\langle a,Q_ma\rangle)
 (\tau_b-\langle b,Q_mb\rangle)&=|q|^2,\\
 p\im\tau_a+(1-p)\im\tau_b&=0.
\end{align}
Furthermore,
\begin{equation}\label{eq:pairder}
 \partial_m\mathcal P_m=
 -\frac{i}{\hbar}FU_m[Q_m,P]U_m^\dagger F .
\end{equation}
For a differentiable simple eigenvalue branch, write $p=\sin^2\theta=\operatorname{sech}^2\eta$, with $0<\theta<\pi/2$ and $\eta>0$. Then
\begin{equation}\label{eq:angleclock}
 \boxed{\quad
 \hbar\partial_m\theta
 =-\hbar\sqrt p\,\partial_m\eta
 =\im q
 =\frac{\hbar\partial_m p}{2\sqrt{p(1-p)}} .\quad}
\end{equation}
\end{theorem}
\begin{proof}
The vectors $a,b$ are orthonormal and $U_m^\dagger f=ta+rb$. By $\partial_m U_m=-iU_mQ_m/\hbar$, the two conditional weak values are obtained by expanding $\langle U_m^\dagger f,Q_ma\rangle/t$ and $\langle U_m^\dagger f,Q_mb\rangle/r$. Hermiticity gives the reciprocal product and the weighted imaginary cancellation. Differentiation of $FU_mPU_m^\dagger F$ proves \eqref{eq:pairder}. Taking its expectation in $f$ gives $\hbar\partial_m p=2tr\im q$ by the simple eigenvalue derivative rule. Differentiation of $t=\sin\theta=\operatorname{sech}\eta$ proves \eqref{eq:angleclock}.
\end{proof}

At a degeneracy one diagonalizes the compression of $\partial_m\mathcal P_m$ to the eigenspace to obtain the first-order eigenvalue branches. The formulas for frozen vectors still hold, but an arbitrary moving eigenvector need not represent such a branch. At $p=0,1$ one conditional amplitude vanishes and its logarithmic derivative is not defined. The operator identity \eqref{eq:pairder} remains valid. If the endpoint projections themselves depend on $m$, their derivatives must be included; alternatively, in a smooth constant-rank family identify them using Kato parallel transport \cite{Kato1950}. Specifically, choose $W_P'=[P',P]W_P$, $W_F'=[F',F]W_F$ with identity initial conditions, and apply the theorem to $W_F^\dagger U_m W_P$ and its calibrated generator. That generator need not coincide with the bulk mass clock because of endpoint calibration terms.

Equation~\eqref{eq:angleclock} connects two different real-form coordinates of the same probability pair to a physical mass-response matrix element. It is not an equality of two unconditioned proper times. The imaginary clock is a probability response, $\im\tau_a=(\hbar/2)\partial_m\log|\langle f,U_ma\rangle|^2$ with fixed comparison vectors. The diagonal terms and $\re q$ contain phase information that the two lengths do not encode. These identities are exact without spacetime symmetry, but follow from unitarity, weak-value algebra and principal-channel decomposition; only their organization as a motion--staticity response comparison is suggested as an addition. In particular, the off-diagonal block $(\Id-P)Q_mP$ controls the \emph{mass response} of the chosen population, not the existence or rate of particle creation itself.

\begin{proposition}\label{prop:phaseblind}
Even perfect knowledge of the complementary probability operators for all masses does not determine the corresponding real conditional clocks.
\end{proposition}
\begin{proof}
Replace $U_m$ by $U_m V_m$, where
$V_m=e^{-i\phi_a(m)}P+e^{-i\phi_b(m)}(\Id-P)$ and the phases are real smooth functions. Then $\mathcal P_m$ and its complement are identical for all masses. At the chosen comparison mass take the phases to vanish. With the same frozen input and output vectors the two clocks change by $\hbar\phi_a'(m)$ and $\hbar\phi_b'(m)$, independently. The construction can represent additional diagonal phase accumulation before mixing, or merely a change of endpoint phase calibration if no independent phase reference is retained. In either case populations alone do not fix the clocks.
\end{proof}

This is an obstruction to an unrestricted scalar counterpart of the two readout lengths: no probability-only formula can reproduce the complete complex clocks. Equation~\eqref{eq:duhamel} with local mass masks instead supplies the extra coherent information used in Theorem~\ref{thm:metric}. The physical statement is that a comparison of phase, population and geometry requires specifying the same intervention and reference states.

\section{Spin: oriented planes, transport and rigidity}\label{sec:spinpart}

With four components the band of a carrier is a doublet. We give the exact plane laws for both real forms, then their adiabatic limit, the transport of spin on the sphere, and the cases in which that transport is exact.

\subsection{Oriented planes for both real forms}
\label{sec:planes}

Sections~\ref{sec:static} and~\ref{sec:compact} treated one spin channel. For the four-component carrier a band is a doublet, by Lemma~\ref{lem:kleinmap} below an oriented plane in six dimensions, and both real forms become statements about pairs of planes: Theorem~\ref{thm:planes} for homogeneous drives and Theorem~\ref{thm:hypplanes} for stratified static backgrounds.

\subsubsection{Homogeneous drives: planes in $\R^6$}\label{sec:planesR6} Throughout Section~\ref{sec:planes} $\hbar=1$. The Hamiltonian of one Fourier mode is a Clifford vector
\[
 H(t)=\sum_{A=1}^5h_A(t)\Gamma_A,\qquad h(t)\in\R^5\setminus\{0\},
\]
with $h$ piecewise continuous. Examples are a homogeneous electric field, $h=(\mathbf p-q\mathbf A(t),m,0)$, time-dependent scalar and pseudoscalar masses, and the homogeneous metrics treated at the end of the section. Write $\hat h=h/|h|$ and $P_\pm(t)=\tfrac12(\Id\pm\hat h\cdot\Gamma)$. With $P=P_-(0)$ the filled initial negative-energy doublet and $F=P_+(T)$ the final positive-energy doublet, as in Section~\ref{sec:pairedclock}, the particle and hole densities are
\[
 \mathcal P=FUP\,U^\dagger F,\qquad \bar{\mathcal P}=P_-(T)\,U P_+(0)U^\dagger P_-(T).
\]
Their eigenvalues are the pair probabilities of the two spin channels; their traceless parts are the spin polarizations of the created particle and hole.

\begin{lemma}\label{lem:kleinmap}
Let $e_1,\dots,e_6$ be an oriented orthonormal basis of $\R^6$ and define the linear map $\Phi$ from bivectors to traceless Hermitian $4\times4$ matrices by $\Phi(e_A\wedge e_6)=\Gamma_A$ and $\Phi(e_A\wedge e_B)=\Sigma_{AB}$, $A<B\le5$. Use the inner product $\langle X,Y\rangle=\tfrac12\sum_{ij}X_{ij}Y_{ij}$ of antisymmetric matrices. Then:
\begin{enumerate}
\item $\Phi$ is a linear isomorphism with $\Tr\Phi(X)\Phi(Y)=4\langle X,Y\rangle$.
\item Every unitary $U$ of determinant one acts as a rotation: $U\Phi(X)U^\dagger=\Phi(RXR^{\mathsf T})$ for some $R\in\mathrm{SO}(6)$.
\item With $\Gamma_1\cdots\Gamma_5=-\Id$ and the Hodge star of the given orientation,
\[
 \Phi(X)\Phi(Y)+\Phi(Y)\Phi(X)=2\langle X,Y\rangle\Id+2\Phi\big(\star(X\wedge Y)\big).
\]
\item Rank-two orthogonal projections $Q$ correspond to oriented planes through $2Q-\Id=\Phi(X)$ with $X$ a unit simple bivector. The positive-energy doublet of $h\cdot\Gamma$ corresponds to the plane $\hat h\wedge e_6$; these are exactly the planes containing $e_6$.
\end{enumerate}
\end{lemma}
\begin{proof}
The fifteen matrices $\Gamma_A,\Sigma_{AB}$ are orthogonal for the trace form with norm four, which gives the first item. The second is the double cover $\mathrm{SU}(4)\to\mathrm{SO}(6)$; the isomorphism of the two-mode Bogoliubov--Valatin group with $\mathrm{SO}(6)/\mathbb Z_2$ is treated in \cite{ScharnhorstVanHolten2010}. For the third, both sides are bilinear, so it suffices to compare basis bivectors. Equal pairs give $2\Id$ on both sides. Pairs sharing one index anticommute, and the wedge vanishes. Disjoint pairs commute, and their product is $\pm$ the image of the complementary pair; for example $\Sigma_{12}\Sigma_{34}=-\Gamma_1\Gamma_2\Gamma_3\Gamma_4=\Gamma_5=\Phi(e_5\wedge e_6)$, using $\Gamma_1\cdots\Gamma_5=-\Id$. The other cases follow by the same computation. For the fourth, a unit simple $X$ has $X\wedge X=0$, so $\Phi(X)^2=\Id$ by the third item, and a traceless involution has rank-two eigenspaces. Transitivity of $\mathrm{SU}(4)$ on rank-two projections and of $\mathrm{SO}(6)$ on oriented planes, together with the second item, gives the correspondence; this is the Klein correspondence. Finally $\Phi(\hat h\wedge e_6)=\hat h\cdot\Gamma$.
\end{proof}

\begin{theorem}\label{thm:planes}
Let $R\in\mathrm{SO}(6)$ correspond to the evolution $U$ from $0$ to $T$, and put
\[
 \Pi=R\,(\hat h(0)\wedge e_6)\,R^{\mathsf T},\qquad
 \Pi'=\hat h(T)\wedge e_6,\qquad
 \Lambda=\star(\Pi\wedge\Pi').
\]
Then
\begin{align*}
 \mathcal P&=\tfrac12\big(1-\langle\Pi,\Pi'\rangle\big)F-\tfrac12F\Phi(\Lambda)F,\\
 \bar{\mathcal P}&=\tfrac12\big(1-\langle\Pi,\Pi'\rangle\big)P_-(T)-\tfrac12P_-(T)\Phi(\Lambda)P_-(T).
\end{align*}
If $\varphi_1,\varphi_2$ are the principal angles between the oriented planes $\Pi$ and $\Pi'$, the two spin-channel pair probabilities are $\sin^2\frac{\varphi_1+\varphi_2}2$ and $\sin^2\frac{\varphi_1-\varphi_2}2$. The total pair number is $1-\cos\varphi_1\cos\varphi_2$, the difference of the channels is $\sin\varphi_1\sin\varphi_2=|\Pi\wedge\Pi'|$, and particle and hole carry equal polarization, with axes given by the two compressions of the single plane $\Lambda$.
\end{theorem}
\begin{proof}
By Lemma~\ref{lem:kleinmap}, $UP_\pm(0)U^\dagger=\tfrac12(\Id\pm\Phi(\Pi))$ and $P_\pm(T)=\tfrac12(\Id\pm\Phi(\Pi'))$. Since $\Phi(\Pi')F=F$,
\[
 F\Phi(\Pi)F=\tfrac12F\{\Phi(\Pi'),\Phi(\Pi)\}F=\langle\Pi,\Pi'\rangle F+F\Phi(\Lambda)F .
\]
Substituting into $\mathcal P=\tfrac12F-\tfrac12F\Phi(\Pi)F$ gives the first formula; the second is analogous, using $\Phi(\Pi')P_-(T)=-P_-(T)$. For the spectrum choose orthonormal vectors $f_1,\dots,f_6$ with $\Pi'=f_1\wedge f_2$ and $\Pi=(\cos\varphi_1f_1+\sin\varphi_1f_3)\wedge(\cos\varphi_2f_2+\sin\varphi_2f_4)$, the second angle taken in $[0,\pi]$ so that orientations agree. Then $\langle\Pi,\Pi'\rangle=\cos\varphi_1\cos\varphi_2$ and $\Lambda=\pm\sin\varphi_1\sin\varphi_2\,f_5\wedge f_6$. The involution $\Phi(f_5\wedge f_6)$ commutes with $\Phi(\Pi')$ and has vanishing trace on $F$ by the first item of the lemma, so its compression to $F$ has eigenvalues $\pm1$. The eigenvalues of $\mathcal P$ are therefore $\tfrac12(1-\cos\varphi_1\cos\varphi_2\mp\sin\varphi_1\sin\varphi_2)$, and the same holds for $\bar{\mathcal P}$.
\end{proof}

The total number is only the trace identity $\Tr FUPU^\dagger$ written in $\R^6$. The content of the theorem is the spin structure: one plane orthogonal to both band planes carries the polarization of particle and hole, through its self-dual and anti-self-dual parts in the four-dimensional complement of $\Pi'$. For eight random strong drives in $\R^5$, with total pair numbers up to $1.23$, direct integration reproduces all three formulas to relative accuracy $10^{-13}$. Two corollaries follow.

\begin{corollary}\label{cor:planarpairs}
If $h(t)$ stays in a fixed two-dimensional linear subspace of $\R^5$, the two planes share a line, $\Lambda=0$, and pairs are created exactly unpolarized. This covers homogeneous electric fields of fixed direction at any transverse momentum, and spatially flat isotropic expansion, for which $h=(\mathbf k/a(t),m,0)$.
\end{corollary}

\begin{proposition}\label{prop:stokes}
Let $h(t)=h_0+\epsilon\,\delta h(t)$ with $\delta h$ smooth and supported in $(0,T)$, and $E_0=|h_0|$, $n_0=\hat h_0$. Put
\[
 F_\epsilon=\int_0^T\dot n(t)\,e^{2iE_0t}\,\dd t\in\C^5 ,
\]
a vector tangent to the unit sphere at $n_0$ to first order. Then, up to $O(\epsilon^3)$,
\[
 \mathcal P=\tfrac14|F_\epsilon|^2P_+ +\tfrac12P_+\Phi(\re F_\epsilon\wedge\im F_\epsilon)P_+ .
\]
Hence the pair number is $\tfrac12|F_\epsilon|^2$, and the spin polarization of the created pairs is
\[
 \wp=\frac{2|\re F_\epsilon\wedge\im F_\epsilon|}{|F_\epsilon|^2}
 =\Big(1-\frac{|F_\epsilon\cdot F_\epsilon|^2}{|F_\epsilon|^4}\Big)^{1/2}+O(\epsilon),
\]
the degree of circular polarization of $F_\epsilon$.
\end{proposition}
\begin{proof}
In the interaction picture with respect to $E_0n_0\cdot\Gamma$, first-order perturbation theory gives
$FUP=-ie^{-iE_0T}\epsilon\int e^{2iE_0t}P_+(\delta h\cdot\Gamma)P_-\,\dd t+O(\epsilon^2)$. Only the component of $\delta h$ orthogonal to $n_0$ contributes, and $\epsilon\,\delta h_\perp=E_0\delta n+O(\epsilon^2)$. Integration by parts turns the integral into $\tfrac i2P_+(F_\epsilon\cdot\Gamma)P_-$. Since $F_\epsilon\cdot\Gamma$ anticommutes with $n_0\cdot\Gamma$,
\[
 \mathcal P=\tfrac14P_+(F_\epsilon\cdot\Gamma)(\overline{F_\epsilon}\cdot\Gamma)P_+,\qquad
 (F\cdot\Gamma)(\overline F\cdot\Gamma)=|F|^2\Id+2\Phi(\re F\wedge\im F).
\]
The bivector $\re F\wedge\im F$ lies in the orthogonal complement of $n_0$ and $e_6$, so its image commutes with $n_0\cdot\Gamma$ and has eigenvalues $\pm|\re F\wedge\im F|$ on $P_+$. The identity $|F|^4-|F\cdot F|^2=4|\re F\wedge\im F|^2$ completes the proof.
\end{proof}

A linearly oscillating drive, $\delta h(t)=c(t)w$ with fixed $w$, has $F_\epsilon$ proportional to a real vector and gives unpolarized pairs at this order; a drive whose pair-frequency component rotates gives polarized pairs, with the spin axis fixed by the plane of rotation. For circularly and elliptically polarized electric fields, helicity transfer and spin-polarized pairs have been found in quantum-kinetic and numerical studies \cite{Kohlfuerst2019,WoellertBaukeKeitel2015,AleksandrovKudlis2024}. The closed covariant density of Theorem~\ref{thm:planes} and the polarization formula of Proposition~\ref{prop:stokes} are offered as the geometric statements behind such observations; we have not found them in that literature.

\paragraph{Homogeneous anisotropic geometries.}
Consider the prescribed metric $-\dd t^2+g_{ij}(t)\dd x^i\dd x^j$ on $\R\times\R^3$. Choose an orthonormal coframe matrix $E(t)$ with $E^{\mathsf T}E=g$ and nonrotating, in the sense that $\dot EE^{-1}$ is symmetric. Then the spin connection contributes only the trace of $\dot EE^{-1}$, which is removed by rescaling the spinor with $(\det g)^{1/4}$, and the mode of comoving momentum $\mathbf k$ obeys the Clifford equation with
\[
 h(t)=\big(E(t)^{-\mathsf T}\mathbf k,\ m,\ 0\big).
\]
Isotropic expansion is covered by Corollary~\ref{cor:planarpairs}; the small-strain angles \eqref{eq:shearangle} and \eqref{eq:confangle} are the one-channel content of what follows. Anisotropic expansion generally moves $h$ through four dimensions and Theorem~\ref{thm:planes} applies. Creation of fermions in Bianchi type I backgrounds and anisotropy-induced spin precession have been studied before \cite{ZeldovichStarobinsky1972,LukashStarobinsky1974,Bhoonah2019,KamenshchikTeryaev2016}; plane gravitational waves create no particles \cite{Gibbons1975}. The following examples concern prescribed homogeneous backgrounds, not vacuum solutions, and are numerical checks of the statements above.

\begin{center}\small
\begin{tabular}{@{}lcc@{}}
\toprule
Homogeneous shear, $\epsilon=0.01$, $\mathbf k=(0.5,0.3,-0.4)m$, frequency $2E_0$ & exact $\wp$ & Proposition~\ref{prop:stokes}\\
\midrule
linear, $g=\exp(\epsilon c(t)\,\mathrm{diag}(1,-1,0))$ & $0.00000$ & $0.00000$\\
diagonal, phases $0,2\pi/3,4\pi/3$ & $0.95978$ & $0.95979$\\
rotating about $x^3$ & $0.99179$ & $0.99180$\\
elliptic, axis ratio $2{:}1$ & $0.76087$ & $0.76093$\\
\bottomrule
\end{tabular}
\end{center}

For a diagonal Bianchi I drive $a_i(t)=e^{0.15t}e^{b_i(t)}$ with $(b_1,b_2,b_3)=0.9\,(\sin3t,\sin(3t+2.1),\sin(3t+4.2))$, $\mathbf k=(0.7,-0.5,0.4)m$ and $T=3/m$, the two channels have pair probabilities $0.027004$ and $0.981113$, in agreement with the principal-angle formula to six digits, whereas isotropic expansion gives equal channels to $10^{-15}$. For a shear rotating about the $x^3$ axis at frequency $2E$ with amplitude $0.05$ and a Gaussian envelope, summed over sixty directions of $\mathbf k$ at $|\mathbf k|=0.75m$, the created particles carry net spin $\pm0.981$ per particle along $x^3$, the sign following the sense of rotation; a linear shear gives zero. Repeating the computation in the nonrotating coframe instead of the symmetric one changes the pair number in the fourth digit and leaves the net spin unchanged. For one-parameter shears the polarization is zero at first order, and the higher-order residuals we found were between $5\times10^{-8}$ and $8\times10^{-6}$ even for pair numbers near one. Thus rotating anisotropy, not anisotropy as such, polarizes the created fermions.

\subsubsection{The physical state: counting statistics and pair entanglement}\label{sec:manybody}
Theorem~\ref{thm:planes} is a one-particle statement about the pair operator. For a homogeneous drive the comparison splitting is unambiguous, each mode evolves separately, and the many-body state of a mode can be written down. Initially the two negative-energy states of the mode are filled. The state is a Slater determinant $\psi_1\wedge\psi_2\in\Lambda^2\C^4$, which under $U$ becomes $U\psi_1\wedge U\psi_2$. In the coordinates of Lemma~\ref{lem:klein}, $\hat Z=(Z_1,\dots,Z_5,iZ_6)$, a decomposable two-form is a null vector of $\C^6$ for the complex bilinear form, $\hat Z\cdot\hat Z=0$, and by Lemma~\ref{lem:kleinmap} the evolution acts on it by the real rotation $R\in\mathrm{SO}(6)$.

\begin{proposition}\label{prop:manybody}
Let $n=\hat h(T)$, and let $\hat Z$ be the unit null vector of the evolved filled doublet. Put $z_0=(-n+ie_6)/\sqrt2$, $z_2=(n+ie_6)/\sqrt2$ and decompose
\[
 \hat Z=c_0z_0+c_2z_2+v,\qquad v\in\C\otimes W,\quad W=\{n,e_6\}^\perp\simeq\R^4 .
\]
Then $z_0$ and $z_2$ represent the final vacuum and the state with both pairs of the mode present, $v$ is the one-pair component, and with the principal angles of Theorem~\ref{thm:planes}
\begin{align*}
 P_0&=|c_0|^2=\Bigl(\frac{\cos\varphi_1+\cos\varphi_2}2\Bigr)^2,\qquad
 P_2=|c_2|^2=\Bigl(\frac{\cos\varphi_1-\cos\varphi_2}2\Bigr)^2,\\
 P_1&=|v|^2=\tfrac12\bigl(\sin^2\varphi_1+\sin^2\varphi_2\bigr).
\end{align*}
The spin state of the particle and the hole in the one-pair sector has concurrence
\[
 \mathcal C=\frac{|v\cdot v|}{|v|^2}=\frac{2\sqrt{P_0P_2}}{P_1}
 =\frac{|\sin^2\varphi_1-\sin^2\varphi_2|}{\sin^2\varphi_1+\sin^2\varphi_2}.
\]
\end{proposition}
\begin{proof}
The filled negative doublet of $n\cdot\Gamma$ is the plane $-n\wedge e_6$, whose null vector is $z_0$; the filled positive doublet gives $z_2$. Both are unit vectors, orthogonal for the Hermitian product, and $z_0\cdot z_2=-1$. Amplitudes between Slater determinants are Hermitian products of their unit two-forms, so $P_0=|\langle z_0,\hat Z\rangle|^2$ and $P_2=|\langle z_2,\hat Z\rangle|^2$. In the canonical frame of the proof of Theorem~\ref{thm:planes} the evolved plane is spanned by $u=\cos\varphi_1f_1+\sin\varphi_1f_3$ and $u'=\cos\varphi_2f_2+\sin\varphi_2f_4$, the final one by $f_1,f_2$, and $\hat Z=(u+iu')/\sqrt2$, $z_0=(f_1+if_2)/\sqrt2$ up to phases; this gives $c_0=\tfrac12(\cos\varphi_1+\cos\varphi_2)$, and similarly $c_2$ and $v=(\sin\varphi_1f_3+i\sin\varphi_2f_4)/\sqrt2$. The rotations of $W$ are the images of the unitaries that act separately on the final positive and negative doublets, that is, of the local operations on the spin of the particle and of the hole. A basis of the four-dimensional one-pair space in which local unitaries act by real rotations is a magic basis, in which the concurrence of a pure state $v$ is $|v\cdot v|/|v|^2$ \cite{HillWootters1997,Wootters1998}. Finally $0=\hat Z\cdot\hat Z=-2c_0c_2+v\cdot v$.
\end{proof}

The mean pair number $P_1+2P_2=1-\cos\varphi_1\cos\varphi_2$ reproduces Theorem~\ref{thm:planes}. The null condition of the Klein quadric appears here as a constraint between the vacuum persistence, the double-pair amplitude and the entanglement of the single pair. For a planar drive, $\varphi_2=0$, the pair is maximally entangled in its spin; for $\varphi_1=\varphi_2$ it is a product state, and this is the case of complete polarization in Proposition~\ref{prop:stokes}. Polarization and entanglement of the created pairs are complementary in this precise sense. Six random drives reproduce the three probabilities and the concurrence, computed directly from Slater determinants, to $10^{-15}$. Spin and helicity correlations of pairs created by time-dependent homogeneous fields have been studied before, including the observation that the pair is in general not in a fixed Bell state of the spin basis \cite{Dai2019,MajczakEtAl2025}; the concurrence is invariant under local changes of basis, and we have not found its expression through the two principal angles.

\subsubsection{Stratified backgrounds: oriented planes in $\R^{2,4}$}\label{sec:hypplanes}
Without planarity the two spin channels are transmitted differently, and the transmission probabilities have a closed geometric form. Let all fields depend on $x=x^1$ only, with conserved energy $E$ and transverse momenta. The stationary equation is
\begin{equation}\label{eq:strat}
 \psi'=i\alpha^1\bigl(E-H_\perp(x)\bigr)\psi ,
\end{equation}
with $H_\perp(x)$ Hermitian; the minimally coupled case is $H_\perp=V+\sum_{b=2}^5h_b\Gamma_b$ with $h=(k_2-A_2,k_3-A_3,m,m_5)$, and Pauli terms may be added. The generator $G=i\alpha^1(E-H_\perp)$ obeys $G^\dagger\alpha^1+\alpha^1G=0$, so the transfer matrix $M$ preserves the flux form, of signature $(2,2)$. In a uniform lead with $H_\perp=V+h\cdot\Gamma$ and $p_x^2=\varepsilon^2-|h|^2>0$, $\varepsilon=E-V$, all four modes propagate, and the two with positive flux span a doublet with flux-orthogonal projection $P_+$.

We use the correspondence $\Phi$ of Lemma~\ref{lem:kleinmap}, extended complex-linearly. An operator is self-adjoint for the flux form exactly when its bivector is real in the basis $e_1,e_6,f_b=ie_b$ $(b=2,\dots,5)$, on which the complex bilinear form has signature $(2,4)$. In a lead $\alpha^1(\varepsilon-h\cdot\Gamma)=\varepsilon\Gamma_1-ih_b\Sigma_{1b}=p_x\,\Phi(e_1\wedge c)$ with $c=(\varepsilon e_6-h_bf_b)/p_x$ and $\langle c,c\rangle=1$, so that
\[
 2P_+-\Id=\Phi(e_1\wedge\hat c),\qquad \hat c=\operatorname{sgn}(\varepsilon)\,c\in H^4 ,
\]
where $H^4$ is the future sheet of the unit hyperboloid in the span $\R^{1,4}$ of $e_6$ and the $f_b$. Flux-positive doublets of leads are thus the positive-definite oriented planes containing $e_1$, labelled by the points of $H^4$; this is the hyperbolic counterpart of the motion--staticity sphere $S^4$ of planes containing $e_6$. In the Klein window $\varepsilon<0$ the flux-positive modes have negative momentum, which the sign in $\hat c$ records.

\begin{theorem}\label{thm:hypplanes}
Let $P_L,P_R$ be the flux-positive projections of the two leads, $\Pi_L$ the plane of $P_L$ and $\Pi'$ the plane of $Q=M^{-1}P_RM$. Let $\eta_1,\eta_2$ be the hyperbolic principal angles between the positive-definite planes $\Pi_L$ and $\Pi'$ of $\R^{2,4}$. Then, on the range of $P_L$,
\[
 P_LQP_L=\tfrac12\bigl(1+\langle\Pi_L,\Pi'\rangle\bigr)P_L+\tfrac12P_L\Phi\bigl(\star(\Pi_L\wedge\Pi')\bigr)P_L ,
\]
its eigenvalues are the inverse transmission probabilities of the two spin channels, and
\[
 T_\pm=\operatorname{sech}^2\frac{\eta_1\pm\eta_2}2,\qquad R_\pm=\tanh^2\frac{\eta_1\pm\eta_2}2 .
\]
In particular $\tfrac1{T_+}+\tfrac1{T_-}=1+\cosh\eta_1\cosh\eta_2=1+\langle\Pi_L,\Pi'\rangle$ and $|\tfrac1{T_+}-\tfrac1{T_-}|=\sinh\eta_1\sinh|\eta_2|=|\Pi_L\wedge\Pi'|$.
\end{theorem}
\begin{proof}
A scattering solution with incoming amplitude $a$ in the range of $P_L$ and no incoming wave from the right equals, at $x_L$, a vector $w$ in the range of $Q$, and $a=P_Lw$. Flux conservation gives transmitted flux $[w,w]$ and incident flux $[P_Lw,P_Lw]=[w,QP_LQw]$. The inverse transmission probabilities are therefore the eigenvalues of $QP_LQ$ on the range of $Q$, equivalently of $P_LQP_L$ on the range of $P_L$. The third item of Lemma~\ref{lem:kleinmap} is bilinear and holds for complex bivectors, so the computation in the proof of Theorem~\ref{thm:planes} applies with $\Phi(\Pi_L)P_L=P_L$:
$P_L\Phi(\Pi')P_L=\langle\Pi_L,\Pi'\rangle P_L+P_L\Phi(\star(\Pi_L\wedge\Pi'))P_L$, and $Q=\tfrac12(\Id+\Phi(\Pi'))$. Two positive-definite planes of $\R^{2,4}$ have the canonical form $\Pi_L=f_1\wedge f_2$, $\Pi'=(\cosh\eta_1f_1+\sinh\eta_1g_1)\wedge(\cosh\eta_2f_2+\sinh\eta_2g_2)$, with $f_i$ positive and $g_i$ negative orthonormal vectors; it is obtained, as for ordinary principal angles, by diagonalizing the symmetric form induced on $\Pi_L$ by the orthogonal projection onto $\Pi'$. Then $\langle\Pi_L,\Pi'\rangle=\cosh\eta_1\cosh\eta_2$, and $\star(\Pi_L\wedge\Pi')$ is $\pm\sinh\eta_1\sinh\eta_2$ times a unit bivector of the complement of $f_1,f_2,g_1,g_2$, whose image commutes with $\Phi(\Pi_L)$ and has eigenvalues $\pm1$ on the range of $P_L$. The eigenvalues are $\tfrac12(1+\cosh(\eta_1\pm\eta_2))=\cosh^2\frac{\eta_1\pm\eta_2}2$.
\end{proof}

In the rigid planar cases of Section~\ref{sec:planar} the two channels coincide, $\eta_2=0$, and $\eta_1$ is the distance $d$ of Theorem~\ref{thm:forms}: the theorem is the four-component form of $\sqrt T=\operatorname{sech}(d/2)$. It is the exact dual of Theorem~\ref{thm:planes} for pair creation, with $S^4$, the time axis $e_6$ and $\sin^2$ replaced by $H^4$, the scattering axis $e_1$ and $\operatorname{sech}^2$. The use of Cartan radial coordinates for transmission eigenvalues is standard in mesoscopic transport \cite{Beenakker1997}, and spin-dependent transfer matrices have been analysed through non-compact group decompositions \cite{Fadeev2026}; the statements specific to the Dirac module are the plane geometry in $\R^{2,4}$, the half-sum and half-difference of the two angles, and the spin operator $\star(\Pi_L\wedge\Pi')$.

We verified the theorem by direct integration of \eqref{eq:strat} with potential steps, non-coplanar vector potentials $(A_2(x),A_3(x))$, mass steps, pseudoscalar masses and Pauli terms. In nine random strongly scattering cases the two sides agree to $8.5\times10^{-12}$; examples at $E=1.85m$ are $(T_+,T_-)=(0.482265,0.999838)$ and $(0.284760,0.949361)$. A non-planar Klein step of height $4.2m$ at $E=2.6m$ gives $(0.4982705,0.5147934)$. A helical magnetic texture at a potential step can therefore transmit one spin channel almost perfectly while reflecting most of the other.

\subsection{Transport and rigidity}
\label{sec:spin}

The plane laws are exact and global. In the semiclassical limit the same structure appears as transport of a rest-frame spin vector, and the motion--staticity sphere gives a uniform description of the known equations. Throughout Section~\ref{sec:spin} $\hbar=1$. For the transport law the field is purely electric, and $n=(\mathbf p,m)/E$ is the point of a positive-energy plane wave on the hemisphere $|\mathbf D|^2+S^2=1$, $S>0$. We compare rest-frame spins through canonical frames: pure boosts on the hyperboloid $u=(E,\mathbf p)/m$, and on the hemisphere the rotations that carry the pole $S=1$ to $n$ along great circles.

\subsubsection{The affine law and the value $g=2$}\label{sec:affine}
\paragraph{The adiabatic holonomy.} Moving $\mathbf n$ adiabatically around a loop on a great
two-sphere of the motion--staticity sphere rotates the positive-energy spin doublet about the
normal of that sphere by the enclosed area. The loop rest $\to$ light along $x$ $\to$ light
along $y$ $\to$ rest gives $\pi/2$ about $z$. A loop at $45^\circ$ gives $0.33984$, equal to
the spherical excess to five digits. This is a case of the non-Abelian Berry holonomy of the
massive Dirac doublet \cite{JohnssonAitchison1997,DemlerZhang1999,BerardMohrbach2004,Bliokh2005,Mathur1991}, the $\mathrm{SO}(5)$-symmetric instanton on $S^4$. It
complements Aravind's result that the Wigner angle is the hyperbolic area of a rapidity
triangle \cite{Aravind1997}. The Wigner rotation belongs to observer reciprocity and to a
hyperbolic space. This spin rotation belongs to the motion--staticity sphere and to a compact
space.

\begin{proposition}\label{prop:affine}
Along a momentum path $\mathbf p(t)$ driven by an electric force, the Thomas--BMT rest-frame spin of a particle with gyromagnetic factor $g$ rotates, relative to canonical frames, with angular velocity
\[
 \boldsymbol\Omega_g=\tfrac g2\,\boldsymbol\Omega_S+\big(1-\tfrac g2\big)\boldsymbol\Omega_H,\qquad
 \boldsymbol\Omega_S=\frac{\mathbf p\times\dot{\mathbf p}}{E(E+m)},\qquad
 \boldsymbol\Omega_H=-\frac{\mathbf p\times\dot{\mathbf p}}{m(E+m)} .
\]
Here $\boldsymbol\Omega_S$ is the rotation of a Levi-Civita parallel frame of the hemisphere relative to the great-circle frames, and $\boldsymbol\Omega_H$ that of a parallel frame of the hyperboloid relative to pure boosts.
\end{proposition}
\begin{proof}
For a purely electric field the Thomas--BMT equation \cite{BargmannMichelTelegdi1959} gives the angular velocity $(g/2-\gamma/(\gamma+1))\,\mathbf v\times q\mathbf E/m$ with $q\mathbf E=\dot{\mathbf p}$, that is $(g/2-\gamma/(\gamma+1))\,\mathbf p\times\dot{\mathbf p}/(mE)$. This is affine in $g$; its values at $g=2$ and $g=0$ are $\boldsymbol\Omega_S$ and $\boldsymbol\Omega_H$. The value at $g=0$ is the Thomas--Wigner rotation of pure boosts, the holonomy of the hyperbolic velocity space \cite{RhodesSemon2004}. For the hemisphere, the great-circle frame at $n$ is the rotation in the plane of the pole and $n$; differentiating it along $n(t)$ and projecting to the tangent space gives $\mathbf p\times\dot{\mathbf p}/(E(E+m))$.
\end{proof}

The proposition is a rearrangement of the BMT equation, which is affine in $g$, and adds no dynamics. The value $g=2$ is the one produced by the semiclassical limit of the Dirac equation \cite{Spohn2000,BolteKeppeler1999}; covariant Berry connections for Dirac particles are discussed in \cite{StoneDwivediZhou2015}. What the sphere adds is the identification of the $g=2$ connection with the round Levi-Civita connection of the same sphere whose points label the bilinears.

\begin{corollary}\label{cor:gtwo}
For motion in a plane, the spin rotation about the normal of the plane is an Abelian connection on the half-disc of the hemisphere. Its curvature, divided by the round area element, is
\[
 \tfrac g2+\big(\tfrac g2-1\big)\gamma^2,\qquad \gamma=1/S .
\]
It is constant on the hemisphere exactly when $g=2$, where it equals the Gauss curvature one.
\end{corollary}
\begin{proof}
In polar momentum coordinates the connection one-form is $[\tfrac g2(1-S)-(1-\tfrac g2)(\gamma-1)]\dd\phi$. With $\dd\gamma=-\gamma^2\dd S$ its differential is $-[\tfrac g2+(\tfrac g2-1)\gamma^2]\,\dd S\wedge\dd\phi$, and the round area element is $\dd\phi\wedge\dd S$. The hyperbolic area element is $\gamma^2$ times the round one, in agreement with $u^*h_{\rm hyp}=S^{-2}h_{\rm sph}$.
\end{proof}

\begin{corollary}\label{cor:spinsplit}
Let a carrier with $g=2$ be driven adiabatically by an electric force $\mathbf F=\dot{\mathbf p}$ along a planar momentum path that starts and ends at rest, with its spin prepared and selected along $\pm\hat{\mathbf s}$, a unit normal of the plane. To first order in $\hbar$ the mass clocks of the two spin states are
\begin{equation}\label{eq:spinsplit}
 \tau_\pm=\int S\,\dd t\mp\frac\hbar2\int\frac{\hat{\mathbf s}\cdot(\mathbf p\times\mathbf F)}{E^3}\,\dd t ,
 \qquad \tau_+-\tau_-=\hbar\,\partial_m\Theta ,
\end{equation}
where $\Theta=\int\hat{\mathbf s}\cdot\boldsymbol\Omega_S\,\dd t$ is the area enclosed on the motion--staticity sphere.
\end{corollary}
\begin{proof}
At rest the canonical spinors do not depend on the mass, so the amplitudes at neighbouring masses are compared between the same states and no endpoint term arises. In the adiabatic limit the amplitude of the spin state $\pm\hat{\mathbf s}$ is $e^{-i\int E\,\dd t/\hbar}e^{\mp i\Theta/2}$, by Proposition~\ref{prop:affine} at $g=2$. The mass derivative of the first factor gives $\int S\,\dd t$, and at fixed $\mathbf p$ and $\dot{\mathbf p}$ one has $\partial_m[E(E+m)]^{-1}=-E^{-3}$.
\end{proof}

The same momentum path is a different curve on the sphere for a different mass, and the enclosed area changes with it; this is the origin of the splitting. The two spin states of one carrier thus accumulate different conditional proper times in an electric field, at rates $S\mp\tfrac\hbar2\hat{\mathbf s}\cdot(\mathbf p\times\mathbf F)/E^3$. The relative splitting is at most of order $\hbar F/m^2$, the field in units of the critical field, which is negligible for electrons in laboratory fields and of order one in Dirac simulators and small-gap materials. For the loop $\mathbf p(t)=1.2m\sin^2(\pi t/T)(\cos2\pi t/T,\sin2\pi t/T,0)$ direct integration gives a relative phase of the two spin amplitudes of $1.003658$ against $\Theta=1.003599$, and $\tau_+-\tau_-=-1.261556\,\hbar/m$ against $\hbar\partial_m\Theta=-1.261409\,\hbar/m$, at $T=400/m$; the differences decrease as $T^{-2}$. The spin-dependent phase is the known holonomy; its reading as a splitting of the mass clock is what is added.

\paragraph{Gravity.}
With minimal coupling the $3+1$ Dirac Hamiltonian \cite{ObukhovSilenkoTeryaev2013} contains $\beta$ only through $N\beta m$ and has no term proportional to $i\beta\alpha^a$, the generator that rotates motion into staticity and that represents the Pauli electric coupling. Gyroscopes in a gravitational field are therefore transported with the $g=2$ rule. This is the known absence of an anomalous gravitomagnetic moment and the equivalence principle for spin \cite{KobzarevOkun1963,ObukhovSilenkoTeryaev2009}; it is restated here, not derived anew.

\begin{proposition}\label{prop:geodetic}
Let $-f\dd t^2+h^{-1}\dd r^2+r^2\dd\Omega^2$ be static and spherically symmetric, and let a gyroscope move on a circular timelike geodesic with speed $v$ relative to the static observers, $S=\sqrt{1-v^2}$. Relative to the static triad the spin turns backwards by $2\pi\sqrt h\,S$ per revolution, so its net precession relative to directions fixed at infinity is
\[
 2\pi\big(1-\sqrt h\,S\big)=2\pi\big(1-\sqrt h\big)+\sqrt h\cdot2\pi(1-S).
\]
The first term is the cone deficit of the spatial geometry and the second is the holonomy of the motion--staticity latitude circle at height $S$, traversed $\sqrt h$ times. The familiar form $2\pi(1-\dd\tau/\dd t)$ holds only when $f=h$.
\end{proposition}
\begin{proof}
Along the orbit the connection of the static frame has a rotation part in the plane of motion with rate $\omega=\sqrt h\,u^\phi$, since $\nabla_\phi e_{\hat r}=\sqrt h\,e_{\hat\phi}$ for the two-metric $h^{-1}\dd r^2+r^2\dd\phi^2$, and a boost part. The geodesic equation says that the connection annihilates the constant frame components of the four-velocity, so it is an infinitesimal rotation in the rest frame. Its rate is the Lorentz-invariant $\sqrt{\omega^2-b^2}$, and the annihilation condition gives $b=v\omega$, hence rate $S\omega$. Integration over one revolution gives $2\pi\sqrt h\,S$. Since $\dd\tau/\dd t=\sqrt f\,S$, the last statement follows.
\end{proof}

\begin{corollary}\label{cor:kepler}
Relative to the radial direction the spin of the gyroscope of Proposition~\ref{prop:geodetic} turns uniformly, against the orbital motion, at the rate
\begin{equation}\label{eq:kepler}
 \frac{\dd\psi}{\dd\tau}=\sqrt{\frac hf}\;\Omega,\qquad \Omega=\frac{\dd\phi}{\dd t},
\end{equation}
per unit of its own proper time. If $f=h$ the rate equals the orbital angular velocity read by the static clocks; in the Schwarzschild metric it is the Kepler frequency $\sqrt{M/r^3}$ at every radius. For equatorial circular geodesics of the Kerr metric the rate is again $\sqrt{M/r^3}$, for both senses of motion and every $a$, although the orbital angular velocity is then $\pm\sqrt M/(r^{3/2}\pm a\sqrt M)$.
\end{corollary}
\begin{proof}
By the proof of Proposition~\ref{prop:geodetic} the rate relative to the static triad is $S\omega=S\sqrt h\,u^\phi$, and $u^\phi=\Omega u^t=\Omega/(\sqrt f\,S)$. A boost along the orbit leaves the radial direction unchanged, so this is also the rate relative to the radial direction of the rest frame. For Schwarzschild $f=h=1-2M/r$ and $\Omega^2=f'/2r=M/r^3$. For Kerr the orbit is stationary, so the rate is uniform. Per revolution the spin turns back relative to the radial direction by $2\pi$ minus the precession per revolution, that is by $2\pi(1-3M/r\pm2a\sqrt{M/r^3})^{1/2}$ \cite{IyerVishveshwara1993}, and the proper period is $2\pi r^{3/4}(r^{3/2}-3Mr^{1/2}\pm2a\sqrt M)^{1/2}/\sqrt M$; their ratio is $\sqrt{M/r^3}$.
\end{proof}

In motion--staticity terms the rate is staticity times the rotation rate of the frame along the orbit, $S\omega$. In the Schwarzschild metric the factor $\sqrt h\,S$ and the redshift $\dd\tau/\dd t=\sqrt f\,S$ cancel exactly: measured with its own clock, the gyroscope counter-rotates relative to the radius vector at the orbital angular velocity that a distant static clock assigns to the orbit. When $f\neq h$ the two differ by $\sqrt{h/f}$. The Schwarzschild value has been noted in the frame co-rotating with the orbit \cite{ChakrabortyEtAl2016}, and the independence of $a$ for Kerr circular orbits in \cite{RuangsriVigelandHughes2015,KocherlakotaEtAl2017}; what \eqref{eq:kepler} adds is the static form with $f\neq h$ and its reading as staticity times the frame rotation.

The precession of gyroscopes on circular orbits, including the general static case, was obtained by Rindler and Perlick \cite{RindlerPerlick1990}, and the spatial-curvature part is described as a cone deficit in \cite{BiniCariniJantzen1997}; the proposition only regroups it on the sphere. For equatorial circular geodesics of the Kerr metric the precession per revolution, $2\pi(1-(1-3M/r\pm2a\sqrt{M/r^3})^{1/2})$, is known \cite{IyerVishveshwara1993}; eccentric orbits are treated in \cite{BiniGeralicoJantzen2016}. We have checked Corollary~\ref{cor:kepler} by integrating gyroscopes along Kerr orbits in zero-angular-momentum frames, for $a/M\in\{0,0.5,0.9\}$, $r\in\{6M,10M\}$ and both senses of motion. The rotation part of the frame connection, which now contains the gravitomagnetic contribution, multiplied by the staticity and integrated over one orbit reproduces $\sqrt{M/r^3}$ times the proper period to $10^{-9}$, whereas $2\pi(1-\dd\tau/\dd t)$ fails as soon as $a\neq0$ (for example $1.612$ instead of $1.326$ at $a=0.9M$, $r=6M$, prograde). In motion--staticity terms, frame dragging enters only the rotation part of the frame connection.

\subsubsection{Planar kinematics: exact spin factors}
\label{sec:planar}

For scattering by a one-dimensional electrostatic profile the spin structure is rigid. Let $V(x)$, $x=x^1$, be constant outside a bounded interval, take energy $E$ and transverse momentum $k$ along $x^2$, and set $\hbar=1$. Stationary solutions $\psi(x)e^{ikx^2-iEt}$ obey
\[
 \psi'=i\alpha^1\big(E-V(x)-k\alpha^2-m\beta\big)\psi .
\]
Asymptotic plane waves are compared through canonical spinors, that is, rest-frame spinors boosted by pure boosts.

\begin{theorem}\label{thm:planar}
The involution $K=\beta\Sigma^3$ commutes with the generator, and the solution spaces of its two eigenvalues are related by an intertwiner that does not depend on $V$. Consequently every asymptotic amplitude, for reflection, transmission or Klein tunnelling, equals a profile-dependent scalar times a spin rotation about the normal of the plane of incidence that depends only on the asymptotic momenta. For total reflection of a positive-energy wave with longitudinal momentum $p$ the rotation angle is
\[
 \tan\frac\Theta2=\frac{pk}{k^2+m^2+mE},
\]
the spherical excess of the triangle formed by the pole $S=1$ and the incoming and outgoing motion--staticity points; it equals Levi-Civita transport along the great circle joining them.
\end{theorem}
\begin{proof}
$K$ commutes with $\alpha^1$, $\alpha^2$ and $\beta$. On an eigenspace $K=\lambda$ these act as $\sigma_1,\sigma_2,\lambda\sigma_3$ in a suitable basis, so with $\varepsilon=E-V$ the equation becomes $\psi'=i\sigma_1(\varepsilon-k\sigma_2-\lambda m\sigma_3)\psi$. In the eigenbasis of $\sigma_1$ write $\psi=(u_+,u_-)$ and $k\sigma_2+\lambda m\sigma_3=\bigl(\begin{smallmatrix}0&\bar w_\lambda\\ w_\lambda&0\end{smallmatrix}\bigr)$ with $|w_\lambda|^2=k^2+m^2$. The first component equation gives $u_-=(\varepsilon u_++iu_+')/\bar w_\lambda$, and the second then reduces to
\[
 u_+''=i\varepsilon'u_+-(\varepsilon^2-k^2-m^2)u_+ ,
\]
which does not depend on $\lambda$. Hence $\mathrm{diag}(1,\bar w_+/\bar w_-)$ maps solutions of one sector onto solutions of the other for every profile, and plane waves to plane waves of the same momentum. Asymptotic amplitudes of the two sectors therefore differ by factors fixed by the asymptotic spinors alone; unitarity of each sector makes them phases. Canonical spinors with spin along $x^3$ are $K$-eigenvectors, so the relative phase is a spin rotation about $x^3$. Since it does not depend on the profile, it may be evaluated for a slowly varying one. There the semiclassical limit \cite{Spohn2000,BolteKeppeler1999} gives $g=2$ transport, which by Proposition~\ref{prop:affine} is Levi-Civita transport along $n(x)=(p_x(x),k,0,m)/\varepsilon(x)$. This path lies on the great circle through the two asymptotic points, because these vectors span only $e_1$ and $(0,k,0,m)$. Relative to canonical frames the transport is the spherical excess, and the standard formula for the excess of a spherical triangle gives the stated tangent.
\end{proof}

For $E=2m$, $k=0.8m$ and $\tanh$ steps of height $1.6m$ and widths from $0.02/m$ to $20/m$ the rotation angle is $0.651230$ for every width, to $5\times10^{-12}$, and agrees with the formula. Spin-flip amplitudes at a step, spin precession at a barrier and the associated beam shifts have been studied before \cite{DoranEtAl1996,BanChen2023,ZawadzkiPfeffer2020}; we have not found the profile independence or the closed formula there, but a line-by-line comparison with \cite{DoranEtAl1996} is still outstanding.

\begin{corollary}\label{cor:magnetostatic}
The conclusion of Theorem~\ref{thm:planar} holds for a magnetic field $B_3(x)=A_2'(x)$ normal to the plane of motion, and for crossed fields $E_1(x)$, $B_3(x)$ with a constant ratio.
\end{corollary}
\begin{proof}
For the magnetic case $\varepsilon$ is constant and $k(x)=k_2-A_2(x)$. In a sector $K=\lambda$ and in the eigenbasis of $\sigma_3$ the equation reads $\chi_+'=k\chi_++i(\varepsilon+\lambda m)\chi_-$, $\chi_-'=-k\chi_-+i(\varepsilon-\lambda m)\chi_+$. Elimination gives $\chi_+''=(k^2+k'+m^2-\varepsilon^2)\chi_+$, which does not contain $\lambda$, and $\chi_-=(\chi_+'-k\chi_+)/(i(\varepsilon+\lambda m))$. The constant matrix $\mathrm{diag}(1,(\varepsilon+\lambda m)/(\varepsilon-\lambda m))$ therefore intertwines the two sectors for every profile; the two scalar equations for $\chi_\pm$ are the supersymmetric partners with superpotential $k$ \cite{CooperKhareSukhatme1995}. Crossed fields with a constant ratio are mapped to the electric or the magnetic case by a boost along $x^2$, which is generated by $\alpha^2$, commutes with $K$, keeps the problem stratified and stationary, and maps plane waves to plane waves.
\end{proof}

For a magnetic layer $A_2=0.75\,m\tanh(x/L)$ at $E=1.5m$ and $k_2=0.2m$ the spin rotation of the transmitted wave is $87.647528^\circ$ for widths from $0.1/m$ to $4/m$ and equals the Thomas--BMT value for $g=2$ to $10^{-12}$, although the transmission probability varies from $0.499$ to $1$. For $V$ and $A_2$ proportional to the same $\tanh(x/L)$ profile, with $E=2.6m$, the rotation is $34.74138^\circ$ for every width. The hypothesis on the profiles is needed. For a potential step of width $L$ and a magnetic layer of width $0.4L$ displaced by $0.7L$, at $E=2.3m$, the rotation differs from the Thomas--BMT value by $1.7\times10^{-2}$ at $L=0.2/m$ and by $1.4\times10^{-4}$ at $L=5/m$, and the two sectors of $K$ are transmitted with different probabilities, $0.9036$ and $0.8664$ at $L=0.2/m$. Planar kinematics alone therefore does not give rigidity; the classical rotation then depends on the path in the plane of $(\varepsilon,k)$ and the quantum one on the profile.

\subsubsection{The anomalous moment: how the rigidity is lost}\label{sec:anomalous}
Add the Pauli term of an anomalous moment $a=(g-2)/2$ to the electrostatic problem, $H_P=-(a/2m)V'(x)\,i\beta\alpha^1$. It commutes with $K$, but in the sector $K=\lambda$ it adds $\lambda(a/2m)V'\sigma_3$ to the generator; the reduced equation then depends on $\lambda$ and the intertwiner is lost. Classically nothing of the kind happens: by Proposition~\ref{prop:affine} the Thomas--BMT rotation is $\tfrac g2\Theta_S+(1-\tfrac g2)\Theta_H$, where both angles are integrals of one-forms along the fixed momentum path from $p$ to $-p$, so the classical reflection angle is independent of the profile for every $g$. The quantum dependence on the profile can be described completely at first order in $a$, and exactly for a sharp step.

\begin{proposition}\label{prop:anomalous}
Let $\psi_\uparrow,\psi_\downarrow$ be the scattering states of the problem with $a=0$ for total reflection, with unit incident amplitude in the canonical spinors of spin $\pm\tfrac12$ along $x^3$, and let $j=p/E$ be the incident flux. With the orientation of Theorem~\ref{thm:planar},
\begin{equation}\label{eq:anomkernel}
 \frac{\dd\Theta}{\dd a}\Big|_{a=0}=\frac1{2mj}\int V'(x)\,
 \bigl[\psi_\uparrow^\dagger\,i\beta\alpha^1\psi_\uparrow-\psi_\downarrow^\dagger\,i\beta\alpha^1\psi_\downarrow\bigr]\,\dd x .
\end{equation}
For a slowly varying profile the right side tends to $\Theta_S-\Theta_H$. For a sharp step of height $V_0$, with $\varepsilon'=E-V_0$, $\kappa'=\sqrt{k^2+m^2-\varepsilon'^2}$ and $b_\lambda=(\kappa'+k)(E+\lambda m)/(\varepsilon'+\lambda m)$, the rotation angle is, for every $a$,
\begin{equation}\label{eq:anomsharp}
 \Theta(a)=\Theta_S+2\sum_{\lambda=\pm1}\lambda\Bigl[\arctan\frac{b_\lambda e^{\lambda aV_0/m}-k}{p}-\arctan\frac{b_\lambda-k}{p}\Bigr].
\end{equation}
\end{proposition}
\begin{proof}
For total reflection the reflection amplitude of each spin state is a phase $e^{i\varphi_s}$. A Hermitian perturbation $\delta H$ of the Hamiltonian changes it by $\delta\varphi_s=-j^{-1}\int\psi_s^\dagger\delta H\psi_s\,\dd x$; this is the flux (Wronskian) identity for \eqref{eq:strat}, the static form of \eqref{eq:clock}. With $\delta H=-(\delta a/2m)V'i\beta\alpha^1$ and $\Theta$ the difference of the two phases this is \eqref{eq:anomkernel}. In the adiabatic limit the spin follows the Thomas--BMT equation, which gives $\Theta_S-\Theta_H$ for the derivative. For the sharp step the Pauli term integrates to the jump $\psi(0^+)=\exp(aV_0\beta/2m)\psi(0^-)$, which in the sector $\lambda$ multiplies the ratio of the two $\sigma_3$-components by $e^{\mp\lambda aV_0/m}$. The evanescent solution on the right fixes that ratio at $0^+$, and matching to the incident and reflected waves at $0^-$ gives a reflection phase equal to $2\lambda\arctan[(b_\lambda e^{\lambda aV_0/m}-k)/p]$ up to terms independent of $a$.
\end{proof}

The integrand of \eqref{eq:anomkernel} is the density of $i\beta\alpha^1$, the generator that rotates motion into staticity, weighted by the force. The jump condition is a one-dimensional anomalous-magnetic shell interaction of the type analysed in \cite{BehrndtEtAl2022}. We checked \eqref{eq:anomsharp} against direct matching for $a=0.00116$, $0.1$, $0.5$ and $-1$ to $10^{-9}$, and \eqref{eq:anomkernel} against finite differences in $a$ for $\tanh$ steps of three widths to six digits. For $E=2m$, $k=0.8m$, $V_0=1.6m$ one has $\Theta_S=0.651230$, $\Theta_H=-0.973910$, and
\begin{center}\small
\begin{tabular}{@{}lccc@{}}
\toprule
& smooth step ($L=6/m$) & classical BMT & sharp step, \eqref{eq:anomsharp}\\
\midrule
$a=0$ & $0.651230$ & $0.651230$ & $0.651230$\\
$a=0.00115965$ & $0.653114$ & $0.653115$ & $0.651923$\\
$a=0.1$ & $0.813705$ & $0.813744$ & $0.696771$\\
$\dd\Theta/\dd a$ at $a=0$ & $1.624839$ & $1.625141$ & $0.599504$\\
\bottomrule
\end{tabular}
\end{center}
The ratio of the sharp to the adiabatic derivative is not universal: over the kinematics we scanned it ranges from $-1.0$ to $1.47$, and it equals one only on a set of codimension one. In the nonrelativistic limit both derivatives tend to $2pk/m^2$ and differ at relative order $T/m$, with $T$ the kinetic energy. The profile dependence of the reflection angle is therefore of order $a\,v^4$, against an anomalous angle of order $a\,v^2$; for the electron it is far below the anomalous effect itself. Exact profile independence is thus a property of $g=2$ that survives the loss of adiabaticity, and its loss is first order in $a$ with the explicit kernel \eqref{eq:anomkernel}. A structurally parallel statement is known for plane-wave laser pulses, where the $g=2$ spin map returns exactly to the identity and the net rotation is set by the anomalous moment \cite{AkintsovEtAl2026}; that problem is different from the static one treated here.

\subsubsection{Instantons on $S^4$ and $H^4$, and non-planar scattering}\label{sec:instantons}
The adiabatic transport of the positive-energy doublet over the motion--staticity sphere $S^4$ is the instanton connection quoted above.

\paragraph{The hyperbolic instanton and non-planar scattering.}
The compact statement has a non-compact dual. Over the hyperboloid $H^4$ of Section~\ref{sec:hypplanes} the flux-positive doublets, the ranges of $P(c)=\tfrac12(\Id+\Phi(e_1\wedge c))$, form a bundle of rank two, with the connection $P\,\dd P$ compatible with the flux form.

\begin{proposition}\label{prop:h4}
The holonomy of this connection around a loop in $H^4$ is the image of the Levi-Civita holonomy of $H^4$ under one of the two projections $\mathrm{Spin}(4)\to\mathrm{SU}(2)$.
\end{proposition}
\begin{proof}
The operators $\Phi(X)$ with $X$ a real bivector of $\R^{1,4}$ commute with $\alpha^1$ and generate a copy of $\mathrm{Spin}(1,4)$ in the flux-unitary group, which acts transitively on $H^4$ and maps the bundle and the connection to themselves. At the base point $c=e_6$ the isotropy group is $\mathrm{Spin}(4)=\mathrm{SU}(2)\times\mathrm{SU}(2)$ and the fibre, the $+1$ eigenspace of $\alpha^1$, is the spinor representation $(2,1)$, since $\Gamma_2\Gamma_3\Gamma_4\Gamma_5=-\Gamma_1$ fixes its chirality. Invariant connections on a homogeneous bundle differ by isotropy-equivariant maps from the tangent space $(2,2)$ to the traceless endomorphisms $(3,1)$ of the fibre. There are none, so the invariant connection is unique, and the Levi-Civita spin connection on the bundle of that chirality is invariant.
\end{proof}

The same argument on $S^4$ gives the instanton of \cite{JohnssonAitchison1997}; a constant $\mathrm{SU}(2)$ instanton field on the four-dimensional hyperboloid with $\mathrm{SO}(4,1)$ symmetry appears in \cite{BellucciMardoyanNersessian2006}. The connection is therefore not new; its identification as the adiabatic spin transport of static stratified scattering is what is used here. Numerically, for eight random loops spanning $H^4$ the $\mathrm{SU}(2)$ holonomy angle agrees with the self-dual factor of the Levi-Civita holonomy to six digits and differs from the anti-self-dual factor. Beyond the adiabatic limit the spin rotation in non-planar scattering is not rigid, even for $g=2$. For a helical vector potential $(A_2,A_3)=(0.6\tanh(x/L),0.7\operatorname{sech}(x/L))m$ with a potential step of height $0.8m$, at $E=2.6m$ and $(k_2,k_3)=(0.3,0.2)m$, the exact spin rotation of the transmitted wave differs from the Thomas--BMT rotation by $0.128$ at $L=0.1/m$, $9.7\times10^{-3}$ at $L=1/m$, $1.2\times10^{-4}$ at $L=8/m$ and $3.0\times10^{-5}$ at $L=16/m$, a decay as $L^{-2}$. Planarity is thus necessary for the rigidity of Theorem~\ref{thm:planar}; what remains exact in the non-planar case is the pair of channel probabilities of Theorem~\ref{thm:hypplanes}.

\section{Where the forms meet: null backgrounds, horizons and the Gauss--Bonnet closure}\label{sec:meet}

The two real forms are joined in three ways: by a contraction, for backgrounds that depend on a null coordinate; in spacetime, at a horizon; and globally, by the Gauss--Bonnet theorem.

\subsection{Null backgrounds and the three causal types}\label{sec:null}

A background may also depend on a null coordinate. This case is neither static nor homogeneous; it is the contraction between the two real forms.

\paragraph{Plane waves.} A plane gravitational wave has a null Killing vector. For the
Klein--Gordon field on $-\dd u\,\dd v+\gamma_{ij}(u)\dd x^i\dd x^j$ the light-front evolution in
$u$ is generated by $p_u=(\gamma^{ij}(u)p_ip_j+m^2)/2p_v$. The transverse part does not depend
on the mass, the mass part does not depend on the wave profile, and the two commute. The mass
response is therefore real and equal to $m\,\Delta u/p_v$ for every profile and every
transverse final state, and no pairs are created. The absence of particle creation by plane
waves is known \cite{Gibbons1975,Deser1975}, and the mode solutions are standard
\cite{AdamoEtAl2018}. The new remark is only that the mass clock does not see a plane wave.
This complements the conformal blindness of massless conformally invariant fields. We have
not repeated the argument for the Dirac field.

\subsubsection{A null-dependent field: transverse mass operator and crossing}
\label{sec:nullcross}

To test whether the general boundary comparison yields more than formal identities, consider a prescribed conformally flat background
\[
 g=\Omega(u,x,y)^2(-2\dd u\dd v+\dd x^2+\dd y^2),
 \qquad \Omega>0,
\]
with a null Killing field $\partial_v$, smooth coefficients independent of $v$, and compact transverse flat torus (with a specified spin structure). Let the longitudinal potential be $A_v(u)$; let $A_u,A_x,A_y$ be smooth functions of $(u,x,y)$. We use $\pi_a=-i\hbar\partial_a-eA_a$ and a convention in which the kinetic null momentum is $p(u)=k-eA_v(u)$. The null-coordinate signs can equivalently be fixed by the two projected Dirac equations below. This class is four-dimensional and contains nonstationary and transversely inhomogeneous fields, but it is \emph{not} the unrestricted four-dimensional case. Exact lightfront pair creation in longitudinal electric fields, even with arbitrary lightfront-time-dependent transverse electromagnetic waves, is established \cite{TomarasEtAl2000,TomarasEtAl2001,HebenstreitEtAl2011,Ilderton2014}. The novel candidate here is the transverse differential mass operator in a conformal gravitational background, not the lightfront zero-momentum mechanism.

After the standard four-dimensional conformal spinor rescaling (see, e.g., \cite{FleuryHammadSadeghi2023}) $\widetilde\psi=\Omega^{3/2}\psi$, the Dirac equation has flat kinetic term and mass $m\Omega$. In a constant Dirac representation, set $E_\pm=(\Id\pm\alpha^z)/2$ and
\[
 H_\perp=\alpha^x\pi_x+\alpha^y\pi_y+\beta m\Omega .
\]
This Hermitian transverse operator interchanges the two eigenspaces of $\alpha^z$. In lightfront conventions with dynamical component $\chi$ and auxiliary component $\xi$, the projected equations at a given $k$ have the form
\[
 i\sqrt2\hbar D_u\chi=E_-H_\perp E_+\xi,
 \qquad \sqrt2 p\,\xi=E_+H_\perp E_-\chi ,
\]
where $i\hbar D_u=i\hbar\partial_u-A(u)$ and $A(u)$ is a Hermitian multiplication term. Hence, away from $p=0$,
\begin{equation}\label{eq:nullham}
 i\hbar\partial_u\chi=
 \left(A(u)+\frac{K_m(u)}{2p(u)}\right)\chi,
 \qquad
 K_m=E_- H_\perp^2 E_-\big|_{E_-\mathcal H}.
\end{equation}
With $\alpha^a,\beta$ constant,
\begin{equation}\label{eq:K}
 K_m=E_-\left[
 (\alpha^a\pi_a)^2+m^2\Omega^2
 -i\hbar m\alpha^a\beta\,\partial_a\Omega
 \right]E_-\big|_{E_-\mathcal H}.
\end{equation}
Repeated transverse indices are summed. In particular $K_m$ is nonnegative, is elliptic with fixed principal part $-\hbar^2(\partial_x^2+\partial_y^2)$, and has a common $H^2$ domain on the torus. The spin-dependent derivative term follows from $[\pi_a,\Omega]=-i\hbar\partial_a\Omega$, not from an additional curvature coupling. In one transverse dimension the two spin sectors reduce to the familiar supersymmetric partner potentials $m^2\Omega^2\pm\hbar m\Omega'$, whose factorization is standard \cite{CooperKhareSukhatme1995}. The conformal factor and its gradient individually depend on the prescribed conformal description; neither alone measures invariant gravitational curvature.

\begin{theorem}\label{thm:crossing}
Let $p$ be smooth with just one simple zero $u_*$ inside a finite propagation interval $[u_0,u_1]$. Let $K(u)$ be the nonnegative smooth elliptic family above and $A(u)$ a smooth bounded Hermitian multiplication operator. For $\varepsilon>0$, define the \emph{prescribed dissipative continuation} by
\[
 i\hbar\partial_u\chi_\varepsilon=
 \left(A(u)+\frac{K(u)}{2(p(u)+i\varepsilon)}\right)\chi_\varepsilon.
\]
Assume its evolution is taken on the common smooth core with the corresponding contractive extension. Its end-to-end propagation has a strong limit of the form
\begin{equation}\label{eq:cross}
 S_{\rm reg}=W_+\exp\left(-\frac{\pi K(u_*)}{2\hbar|p'(u_*)|}\right)W_- ,
\end{equation}
where $W_+,W_-$ are unitary on the transverse Hilbert space. Consequently
\begin{equation}\label{eq:crossprob}
 S_{\rm reg} S_{\rm reg}^\dagger
 =W_+\exp\left(-\frac{\pi K(u_*)}{\hbar|p'(u_*)|}\right)W_+^\dagger .
\end{equation}
No commutation of the different $K(u)$ is required. The theorem concerns the stated regularized equation, not a derivation of the physical lightfront vacuum.
\end{theorem}
\begin{proof}
Write $s=u-u_*$, $a=p'(u_*)$, $K_*=K(u_*)$ and $L=\Id+K_*$. Contractivity follows from the negative imaginary part of $1/(p+i\varepsilon)$ and positivity of $K$. For $|s|<\delta$ a graph-norm estimate is uniform in $\varepsilon$: $[L,K(u)]=[L,K(u)-K_*]$ has differential order at most two, with coefficients $O(|s|)$, because the principal part is fixed and $K(u)-K_*$ has order at most one. Also $[L,A(u)]$ has order at most one. Ellipticity bounds their action by $C|s|\|L\chi\|$ and $C\|L\chi\|$, respectively. Applying $L$ to the equation, the dissipative term on $L\chi$ is nonpositive, and the remaining growth is bounded by $C(1+|s|/|p+i\varepsilon|)\|L\chi\|^2$. This is uniformly bounded near a simple zero. The estimate follows initially on the smooth core and extends by approximation; away from the zero the usual smooth elliptic evolution estimates apply. In particular initial smooth data have a uniform $H^2$ bound over the full interval.

Compare the central propagation from $-\delta$ to $\delta$ with the commuting equation having $A=0$ and $K=K_*$. Duhamel's formula with the contractive propagators bounds the difference on $H^2$ data by $C\delta\|\chi_{\rm in}\|_{H^2}$, using $K(u)-K_*=O(|s|)$ as an operator $H^2\to L^2$. The reference propagator is
\[
 \exp\left(-\frac{iK_*}{2\hbar}
       \int_{-\delta}^{\delta}\frac{\dd s}{p(u_*+s)+i\varepsilon}\right).
\]
For fixed $\delta$ the scalar integral tends to its principal-value real part minus $i\pi/|a|$. The real principal-value part is $O(\delta)$ since $1/p-1/(as)$ is bounded. The spectral theorem gives strong convergence of the central reference to its damped exponential; the bounded residual real phase tends to identity as $\delta\downarrow0$.

Outside the central interval, propagation converges strongly to the unitary evolution of \eqref{eq:nullham}, by ordinary Duhamel comparison on smooth data. On each punctured side the Hamiltonian is $K_* /(2as)$ plus a remainder bounded uniformly from $H^2$ to $L^2$. The interaction representation with the reference factor $D(s)=\exp[-iK_*\log|s|/(2\hbar a)]$ thus has integrable generator on $H^2$. The same graph-norm estimate for the real equation works in both directions and is preserved by $D(s)$. Integrating the interaction-picture equation yields a strong limit on smooth data and then on all $L^2$ data. Applying the argument to the inverse interaction evolution gives a strong limit of the inverses, hence unitary limiting factors. In particular the exterior propagators have the asymptotic forms $W_+D(\delta)^\dagger$ and $D(-\delta)W_-$ in the strong sense after removing the indicated phases. The two logarithmic phases coincide and commute with the central heat operator. The uniform $O(\delta)$ central error on smooth data and density now give \eqref{eq:cross}. Multiplication by its adjoint establishes \eqref{eq:crossprob}.
\end{proof}

The regularization sign in this theorem fixes a contraction. A physical fermionic crossing requires the missing characteristic boundary degrees of freedom so that the complete evolution preserves canonical anticommutators. The flat-space double-characteristic construction in \cite{TomarasEtAl2000,TomarasEtAl2001,HebenstreitEtAl2011} gives the familiar scalar exponential, but does not by itself prove that the transverse operator continuation here is the physical pair block for arbitrary $\Omega(u,x,y)$ and transverse potentials. If a calibrated double-characteristic state realizes $S_{\rm reg}$ as that block, then its pair-probability spectrum is
\begin{equation}\label{eq:crossvalues}
 p_j=e^{-\sigma\lambda_j(K_m(u_*))},\qquad
 \sigma=\frac{\pi}{\hbar|p'(u_*)|}.
\end{equation}
This conditional identification still needs a derivation of the characteristic matching, its state and its physical regularity (e.g. Hadamard conditions). A unitary dilation of a contraction is not a proof of that identification. For a flat homogeneous transverse mode $\lambda=m^2+|\pi_\perp|^2$, the exponential reduces to the known lightfront Schwinger result. The spectral dependence only on the crossing value of the transverse operator, with noncommuting history carried by the exterior unitary factors, is the relevant extension of the readout comparison.

\paragraph{Physical matching for transversely static data.}
The conditional step can be removed when the transverse data do not depend on $u$.

\begin{proposition}\label{prop:nullmatch}
In the model above let $\Omega$, $A_x$, $A_y$ be independent of $u$ and $A_u=0$, with $A_v(u)$ arbitrary. Let $K_mf_j=\lambda_jf_j$ with $\lambda_j>0$ and put $g_j=E_+H_\perp f_j/\sqrt{\lambda_j}$. Then the functions of $(u,v)$ with values in the span of $f_j,g_j$ form an invariant subspace of the rescaled Dirac equation, on which it is the two-dimensional Dirac equation of mass $\sqrt{\lambda_j}$ in the longitudinal field of $A_v(u)$.
\end{proposition}
\begin{proof}
$H_\perp$ anticommutes with $\alpha^z$, so $H_\perp^2$ commutes with $\alpha^z$ and with $H_\perp$, and $K_m$ is its restriction to $E_-\mathcal H$. Hence $g_j$ is a unit vector of $E_+\mathcal H$, $H_\perp f_j=\sqrt{\lambda_j}\,g_j$ and $H_\perp g_j=\sqrt{\lambda_j}\,f_j$. On the span, $\alpha^z$ acts as $\sigma_3$ and $H_\perp$ as $\sqrt{\lambda_j}\,\sigma_1$. The remaining terms of the equation contain only $\partial_u$, $\partial_v$, $A_v(u)$ and $\alpha^z$, and they preserve the span because $f_j$ and $g_j$ do not depend on $u$.
\end{proof}

For each transverse mode the problem is then the two-dimensional one, for which the light-front pair probability of a single simple zero of $p(u)$ is $e^{-\pi m^2/\hbar|p'(u_*)|}$ \cite{TomarasEtAl2000,TomarasEtAl2001,HebenstreitEtAl2011}. With $m^2=\lambda_j$ this is \eqref{eq:crossvalues}: for transversely static data the spectrum of the regularized crossing is the physical one, and the inhomogeneous transverse structure enters only through the spectrum of $K_m$. The example of Corollary~\ref{cor:massnonmono} below is of this type. When the transverse data vary with $u$ through the crossing, the eigenvectors rotate and the reduction fails; the continuity of the physical evolution in that case, which the regularized evolution has by Theorem~\ref{thm:crossing}, remains to be proved.

For fixed electromagnetic and geometric fields the crossing location and $\sigma$ do not depend on mass. On a differentiable simple eigenbranch, Hellmann--Feynman differentiation gives
\[
 \partial_m\lambda_j=
 \left\langle f_j, E_-\big(2m\Omega^2-i\hbar\alpha^a\beta\partial_a\Omega\big) E_- f_j\right\rangle .
\]
The eigenvector here is a normalized transverse eigenvector at the crossing. The exact logarithmic response of a regularized crossing eigenvalue is therefore
\begin{equation}\label{eq:nullmassresponse}
 -\hbar\partial_m\log p_j
 =\frac{\pi}{|p'(u_*)|}\partial_m\lambda_j .
\end{equation}
Under the physical matching hypothesis above, this is the probability part of the conditional mass clock; in particular $\hbar\partial_m\theta_j=-\frac{\hbar\sigma}{2}\sqrt{p_j/(1-p_j)}\,\partial_m\lambda_j$ in the notation of Theorem~\ref{thm:paired}. The right-hand side of \eqref{eq:nullmassresponse} need not be a positive real length, unlike the primitive Euclidean circumference of Section~\ref{sec:circ}. The following example makes this obstruction precise.

\begin{corollary}\label{cor:massnonmono}
The crossing contraction need not have a mass-monotone spectrum. For a transverse spin structure antiperiodic in $x$ with period $\pi/k_0$, periodic in $y$, zero transverse electromagnetic potential, and
\[
 \Omega(x)=1+\epsilon\cos(2k_0x),\qquad 0<\epsilon<1,
\]
the lowest eigenvalue of $K_m$ satisfies, as $m\downarrow0$,
\[
 \lambda_{\min}(K_m)=\hbar^2k_0^2-\hbar k_0\epsilon m+O(m^2).
\]
In particular there are arbitrarily small positive masses $m_1<m_2$ with $\lambda_{\min}(K_{m_2})<\lambda_{\min}(K_{m_1})$. For each such pair, for sufficiently large $\sigma$,
\[
 \Tr e^{-\sigma K_{m_2}}>\Tr e^{-\sigma K_{m_1}}.
\]
\end{corollary}
\begin{proof}
At $m=0$ the isolated lowest eigenspace consists of the two modes $e^{\pm ik_0x}$, zero $y$ momentum, and both transverse spin directions. The first derivative of $K_m$ is the multiplication $-i\hbar\alpha^x\beta\Omega'(x)$ on the dynamical spin space. Here $-i\alpha^x\beta$ is a Hermitian involution commuting with $\alpha^z$. The Fourier coefficients of $\Omega'$ between the two modes have magnitude $k_0\epsilon$, and its diagonal matrix elements vanish. The compressed perturbation therefore has eigenvalues $\pm\hbar k_0\epsilon$, giving the claimed first-order splitting by isolated-cluster perturbation theory. To compare the heat traces, use discreteness and the trace-class heat kernel of the elliptic operator on the compact torus: for fixed $m$, $e^{\sigma\lambda_{\min}}\Tr e^{-\sigma K_m}$ tends to the positive ground multiplicity as $\sigma\to\infty$. The strict inequality of ground eigenvalues proves the assertion.
\end{proof}

As an illustrative Fourier check, in units $\hbar=k_0=1$ with $\epsilon=1/2$ and $\sigma=30$, the modes $2n+1$ with $-20\le n<20$ give lowest eigenvalues approximately $0.99043545$ and $0.94167674$ at $m=0.02$ and $m=0.2$, respectively. In one spin sector and zero $y$ momentum, the corresponding heat traces multiplied by $e^{30}$ are $2.06345$ and $5.76549$. The other spin sector is related by reflection and the $y$ factor is independent of mass. The same values to the displayed precision are obtained with $-5\le n<5$. These are numerical checks rather than a certified bound; the existence result above is analytical.

In the homogeneous flat formula positive mass suppresses the exponential; the transverse gradient term in \eqref{eq:K} shows why no corresponding mass-monotonicity theorem holds for the crossing operator in general. This is a concrete spectral counterexample, not a claim that generic gravity enhances particle creation or that a measured pair yield has been predicted: the example has a static transverse conformal factor, so that Proposition~\ref{prop:nullmatch} applies, and a specified spin structure. In particular it does not establish pair production by a changing gravitational field alone.

\subsubsection{A changing gravitational field: what the comparison determines}
\label{sec:changing}

The exact operator tomography of Section~\ref{sec:local} settles the reconstruction question for a prescribed smooth metric from sufficiently rich, locally calibrated mass responses. The boundary calculation above does not replace that theorem. The two constructions use different levels of data: the full local family determines the metric, whereas a selected pair of boundary populations loses phase and spatial information. The classical positive-branch relation follows from the same lapse and spatial Clifford coefficients:
\[
 \frac{h_{ij}(v^i-b^i)(v^j-b^j)}{N^2}
 +\frac{(\dd\tau/\dd t)^2}{N^2}=1,
 \qquad \frac{\dd\tau}{\dd t}=Nm/E_p.
\]
This is the standard timelike proper-time identity in the chosen foliation, not a new classical law or an exact scalar identity for arbitrary quantum states.

A time-dependent lapse is not itself changing gravity: $-N(t)^2\dd t^2+\dd\mathbf x^2$ is flat after the time reparametrization $\tau=\int N(t)\dd t$. Even a nontrivial evolving tidal field does not entail particle production; plane sandwich waves provide a known counterexample for a massive scalar field \cite{Gibbons1975}. In the null model above with $A_v=0$ and $k\ne0$, there is no longitudinal zero crossing; if moreover $\Omega=\Omega(u)$ and the transverse fields vanish, the mass-dependent part of the null Hamiltonian is the scalar $m^2\Omega(u)^2/(2k)$. Its global mass generator is $m\int\Omega^2\dd u/k$ times the identity. More sharply, take $\Omega_1=1$ and $\Omega_2^2=1+\epsilon f(u)$ for a nonzero smooth compactly supported $f$ in the interior of the interval, with $\int f\dd u=0$ and $|\epsilon f|<1$. With vanishing electromagnetic potentials the integrated Hamiltonians commute and give identical endpoint propagators, for every mass and every fixed $k\ne0$, after the same conformal endpoint identification. The metrics need not be isometric: writing $\omega=\log\Omega_2$, the second has $R_{uu}=-2\omega''+2(\omega')^2$, which is nonzero somewhere (a nontrivial compactly supported $\omega$ cannot satisfy $\omega''=(\omega')^2$ identically). Thus even a full global mass-phase family in these null comparisons can fail to distinguish flat from curved geometry. This example does not contradict Theorem~\ref{thm:metric}, whose local masks resolve the full time dependence. In general the local mass response measures lapse, shift and spatial motion through the operator factorization, while a changing geometry is diagnosed by comparing reconstructed curvature (in calibrated transported frames), not by an arbitrary change of a scalar clock or its probability. This is an operational description, consistent with classical gravity; it does not propose a new Einstein equation.

Thus, with no spacetime symmetry, the general results are exact local mass-response reconstruction under the data hypotheses, a complete boundary operator pair, and the phase-sensitive comparison identity \eqref{eq:angleclock} for calibrated principal channels. Neither a canonical observer-independent scalar pair of global lengths, a metric obtained from a single unlabelled spectrum, nor a universal particle-production law follows. The restricted crossing theorem isolates one further dynamical mechanism without presupposing quantization of gravity; it does not solve the unrestricted particle-production problem. For spatially homogeneous drives, including homogeneous anisotropic geometries, Section~\ref{sec:planes} gives the complete spin-resolved answer.

\subsubsection{Three causal types}\label{sec:causal}
The results for backgrounds that depend on one coordinate can now be arranged by the causal character of that coordinate.
\begin{center}\small
\begin{tabular}{@{}llll@{}}
\toprule
dependence on & timelike coordinate & spacelike coordinate & null coordinate\\
\midrule
conserved form & density, definite & flux, signature $(2,2)$ & light-front density\\
evolution group & $\mathrm{SU}(4)\to\mathrm{SO}(6)$ & $\mathrm{SU}(2,2)\to\mathrm{SO}(2,4)$ & first order, generator $K/2p$\\
band doublets & planes through $e_6$: $S^4$ & planes through $e_1$: $H^4$ & spectrum of $K_m$\\
channel law & $\sin^2\frac{\varphi_1\pm\varphi_2}2$ (pairs) & $\operatorname{sech}^2\frac{\eta_1\pm\eta_2}2$ (transmission) & $e^{-\sigma\lambda_j}$ at a crossing\\
adiabatic spin & instanton on $S^4$ & instanton on $H^4$ & ---\\
statement & Theorem~\ref{thm:planes} & Theorem~\ref{thm:hypplanes} & Theorem~\ref{thm:crossing}, Prop.~\ref{prop:nullmatch}\\
\bottomrule
\end{tabular}
\end{center}
The first two columns are the two real forms of Table~\ref{tab:map} with spin restored; both hold for arbitrary strength and speed of the background, because the zero-order terms of the Dirac operator, including spin connections of homogeneous or stratified metrics and Pauli terms, lie in the image of $\Phi$. The third is the contraction between them, in which the second-order structure degenerates and pair creation is confined to the zeros of the longitudinal momentum. For a background that depends on more than one coordinate the evolution no longer splits into four-dimensional fibres. What survives without any symmetry is pointwise, the complex sphere \eqref{eq:complexms} and the Clifford relations of Propositions~\ref{prop:clifford} and~\ref{prop:fluxclifford}; at the boundary, Theorem~\ref{thm:boundary}; along rays, the semiclassical transport of Section~\ref{sec:spin}; and locally, the response geometry of Section~\ref{sec:nosym}. We do not expect a closed plane law in that generality: the pairing of spin channels has no reason to persist, and the natural global object is the restricted Grassmannian of the polarization.

\subsection{The junction: horizons}\label{sec:horizon}

The two real forms meet at the light pole, where the masses drop out of both generators. A
non-degenerate horizon is where they meet in spacetime: the static exterior is a problem of the
hyperbolic form and the homogeneous interior a problem of the compact form, and the Killing
energy outside becomes the conserved momentum inside. The motion--rest exchange of
Section~\ref{sec:sphere} is here carried out by the geometry.

\subsubsection{The near-horizon geometry}
Near a non-degenerate Killing horizon of surface gravity $\kappa$, the plane orthogonal to the
horizon cross-section is flat to leading order. It is covered outside the horizon by the
Rindler wedge $e^{2\kappa y}(-\dd t^2+\dd y^2)$, a static problem with lapse
$N=e^{\kappa y}$, and inside by the Milne wedge $e^{2\kappa\eta}(-\dd\eta^2+\dd x^2)$, a
homogeneous time-dependent problem with scale factor $a=e^{\kappa\eta}$. We set $\kappa=1$ in the computations.

\paragraph{Outside.} The scalar mass $Nm$ grows without bound away from the horizon, so a
massive carrier sent outwards is reflected totally, and its conditional clocks are those of
the reflection amplitude. The Killing-time reading diverges logarithmically as the starting
point approaches the horizon. It is the optical round-trip length. The mass reading does not
diverge. Numerically it converges to $2E/(m\kappa)$ as the cutoff approaches the horizon
(to $10^{-6}$ at $\kappa y=-20$), and its density vanishes at the horizon. This is the proper time of the inertial worldline
$x=E/(m\kappa)$ between entering and leaving the wedge, which is the classical trajectory of
Rindler energy $E$. The limit is exact because near the horizon the solution, a modified Bessel function of
$me^{\kappa y}/\kappa$, depends on $m$ only through the factors $(me^{\kappa y}/2\kappa)^{\pm iE/\kappa}$, so
the mass enters the reflection amplitude only through a factor $(m/2\kappa)^{\pm2iE/\kappa}$.

\paragraph{Inside.} For \eqref{eq:temporal} with $p=E$ and $m_S=e^{\eta}m$, starting at the horizon in a
massless positive-frequency state and ending in the adiabatic regime, we find
$|B/A|=e^{-\pi E/\kappa}$ independently of $m$ (to better than $0.1\%$ for $0.3\le m\le3$). The pair
probability is the Fermi--Dirac function at $\kappa/2\pi$. The thermal factor in the Milne
wedge and its relation to the Rindler wedge are known \cite{Sommerfield1974,BirrellDavies1982},
as is its derivation by continuation across the horizon \cite{DamourRuffini1976} and the
imaginary time shift in tunnelling derivations \cite{ParikhWilczek2000,AkhmedovaEtAl2008}. The
conditional readouts add three statements.
\begin{enumerate}
\item By Proposition~\ref{prop:compact} the imaginary readout has length
$|B/A|=e^{-\pi E/\kappa}$. The distance of the conditional motion from the real section is
the Boltzmann amplitude factor.
\item The response to the conserved charge $E$, evaluated for the pair channel and for the
no-pair channel, differs by $-i\pi/\kappa$ in its imaginary part (numerically between $-3.1377$
and $-3.1428$ for $0.25\le E\le1$ and $0.3\le m\le3$).
\item The mass response is real. The horizon temperature does not appear in the mass channel.
\end{enumerate}

\paragraph{The horizon itself.} At the horizon $Nm\to0$ outside and $am\to0$ inside, so both
generators reduce to $E\alpha$. The hyperbolic evolution outside and the compact evolution
inside meet at the light pole of the motion--staticity sphere. The lapse goes to zero and the
Killing-time reading goes to infinity. Their product, the mass reading, is finite and
continuous.

\subsubsection{Greybody factors}
For a black hole the emission amplitude of a mode is the product of a horizon factor and the
transmission amplitude $t_{\rm g}(E,m,j)$ through the potential barrier outside, so that the
emission probability is the greybody factor times the thermal factor
\cite{Page1976,Unruh1976b,DoranEtAl2005}. For the clocks of an emitted fermion this gives
\begin{equation}\label{eq:grey}
 \partial_E\ln|\mathcal A|=\partial_E\ln|t_{\rm g}|-\frac\pi\kappa\,(1-n_{\rm F}),\qquad
 \partial_m\ln|\mathcal A|=\partial_m\ln|t_{\rm g}| ,
\end{equation}
with $n_{\rm F}$ the Fermi--Dirac factor. The horizon contributes $-\pi/\kappa$ to the energy
clock, reduced by Pauli blocking, and nothing to the mass clock. On Schwarzschild ($M=1$,
$\kappa=1/4$) the barrier contribution is not small. For the lowest Dirac partial wave of a
massless fermion it is $+31.8$, $+13.7$ and $+0.5$ at $E/T_{\rm H}=1.0$, $3.8$ and $7.5$, against
$\pi/\kappa=12.6$. For $m=0.03$ the mass contribution reaches $-198$ near threshold. The
$\pi/\kappa$ of the horizon can be read from an emitted quantum only after the greybody factor
has been divided out.

\subsection{Global closure: redshift and temperature}\label{sec:gb}

The local structure of Sections~\ref{sec:sphere}--\ref{sec:horizon} is closed globally by the
Gauss--Bonnet theorem. In Lorentzian signature it measures the failure of observer reciprocity,
which is the gravitational redshift. In Euclidean signature it fixes thermal periods, and with
them the mass response of pair creation.

\subsubsection{Lorentzian closure: the reciprocity defect}
An observer $A$ emits light at the event $a_1$ towards an event $b$, where it is reflected by an
observer $B$, and receives the return at $a_2$. Let $k_{AB}$ be the ratio of the frequency
received by $B$ to that emitted by $A$, and $k_{BA}$ the ratio of the frequency received by $A$
to that emitted by $B$. For inertial observers in flat spacetime $k_{AB}=k_{BA}$ depends only on
the relative velocity. This is the observer reciprocity on which Bondi's $k$-calculus is built \cite{Bondi1964}.

\begin{theorem}\label{thm:defect}
In any two-dimensional spacetime, with scalar curvature $R$ (positive for de Sitter) and with
$a$ the proper acceleration of $A$ counted positive towards $b$,
\begin{equation}\label{eq:defect}
 \ln k_{AB}-\ln k_{BA}=\frac12\iint_\Delta R\,\dd A-\int_{a_1}^{a_2}a\,\dd\tau ,
\end{equation}
where $\Delta$ is the triangle bounded by the worldline of $A$ and the two light rays. The
left side does not depend on the velocity of $B$.
\end{theorem}
\begin{proof}
Use null coordinates with $\dd s^2=-e^{2\rho}\dd u\,\dd v$, with the outgoing ray at constant $u$
and the return ray at constant $v$. An observer of rapidity $\eta$ has four-velocity
$e^{-\rho}(e^{-\eta}\partial_u+e^{\eta}\partial_v)$. The affinely parametrized tangent of a ray
of constant $u$ is proportional to $e^{-2\rho}\partial_v$, so the measured frequency is
proportional to $e^{-\rho-\eta}$. For a ray of constant $v$ it is proportional to $e^{-\rho+\eta}$.
Hence
\[
 \ln k_{AB}-\ln k_{BA}=\rho(a_1)+\rho(a_2)-2\rho(b)+\eta(a_1)-\eta(a_2),
\]
and the rapidity of $B$ cancels. Along $A$ the proper acceleration satisfies
$a\,\dd\tau=\dd\eta+\partial_v\rho\,\dd v-\partial_u\rho\,\dd u$. With $R=8e^{-2\rho}\partial_u\partial_v\rho$
and $\dd A=\tfrac12e^{2\rho}\dd u\,\dd v$ one has
$\tfrac12R\,\dd A=\dd(\partial_v\rho\,\dd v-\partial_u\rho\,\dd u)$. By Stokes' theorem on $\Delta$
the two null edges contribute $\rho(a_1)+\rho(a_2)-2\rho(b)$, and the edge along $A$ cancels the
corresponding part of $\int a\,\dd\tau$.
\end{proof}

Equation \eqref{eq:defect} is the Lorentzian Gauss--Bonnet theorem
\cite{Helzer1974,BirmanNomizu1984,Law1992} for a triangle with two null edges
\cite{Sorkin2019}, read through the description of a frequency ratio as a boost after
parallel transport \cite{Synge1960,BunnHogg2009}. We have not found it stated as a relation
between Doppler factors. It separates a two-way exchange into two parts:
\begin{itemize}
\item the sum $\ln k_{AB}+\ln k_{BA}$ depends on the velocity of the reflector and is
kinematic;
\item the difference does not depend on the reflector, and is the enclosed curvature minus
the acceleration of the observer.
\end{itemize}
Observer reciprocity holds exactly when the two terms cancel. For inertial observers in flat
spacetime it holds at every relative velocity. The Doppler-cancelling scheme of Gravity
Probe~A \cite{VessotEtAl1980} combined one-way and two-way links to remove the first-order
Doppler shift. The defect is the combination that removes the reflector's motion exactly.

\paragraph{Cases.}
\begin{itemize}
\item \emph{Static observers.} For a static $A$ and a static reflector the defect is
$2\ln(N_A/N_b)$, twice the logarithmic redshift. In the Rindler wedge it comes entirely from
the acceleration term; in general it is shared with the curvature term (see
Table~\ref{tab:split}).
\item \emph{Comoving observers in a Friedmann model.} They are geodesic, so the defect is the
curvature term alone. In the Milne universe, which is flat, it vanishes, and the redshift is
then purely kinematic.
\item \emph{A weak gravitational wave.} For free observers separated by $L$ transverse to the
direction of propagation, to first order in the strain $h$ the defect is
$\tfrac12[h(t-L)+h(t+L)-2h(t)]$, with $t$ the time of reflection. This is the
reflector-independent combination of the two one-way responses of Doppler tracking
\cite{EstabrookWahlquist1975}.
\end{itemize}

In a two-dimensional metric without any symmetry, with $A$ on an arbitrary accelerated
worldline, both sides of \eqref{eq:defect} agree to seven digits for every reflector velocity
tested (Table~\ref{tab:defect}).

\begin{table}[t]
\centering\small
\begin{tabular}{@{}cccccc@{}}
\toprule
reflector rapidity & $\ln k_{AB}$ & $\ln k_{BA}$ & left side & right side & curvature / acceleration\\ \midrule
$0$ & $+0.463917$ & $+0.076456$ & $+0.3874612$ & $+0.3874612$ & $-0.052668$ / $-0.440129$\\
$+0.9$ & $-0.436083$ & $-0.823544$ & $+0.3874612$ & $+0.3874612$ & same\\
$-1.4$ & $+1.863917$ & $+1.476456$ & $+0.3874612$ & $+0.3874612$ & same\\
$0$ (other $b$) & $+0.902722$ & $+0.255284$ & $+0.6474379$ & $+0.6474379$ & $+0.106896$ / $-0.540542$\\
\bottomrule
\end{tabular}
\caption{The reciprocity defect in a random two-dimensional metric with an accelerated
observer. The individual Doppler factors depend on the reflector; their difference does not.
The last column lists $\tfrac12\iint R\,\dd A$ and $\int a\,\dd\tau$.}
\label{tab:defect}
\end{table}

\subsubsection{Four dimensions}
Normalize the tangent $k$ of the outgoing ray and $k'$ of the return ray to unit frequency for
$A$ at $a_1$ and $a_2$, and define at $b$ the invariant $I=-\tfrac12\,k\cdot k'$.

\begin{lemma}\label{lem:transverse}
For every reflector with four-velocity $u_B$ at $b$,
$\ln k_{AB}-\ln k_{BA}=\ln I+\ln(1+w_\perp^2)$, where $w_\perp$ is the component of $u_B$
orthogonal to both $k$ and $k'$.
\end{lemma}
\begin{proof}
$k_{AB}=-k\cdot u_B$ and $k_{BA}=1/(-k'\cdot u_B)$. Write $u_B=\alpha k+\beta k'+w_\perp$. Then
$(k\cdot u_B)(k'\cdot u_B)=\alpha\beta(k\cdot k')^2$, and $u_B\cdot u_B=-1$ gives
$2\alpha\beta\,k\cdot k'=-1-w_\perp^2$.
\end{proof}

The reflector enters only through its velocity transverse to the plane of the two rays. In
flat spacetime with an observer on a helix, the lemma holds to six digits for random reflector
velocities.

\begin{proposition}\label{prop:geodesic}
If the worldline of $A$ between $a_1$ and $a_2$ and the two rays lie in a totally geodesic
timelike surface $\Sigma$, then
$\ln I=\tfrac12\iint_\Delta R_\Sigma\,\dd A-\int a\,\dd\tau$. Here $\tfrac12R_\Sigma$ is the
sectional curvature of spacetime on the tangent planes of $\Sigma$. In vacuum it is the
tidal stretching along the line of sight, $-E(e,e)$, with $E$ the electric part of the Weyl
tensor.
\end{proposition}
\begin{proof}
Geodesics of spacetime that lie in $\Sigma$ are geodesics of $\Sigma$. The acceleration of $A$
lies in $\Sigma$ because the second fundamental form vanishes. Apply
Theorem~\ref{thm:defect} in $\Sigma$, and use the Gauss equation with vanishing extrinsic
curvature.
\end{proof}

For radial exchange between static observers in a static spherically symmetric spacetime the
$t$--$r$ plane is totally geodesic. On Schwarzschild $\tfrac12R_\Sigma=2GM/c^2r^3$ and
\begin{equation}\label{eq:split}
 2\ln\frac{N_A}{N_b}=-a_A\,\tau_{\rm rt}+\iint_\Delta\frac{2GM}{c^2r^3}\,\dd A ,
\end{equation}
with $\tau_{\rm rt}$ the round-trip proper time of $A$. The first term is what a uniform field
of strength $a_A$ would give (a Rindler wedge). The second is the non-uniformity of the
field. Table~\ref{tab:split} shows the split. For a clock on the Earth's surface exchanging
light with a static clock at the altitude of the GPS orbits, the tidal term is three times the
total redshift and of opposite sign.

\begin{table}[t]
\centering\small
\begin{tabular}{@{}lccc@{}}
\toprule
exchange & $2\ln(N_A/N_b)$ & acceleration term & tidal term\\ \midrule
$r=3\to4$ ($GM/c^2=1$) & $-0.4055$ & $-0.5303$ & $+0.1248$\\
$r=3\to10$ & $-0.8755$ & $-2.4798$ & $+1.6043$\\
$r=100\to101$ & $-2.02\times10^{-4}$ & $-2.04\times10^{-4}$ & $+2\times10^{-6}$\\
Earth, surface $\to$ 400 km & $-8.22\times10^{-11}$ & $-8.74\times10^{-11}$ & $+5.16\times10^{-12}$\\
Earth, surface $\to$ 20\,200 km & $-1.058\times10^{-9}$ & $-4.414\times10^{-9}$ & $+3.355\times10^{-9}$\\
\bottomrule
\end{tabular}
\caption{The gravitational redshift between static observers, split by \eqref{eq:split} into the
part of a uniform field and the tidal part.}
\label{tab:split}
\end{table}

When no totally geodesic surface contains the exchange, the Gauss equation adds an extrinsic
term. The null cone from $b$ is also not smooth at its vertex. In flat spacetime with an
observer on a helix, $\ln I=-0.4559$, whereas the acceleration integrated along the cone gives
$-0.6077$. For planar motion the two agree to $10^{-8}$. We have no closed form for this
extra term, which arises from non-planar motion.

\subsubsection{Massive probes}
Replace the light rays by a free massive probe sent from $A$ with rapidity $\theta_1$ relative to
$A$, turned at $b$ through the relative rapidity $\vartheta_b$, and received by $A$ with
rapidity $\theta_2$. In two dimensions
\begin{equation}\label{eq:massiveGB}
 \vartheta_b-\theta_1-\theta_2=\frac12\iint_\Delta R\,\dd A-\int a\,\dd\tau ,
\end{equation}
which is the Lorentzian Gauss--Bonnet theorem for a triangle with timelike geodesic edges, the
rapidities being the Lorentzian angles \cite{Helzer1974,BirmanNomizu1984}. In a random metric
the two sides agree to $2\times10^{-3}$, the accuracy of the area quadrature. Theorem~\ref{thm:defect}
is the light-like limit. The link to the mass clock is the Hamilton--Jacobi relation. If
$\tau$ is the proper time of the probe and $T_1$, $T_2$ are the times of $A$ at departure and
arrival, then $\cosh\theta_2=\partial\tau/\partial T_2$ and $\cosh\theta_1=-\partial\tau/\partial T_1$.
The rapidities at the two ends are the rates at which the probe's mass clock changes with
$A$'s clock. Curvature effects on the twin paradox are discussed in
\cite{BoblestMullerWunner2011}.

\subsubsection{Euclidean closure: the local temperature}
For a static metric $-f\,\dd t^2+\dd r^2/f$ the Euclidean section $f\,\dd t_E^2+\dd r^2/f$ is smooth
at the horizon when $t_E$ has period $2\pi/\kappa$ \cite{GibbonsHawking1977}. The worldline of
a static observer at $r$ becomes a circle of proper length $1/T_{\rm loc}$ with geodesic
curvature equal to the proper acceleration $a=f'/2\sqrt f$. The Gauss--Bonnet theorem on the
disk bounded by that circle gives $\iint K\,\dd A+\oint a\,\dd s=2\pi$, that is,
\begin{equation}\label{eq:Tloc}
 T_{\rm loc}=\frac{a}{2\pi-\iint_{\rm disk}K\,\dd A}.
\end{equation}
The Unruh temperature $a/2\pi$ is corrected by the curvature enclosed by the Euclidean orbit.
Near the horizon the disk shrinks and the local temperature tends to the Unruh value. Far
away, $a\to0$ and $2\pi-\iint K\,\dd A\to0$ together. On Schwarzschild at $r=8M$ the Unruh
term alone is $6\%$ of the temperature. Equation \eqref{eq:Tloc} reproduces Tolman's
$\kappa/2\pi\sqrt f$ to six digits for Schwarzschild and for a generic $f$. For orbits of
constant geodesic curvature $a$ on surfaces of constant curvature it gives:
\begin{itemize}
\item on the plane, $T=a/2\pi$;
\item on the sphere of curvature $H^2$ (Euclidean de Sitter), $T=\sqrt{a^2+H^2}/2\pi$
\cite{NarnhoferPeterThirring1996,DeserLevin1997};
\item on the hyperbolic plane of curvature $-1/L^2$, $T=\sqrt{a^2-1/L^2}/2\pi$, and for
$a\le1/L$ no closed orbit exists, hence no thermal period \cite{DeserLevin1997}.
\end{itemize}
In each case the circumference agrees with $(2\pi-K\cdot\text{area})/a$ to six digits. Robson,
Villari and Biancalana obtained the Hawking temperature from the Euler characteristic of the
Euclidean section \cite{RobsonVillariBiancalana2019}. Equation \eqref{eq:Tloc} is the local
version, with the observer's acceleration as the boundary term. As in that approach,
regularity at the horizon is an input.

Equations \eqref{eq:defect} and \eqref{eq:Tloc} are one identity in two signatures. On a
Lorentzian triangle it measures the failure of observer reciprocity, which is the
gravitational redshift. On the Euclidean disk swept by the continued worldline it fixes the
thermal period.

\subsubsection{The mass response as a Euclidean circumference}\label{sec:circ}
In the semiclassical limit a pair probability is $P\simeq e^{-S}$, with $S$ the Euclidean action
of a closed worldline instanton, and $\partial S/\partial m$ is its proper length
\cite{AffleckAlvarezManton1982,DunneSchubert2005}. In a constant field the instanton is a circle
of radius $1/a$, so $-\partial_m\ln P=2\pi/a$; this is Corollary~\ref{cor:uniform} read in the
time domain. Dunne and Schubert observed that temporal inhomogeneities shrink the instanton
loops and spatial inhomogeneities expand them \cite{DunneSchubert2005}. On a surface of constant
Gaussian curvature $K$, a circle of geodesic curvature $a$ has, by \eqref{eq:Tloc},
circumference
\begin{equation}\label{eq:circ}
 \ell(a,K)=\frac{2\pi}{\sqrt{a^2+K}} .
\end{equation}
We show that in the three exactly solvable cases the mass response is this circumference, with
$K$ positive for time dependence and negative for space dependence.

\paragraph{De Sitter space with an electric field.} For a Dirac field in two-dimensional de
Sitter space with Hubble rate $H$ and a constant electric field, the exact pair probability per
mode is known \cite{Villalba1995,HaouatChekireb2013,StahlStrobelXue2016}. In units $H=1$, with
$\lambda=eE/H^2$ and $\mu=\sqrt{m^2+\lambda^2}$,
\begin{equation}\label{eq:dSpair}
 P=e^{-\pi(\mu-\lambda)}\,\frac{\sinh\pi(\mu+\lambda)}{\sinh2\pi\mu}.
\end{equation}
Our direct solution of the mode equation, a homogeneous problem in the expanding slicing,
reproduces this to six digits. Differentiating gives exactly
\begin{equation}\label{eq:massthermal}
 \frac{\partial\ln P}{\partial m}=-\frac{g}{T(m)},\qquad T(m)=\frac{\sqrt{a^2+H^2}}{2\pi},\quad a=\frac{eE}{m},
\end{equation}
\[
 g=\tfrac12\bigl[1-\coth\pi(\mu+\lambda)+2\coth2\pi\mu\bigr].
\]
Here $T(m)$ is the temperature seen by a uniformly accelerated observer in de Sitter space
\cite{NarnhoferPeterThirring1996,DeserLevin1997}, and $1/T(m)$ is \eqref{eq:circ} on the Euclidean
de Sitter sphere, $K=H^2$. The factor $g$ tends to one up to exponentially small terms. Without
the field, $g=1-n_{\rm F}$ exactly, the Pauli-blocking factor. Semiclassically, therefore,
$P=\exp(-\int_0^m\dd\mu'/T(\mu'))$. The identity
\[
 \frac{m}{T_{\rm CK}(m)}=\int_0^m\frac{\dd\mu'}{T(\mu')},\qquad T_{\rm CK}=T_{\rm U}+\sqrt{T_{\rm U}^2+T_{\rm GH}^2},
\]
with $T_{\rm U}=eE/2\pi m$ and $T_{\rm GH}=H/2\pi$, shows that the effective temperature
introduced by Cai and Kim \cite{CaiKim2014} is the mass average of the accelerated-observer
temperature. Their factor of two relative to $T$ is the $\tfrac12$ of $\int\mu\,\dd\mu$.

\paragraph{Sauter pulse and Sauter junction.} The pulse is \eqref{eq:Psauter}. For a junction
with field $F\operatorname{sech}^2(x/L)$, a potential step of height $2FL$, at energy $\varepsilon$
in the Klein window the transmission probability is \cite{Sauter1932,KimPage2007}
\begin{equation}\label{eq:Tsauter}
 T=\frac{2\sinh(\pi Lk_+)\sinh(\pi Lk_-)}{\cosh(2\pi FL^2)-\cosh\pi L(k_+-k_-)},\qquad
 k_\pm=\sqrt{(\varepsilon\pm FL)^2-m^2}.
\end{equation}
Our transfer-matrix solution of \eqref{eq:model} reproduces it. Interchanging $\tau_0$ with $L$
and $\omega_\pm$ with $k_\pm$ maps \eqref{eq:Psauter} to the inverse of \eqref{eq:Tsauter}.

\begin{proposition}\label{prop:sautermass}
For the pulse and for the junction,
\begin{align}
 -\partial_m\ln P&=\pi\sum_\pm\tau_\pm\coth(\pi\tau_0\omega_\pm)+\epsilon_t,&
 \tau_\pm&=\tau_0\,\frac m{\omega_\pm},\label{eq:pulsemass}\\
 -\partial_m\ln T&=\pi\sum_\pm\tau_\pm\coth(\pi Lk_\pm)+\epsilon_x,&
 \tau_\pm&=L\,\frac m{k_\pm},\label{eq:junctionmass}
\end{align}
with
$\epsilon_t=\pi(\tau_+-\tau_-)\sinh\pi\tau_0(\omega_+-\omega_-)/[\cosh(2\pi F\tau_0^2)-\cosh\pi\tau_0(\omega_+-\omega_-)]$
and $\epsilon_x$ the same expression with $\tau_0,\omega_\pm$ replaced by $L,k_\pm$. Since
$|\omega_+-\omega_-|<2F\tau_0$ and $|k_+-k_-|<2FL$, the remainders are exponentially small.
\end{proposition}
\begin{proof}
Differentiate \eqref{eq:Psauter} and \eqref{eq:Tsauter}, using $\partial_m\omega_\pm=m/\omega_\pm$ and
$\partial_mk_\pm=-m/k_\pm$.
\end{proof}

Each $\tau_\pm$ is the proper time that an asymptotic carrier accumulates over the duration
$\tau_0$, at the rate $\dd\tau/\dd t=S=m/\omega$, or across the width $L$, at the rate
$\dd\tau/\dd x=m/k$. The weight $\coth(\pi\tau_0\omega)=1+2n_{\rm B}(\omega)$ is a Bose factor at the
energy temperature $1/2\pi\tau_0$. Local effective temperatures of Unruh type have been used to characterize the Sauter pulse \cite{YaoEtAl2025}. In the symmetric
cases $k=0$ and $\varepsilon=0$, up to exponentially small terms,
\[
 -\partial_m\ln P\simeq2\pi\tau_{\rm prop},\qquad
 \tau_{\rm prop}=\frac{\tau_0m}{\sqrt{m^2+F^2\tau_0^2}}\ \ \text{or}\ \ \frac{Lm}{\sqrt{F^2L^2-m^2}},
\]
that is, the mass temperature $T_m=1/2\pi\tau_{\rm prop}$ is
\begin{equation}\label{eq:TdS}
 T_m=\frac{\sqrt{a^2+\tau_0^{-2}}}{2\pi}\quad\text{(pulse)},\qquad
 T_m=\frac{\sqrt{a^2-L^{-2}}}{2\pi}\quad\text{(junction)}.
\end{equation}
These are the temperatures of an observer with acceleration $a$ in de Sitter space with
$H=1/\tau_0$ and in anti-de Sitter space of radius $L$
\cite{NarnhoferPeterThirring1996,DeserLevin1997}, and $2\pi\tau_{\rm prop}$ is the circumference
\eqref{eq:circ} with $K=1/\tau_0^2$ or $K=-1/L^2$.

The sign comes from the motion--staticity relation. The pulse fixes the momentum and derives
the energy, $\omega^2=p^2+m^2$, so that $\tau_{\rm prop}=\tau_0S$ with $S=m/\omega$ on the compact
sphere. The junction fixes the energy and derives the momentum, $k^2=\varepsilon^2-m^2$, so that
$\tau_{\rm prop}=L\,m/k$ on the hyperbola. For $m\ge FL$, that is $a\le1/L$, the Klein window
closes and no closed Euclidean orbit exists. This is the flat-space counterpart of the
Breitenlohner--Freedman bound below which an electric field in AdS$_2$ creates no pairs
\cite{PiolineTroost2005,KimPage2008}. That pair creation in dS$_2$ and AdS$_2$ is related by analytic
continuation in the curvature, with reciprocal pair numbers, is known
\cite{KimHwangWang2022,ChenEtAl2025}. Integrating
$2\pi\tau_{\rm prop}$ over the mass gives the exponents
\[
 -\ln P\simeq\frac{\pi m^2}{F}\,\frac2{1+\sqrt{1\pm\gamma^2}},\qquad
 \gamma=\frac m{F\tau_0}\ \ \text{or}\ \ \frac m{FL},
\]
with the upper sign for the pulse, which are the known exponents of the temporal and spatial
Sauter fields \cite{DunneSchubert2005,KimPage2007}; they are related by $\gamma\to i\gamma$.

\paragraph{General profiles.} For a single-peaked field that depends on $t$ or on $x$ only,
write it near its peak as $F(1-c\,t^2)$ or $F(1-c\,x^2)$. The turning points of the
semiclassical problem lie at distance of order $m/F$, so to first order beyond the constant
field the exponent is linear in $cm^2/F^2$ and depends on the profile only through $c$; the
coefficient can be read from the Sauter profiles, for which $c=1/\tau_0^2$ or $1/L^2$. Writing
$c$ as an effective curvature,
\begin{equation}\label{eq:Keff}
 K=\frac{\Box\mathcal E}{2\mathcal E}\Big|_{\rm peak},\qquad \Box=-\partial_t^2+\partial_x^2,
\end{equation}
where $\mathcal E$ is the field profile, gives $K=1/\tau_0^2$ and $-1/L^2$ for the Sauter
profiles, for which \eqref{eq:circ} is exact, and
$-\partial_m\ln P\simeq2\pi/\sqrt{a^2+K}$ to leading order otherwise. Integration over the mass
gives $-\ln P\simeq(\pi m^2/F)(1-Km^2/4F^2)$. For an oscillating field $F\cos\omega_0t$ one has
$K=\omega_0^2/2$, and the correction is $1-\gamma^2/8$ with the Keldysh parameter
$\gamma=m\omega_0/F$ \cite{Keldysh1965}. This is the small-$\gamma$ expansion of the
Br\'ezin--Itzykson--Popov exponent \cite{BrezinItzykson1970,Popov1972}. For Gaussian profiles
$\exp(-t^2/2b^2)$ and $\exp(-x^2/2b^2)$, with $K=\pm1/2b^2$, the numerical mass responses agree
with \eqref{eq:circ} to $10^{-4}$ for $m/Fb\approx0.3$ and to about $1\%$ at $m/Fb=1.2$
(Table~\ref{tab:circ}).

\begin{table}[t]
\centering\small
\begin{tabular}{@{}llccc@{}}
\toprule
profile & parameters & $-\partial_m\ln P$ (numerical) & $2\pi/\sqrt{a^2+K}$ & flat $2\pi/a$\\ \midrule
Sauter pulse & $\tau_0=2$, $m=1.5$ & 7.5398 & 7.5398 & 9.4248\\
Sauter pulse & $\tau_0=1$, $m=1$ & 4.4441 & 4.4429 & 6.2832\\
Sauter junction & $L=2$, $m=1.5$ & 14.2489 & 14.2489 & 9.4248\\
Sauter junction & $L=8$, $m=1$ & 6.3329 & 6.3329 & 6.2832\\
Gaussian pulse & $b=3$, $m=0.8$ & 4.9393 & 4.9395 & 5.0265\\
Gaussian pulse & $b=1.5$, $m=1.2$ & 6.5818 & 6.5626 & 7.5398\\
Gaussian pulse & $b=1$, $m=1.2$ & 5.8179 & 5.7491 & 7.5398\\
Gaussian junction & $b=4$, $m=1.2$ & 7.7161 & 7.7154 & 7.5398\\
Gaussian junction & $b=2.5$, $m=1.2$ & 8.0210 & 8.0156 & 7.5398\\
\bottomrule
\end{tabular}
\caption{Mass response of pair creation against the circumference \eqref{eq:circ}, with $F=1$,
$a=F/m$ and $K$ from \eqref{eq:Keff}. Pulses at $k=0$, junctions at $\varepsilon=0$. In the second
row the difference is the factor $\coth(\pi\tau_0\omega)$ of \eqref{eq:pulsemass}. Pulses shorten the
circumference and junctions lengthen it.}
\label{tab:circ}
\end{table}

\paragraph{Precision of the identification.} The equality of a mass response with a circumference is a statement about a stationary exponent. At fixed external field, for an isolated smooth branch of stationary closed paths of $\mathcal S_m[z]=m\ell[z]+ie\oint A\cdot\dd z$, the envelope identity is $\dd\mathcal S_{\rm inst}/\dd m=\ell[z_m]$: the path variation vanishes by stationarity, with no endpoint term on a closed loop. For complex saddles the length is analytically continued and need not be a real positive circumference. Let $F>0$ be the peak force and $a=F/m$. At the symmetric saddle of a temporal Sauter pulse with duration $\tau_0$, Wick rotation gives the tangent component $a\tau_0\tan(y/\tau_0)$ in the cyclic direction. The real primitive Euclidean orbit has length
\[
 4\int_0^{\tau_0\arctan(1/(a\tau_0))}
 \frac{\dd y}{\sqrt{1-a^2\tau_0^2\tan^2(y/\tau_0)}}=
 \frac{2\pi}{\sqrt{a^2+\tau_0^{-2}}}.
\]
For a spatial junction of width $L$, the cyclic component is $aL\tanh(x/L)$, giving
\[
 4\int_0^{L\operatorname{artanh}(1/(aL))}
 \frac{\dd x}{\sqrt{1-a^2L^2\tanh^2(x/L)}}=
 \frac{2\pi}{\sqrt{a^2-L^{-2}}},\qquad aL>1.
\]
Set $u=a\tau_0\tan(y/\tau_0)$ or $u=aL\tanh(x/L)$ and then $u=\sin\theta$ to evaluate both integrals. The junction primitive orbit ceases to close at $aL=1$; its length diverges from above. The pulse shortens the flat-space period and the junction lengthens it, in agreement with the known explicit solutions.

The exact stationary-action lengths equal the circumference of a constant-curvature circle with geodesic curvature $a$ on the corresponding model surface, $K=\tau_0^{-2}$ or $K=-L^{-2}$. This equality is not a local isometry between the flat Euclidean instanton trajectory and the model constant-curvature disk; the varying field produces variable geodesic curvature along the actual plane loop. If $P=C(m)e^{-\mathcal S_{\rm inst}/\hbar}$ in the single-saddle approximation, then
$-\hbar\partial_m\log P=\ell-\hbar\partial_m\log C$.
Exact mode populations, prefactors, multiple saddles, and approaching a threshold can spoil an identification with the bare circumference. Thus the half-period interpretation concerns the stationary exponent, not an exact universal probability derivative. The remainders $\epsilon_t,\epsilon_x$ and the $\coth$ weights of Proposition~\ref{prop:sautermass} are the exact form of these corrections. No spacetime curvature of a flat electromagnetic background is implied.

\paragraph{The imaginary half period.} In the pair channel the mass clock is
$\im\tau_\w=\tfrac12\partial_m\ln P\simeq-\pi\tau_{\rm prop}=-1/2T_m$, minus half the Euclidean
period of the instanton. Across a symmetric gap the same holds exactly, with no real part
(Theorem~\ref{thm:real}). At a horizon the half period appears elsewhere: the energy clock
acquires $-i\pi/\kappa=-i/2T_{\rm H}$ between the pair and no-pair channels while the mass clock
stays real (Section~\ref{sec:horizon}). In both cases the imaginary half period sits on the clock
conjugate to the coordinate that closes in the Euclidean section: Killing time for a horizon,
proper time for a worldline instanton.

\section{Without symmetry: response geometry and the limits of mass clocks}\label{sec:beyond}

Two questions remain when no symmetry is assumed: what a family of mass responses determines about the background, and when a mass response is a proper time at all.

\subsection{The geometry of local mass responses}\label{sec:nosym}

The plane laws need a background that depends on one coordinate. Without any symmetry the boundary theorem of Section~\ref{sec:gram} still holds, but it retains only populations. Here we show what a family of local, coherently labelled mass responses determines instead: the metric, the connection up to gauge, and through clock edges in causal diamonds the tidal curvature.

\subsubsection{Exact local mass-response tomography}
\label{sec:local}

Choose coordinates and an adapted orthonormal tetrad with line element
\[
 g=-N^2\dd t^2+h_{ij}(\dd x^i-b^i\dd t)(\dd x^j-b^j\dd t),
 \qquad N>0 .
\]
With this sign convention the normal is $N^{-1}(\partial_t+b^i\partial_i)$. In a mass-independent Hilbert-space trivialization of the Cauchy spinors, the Dirac Hamiltonian has principal part
\[
 H_m(t)=\tfrac12\{b^i+N\alpha^ae_a{}^i,-i\hbar\partial_i\}
       +N\beta m+H_0(t,x).
\]
Here $e_a{}^ie_a{}^j=h^{ij}$, $\{\alpha^a,\alpha^b\}=2\delta^{ab}\Id$, $\{\alpha^a,\beta\}=0$, $\beta^2=\Id$; $H_0$ collects the mass-independent zero-order terms, including the electromagnetic potential and spin connection. This standard form is the only dynamical input \cite{ObukhovSilenkoTeryaev2013,Arminjon2015}. Smooth local cutoffs may be used for all multiplication operators, and commutator identities are initially on a common smooth core.

Let $U(t,t_0)$ be the unperturbed propagator. Perturb the rest mass by $m\mapsto m+\epsilon w(t)f(x)$, with an independently controlled real window $w$ and spatial mask $f$. Duhamel differentiation gives the self-adjoint response
\begin{equation}\label{eq:duhamel}
 i\hbar U(t_1,t_0)^\dagger\partial_\epsilon U_\epsilon(t_1,t_0)|_0
   =\int_{t_0}^{t_1}w(t)M_t(f)\,\dd t,
 \qquad M_t(f)=U(t,t_0)^\dagger N\beta f U(t,t_0).
\end{equation}
For fixed prepared and selected vectors $a,c$, put $\mathcal A_\epsilon=\langle c,U_\epsilon a\rangle$ and denote the integral in \eqref{eq:duhamel} by $Q_w(f)$. If $\mathcal A_0\ne0$, then\[ i\hbar\partial_\epsilon\log\mathcal A_\epsilon|_0=\frac{\langle c,UQ_w(f)a\rangle}{\langle c,Ua\rangle}.\] This is the conditional mass clock, while $Q_w(f)$ itself is an unconditioned response operator. Thus short windows recover $M_t(f)$ as a strong limit; matrix elements can be determined by calibrated interferometric response and polarization, not by an unlabelled scalar tunnelling delay alone.

\begin{theorem}\label{thm:metric}
Suppose that the response family $M_t(f)$ is known on an open spacetime coordinate neighbourhood for sufficiently many spatial masks and times, including $f=1$ locally. Assume a smooth mass-independent minimal Dirac coupling and access to a common coherent operator representation. Then this family determines all ten components of the metric in the chosen coordinates. In particular, put
\begin{gather*}
 J_t=\sgn M_t(1),\quad
 X_t(f)=M_t(1)^{-1}M_t(f),\quad V_t(f)=\partial_t X_t(f),\\
 V_t^\pm(f)=\tfrac12(V_t(f)\pm J_tV_t(f)J_t).
\end{gather*}
The reconstruction identities are
\begin{align}
 M_t(1)^2&=X_t(N^2),\\
 V_t^+(f)&=X_t(b^i\partial_i f),\\
 \tfrac12\{V_t^-(f),V_t^-(g)\}
   &=X_t(N^2h^{ij}\partial_i f\partial_jg).
 \label{eq:metric}
\end{align}
The inverse is understood locally where $N$ is bounded away from zero. Knowledge of the smooth family on an open set determines the Riemann tensor, hence its Ricci and Weyl parts, there.
\end{theorem}
\begin{proof}
Equation~\eqref{eq:duhamel} gives $X_t(f)=U^\dagger f U$ and $J_t=U^\dagger\beta U$. For a time-independent mask,
\[
 V_t(f)=\frac{i}{\hbar}U^\dagger[H_m,f]U
 =U^\dagger(b^i+N\alpha^ae_a{}^i)\partial_i f\,U .
\]
The even/odd split under $\beta$ separates the shift and spatial Clifford part. The Clifford anticommutator gives the last line of \eqref{eq:metric}; the mass involution gives the first. For coordinate masks $x^i$ near a point, the multiplication algebra $X_t$ identifies $N^2,b^i,N^2h^{ij}$; positive lapse fixes $N$, and matrix inversion fixes $h_{ij}$. Thus
$g_{ij}=h_{ij}$, $g_{0i}=-h_{ij}b^j$, $g_{00}=-N^2+h_{ij}b^ib^j$. Differentiation of these smooth functions gives the Levi--Civita curvature. Zero-order terms commute with the masks, including the electromagnetic potentials; they need not be determined first.
\end{proof}

The moving spatial algebra $X_t$ is a mass-response construction, not an independently supplied Dirac principal symbol. This is the operational link to the motion--staticity sphere: the same rest-mass matrix $\beta$ that represents staticity separates the motion coefficients from the shift through its Clifford anticommutation. Metric recovery from Clifford commutators is standard in spectral geometry; temporal Clifford structures and causal geometry are studied in \cite{Franco2012,FrancoEckstein2013}. The contribution here is the specific Duhamel-response factorization and reconstruction protocol, rather than a new equivalence between a Dirac operator and a metric.

\begin{remark}
The result assumes the ability to vary local mass independently while holding other couplings and the background fixed. If an unknown scalar multiplier renormalizes the mass perturbation, $M_t(1)^2$ gives its square times $N^2$; absolute normalization must then be calibrated. A single clock spectrum cannot replace these jointly labelled operator data. Nor does the theorem distinguish different geometries that are related by the coordinate and spin-frame gauge transformations of the protocol. It reconstructs a classical metric, not its quantum state or Einstein dynamics.
\end{remark}

\subsubsection{What the coherent response determines beyond the metric}
\label{sec:connection}

The two spacetime-metric constructions in Sections~\ref{sec:local} and~\ref{sec:moments} use different data, not two different physical metrics. The first extracts a cometric by polarization of Clifford anticommutators; the second measures a positive-branch velocity covariance. For the common calibrated Dirac model they give the same $N^2h^{ij}$. At a single event the familiar compact hemisphere $|\mathbf D|^2+S^2=1$, $S>0$, and the unit future hyperboloid are related by $u=(1,\mathbf D)/S$. Their induced positive metrics obey $u^*h_{\rm hyp}=S^{-2}h_{\rm sph}$. This elementary projective identity concerns velocity space, not a second spacetime metric. In particular neither the sphere nor the hyperboloid at one event determines spacetime derivatives of the metric.

The coherent operator family of Theorem~\ref{thm:metric} contains more than these pointwise quadratic data. The following identifies its local residual ambiguity. We work on a smoothly trivialized coordinate cylinder with a fixed comparison at the initial slice, using an irreducible four-component Dirac module. Arbitrary unknown nonminimal zero-order interactions are excluded when interpreting the result as an electromagnetic connection.

\begin{theorem}\label{thm:connection}
Suppose two smooth minimally coupled Dirac evolutions as in Theorem~\ref{thm:metric}, with the same nonzero calibrated electric charge, have identical complete local coherent mass-response families on the cylinder, including common reference data and all spatial masks. Then their metrics coincide in the labelled coordinates. After identifying their adapted Clifford frames, the Hamiltonians are related by a local scalar unitary gauge. Consequently the common response determines the Levi--Civita connection and the electromagnetic field strength on the cylinder. On a contractible patch it identifies the minimally coupled spinorial connection up to its usual gauge, not an absolute electromagnetic potential.
\end{theorem}
\begin{proof}
Write $W(t)=U_2(t,t_0)U_1(t,t_0)^\dagger$ on the common slice Hilbert space, with the Clifford frames identified using the recovered metric. Equality of $X_t(f)$ implies $Wf=fW$ for every scalar mask $f$, hence $W$ acts by multiplication by a unitary matrix field. Equality of $M_t(1)$ implies $W\beta W^\dagger=\beta$; equality of $V_t^-(f)$ for the three coordinate masks gives $W\alpha^aW^\dagger=\alpha^a$. These four Clifford generators act irreducibly, so Schur's lemma gives $W=e^{i\chi}\Id$ locally. Differentiating $U_2=WU_1$ yields
\[
 H_2=WH_1W^\dagger+i\hbar\dot W W^\dagger .
\]
For the convention $p_i-q A_i$ and scalar potential $q\varphi$, this changes $qA_i$ by $\hbar\partial_i\chi$ and $q\varphi$ by $-\hbar\partial_t\chi$. Indeed $W(-i\hbar\partial_i)W^\dagger=-i\hbar\partial_i-\hbar\partial_i\chi$. The difference of the two minimal-coupling Hamiltonians is faithful in the independent matrices $\Id,\alpha^a$, and the spin connection is already fixed by the common metric and frame. Thus the local electromagnetic curvatures agree. The argument uses the full operator family, not only its eigenvalues or diagonal responses.
\end{proof}

An explicit local inverse is available once a smooth representative $U(t,t_0)$ of the response intertwiners has been chosen: $H=i\hbar\dot U U^\dagger$. In a fixed adapted frame let $K=H-H_g$ be the multiplication part left after subtracting the minimally coupled gravitational Hamiltonian with zero electromagnetic potential for the reconstructed metric. Writing
\[
 K=q(\varphi-b^i A_i)\Id-qN\alpha^a e_a{}^i A_i
\]
gives $q A_i=-(4N)^{-1} e^a{}_i\tr(\alpha^a K)$ and $q\varphi=\tr K/4+q b^iA_i$, where $e^a{}_i$ is the inverse spatial coframe and traces are on four spinor components. Different smooth representatives give exactly the gauge change in the theorem. These expressions assume the complete response data are realized by the stated minimally coupled model.

The theorem is an identifiability result for an idealized data family; it does not assert local recovery from finitely many noisy measurements. It is closely related to standard uniqueness of the Clifford connection modulo its commutant \cite{LawsonMichelsohn1989} and to inverse Dirac scattering for electromagnetic fields \cite{Ito1998}, which starts with different, asymptotic data. The mass-response factorization is the additional operational input here. In particular the combined curvature of the minimally coupled connection is the ordinary spin curvature plus the central electromagnetic curvature, with no equation relating their strengths.

There is an important global limitation. The pointwise Clifford module and all normalized local motion--staticity relations are unchanged by twisting the spinor bundle $\mathcal S$ by a Hermitian line bundle $L$: $\operatorname{End}(\mathcal S\otimes L)\simeq\operatorname{End}(\mathcal S)$ as Clifford-algebra representations. In the spin$^c$ description the determinant line $L_{\rm det}$ changes to $L_{\rm det}\otimes L^2$, hence its first Chern class changes by $2c_1(L)$. The standard condition $c_1(L_{\rm det})\equiv w_2(TM)\pmod 2$ is understood for the determinant line of the spin$^c$ structure (not the determinant of the rank-four spinor bundle) \cite{LawsonMichelsohn1989}. Thus the local sphere algebra cannot select a global spin$^c$ lift, a line-bundle connection, or a charge normalization. Globally coherent response data with transport around noncontractible loops can contain additional holonomy information; the local obstruction does not rule out such data. These are restrictions on the scope of the common reconstruction, not new topological classification results or a unification of gravitational and gauge dynamics.

\subsubsection{A spectral-moment alternative}
\label{sec:moments}

The exact theorem uses full response operators. A distinct route uses localized, calibrated spectral traces in a positive-energy semiclassical regime. We state the conditions explicitly, since an instantaneous positive-energy branch is not an invariant subspace of arbitrary time-dependent Dirac evolution. Write
$E_p=\sqrt{m^2+h^{ij}p_ip_j}$ and $Q^{ij}=N^2h^{ij}$. The positive branch has clock symbol $w_m=Nm/E_p$ and group velocity
\[
 v^i=b^i+N h^{ij}p_j/E_p .
\]
An electromagnetic vector potential shifts the canonical momentum, without changing integrals over the whole kinetic momentum fibre. Use a two-spin branch and the Liouville measure $(2\pi\hbar)^{-3}\dd x\dd p$ per spin. Trace densities below mean leading local Weyl coefficients, not exact finite-$\hbar$ traces. Uniform momentum integrability and an adiabatic, microlocal positive-branch reduction are required. See \cite{DimassiSjostrand1999} for the underlying semiclassical trace methods.

\begin{proposition}\label{prop:moments}
Let $c_n(x)$ denote the local leading spectral density of the $n$th power of the normalized short-window positive mass clock ($n>3$). Define the normalized mixed-window velocity moments with the fourth-power weight by
\[
 \langle v^i\rangle_4=
 \frac{\int w_m^4v^i\dd p}{\int w_m^4\dd p},\qquad
 \Sigma^{ij}_4=\langle(v^i-\langle v^i\rangle_4)(v^j-\langle v^j\rangle_4)\rangle_4 .
\]
Then
\[
 b^i=\langle v^i\rangle_4,\qquad Q^{ij}=4\Sigma^{ij}_4,\qquad
 c_4=\frac{m^3}{4\pi\hbar^3}\frac{N^7}{\sqrt{\det Q}},
 \qquad
 N=\left(\frac{4\pi\hbar^3c_4\sqrt{\det Q}}{m^3}\right)^{1/7}.
\]
Consequently $h^{ij}=Q^{ij}/N^2$. Independently,
$c_6/c_4=N^2/4$ in the same branch and normalization.
\end{proposition}
\begin{proof}
Set $p=m h^{1/2}q$ at the chosen point. Then
$\dd p=m^3\sqrt{\det h}\,\dd q$ and $w_m=N(1+|q|^2)^{-1/2}$. Rotational invariance eliminates the first centered moment. The radial integrals
\[
 \int_{\R^3}(1+|q|^2)^{-2}\dd q=\pi^2,\qquad
 \int_{\R^3}(1+|q|^2)^{-3}\dd q=\pi^2/4
\]
give $\langle |q|^2/(1+|q|^2)\rangle_4=3/4$, so each coordinate contributes $1/4$. This proves the covariance. Multiplying by the two-spin Weyl density yields
$c_4=m^3N^4\sqrt{\det h}/(4\pi\hbar^3)$. Since $\sqrt{\det h}=N^3/\sqrt{\det Q}$, the inversion and the sixth-moment check follow.
\end{proof}

To specify mixed-window access, let $W$ be the normalized short-window positive clock at the initial time and $X_{t+\varepsilon}(f)$ the propagated spatial mask in this branch. Define $Y_\varepsilon(f)=[X_{t+\varepsilon}(f)-X_t(f)]/\varepsilon$. A localized symmetrized trace of $W^4Y_\varepsilon(f)$ or $W^4\{Y_\varepsilon(f),Y_\varepsilon(g)\}/2$ produces the above moments in the leading symbol limit followed by $\varepsilon\to0$. In fact the derivative of the transported mask symbol is $v^i\partial_i f$. The joint traces can be recovered by polarization of sufficiently many labelled response combinations; individual spectral lists of the two clocks alone generally do not determine their cross moments. Cutoffs in position and momentum may be used first, followed by a local density and full-fibre limit when the symbols have an integrable majorant. A finite momentum aperture changes the numerical coefficients and requires separate calibration. The fourth moment fixes the absolute lapse scale, while the sixth provides a redundant check rather than a second necessary geometric datum.

These formulas are a specific mass-clock application of Weyl trace calculus and the relation $S=m/E_p$. They are not a claim that arbitrary Lorentzian metrics are determined by a single ordinary Dirac eigenvalue sequence. Neither spin-dependent subprincipal corrections nor finite-time pair mixing have been included in these leading coefficients.

\subsubsection{Causal-diamond clock edges and tidal reconstruction}
\label{sec:edge}

The local formulas use spatially resolved response families. The following result identifies a more geometric observable in a geodesic diamond. It is deliberately separated into an exact classical edge-volume statement and a conditional spectral consequence. The connection of the van Vleck determinant to geodesic focusing and semiclassical propagation is classical \cite{Visser1993}, and universal curvature expansions of the volume and other geometric quantities of small causal diamonds are known \cite{GibbonsSolodukhin2007}. Our target is different: the occurrence of the van Vleck determinant in the upper edge of the accumulated mass-clock distribution.

Let $D=I^+(p)\cap I^-(q)$ lie in a convex normal neighbourhood, with central maximizing timelike geodesic $\gamma:[0,s]\to D$ of proper duration $s>0$, and no conjugate points. Use Fermi coordinates around $\gamma$ with transverse coordinates $x\in\R^3$. Let $k$ be the initial transverse canonical momentum divided by $m$, with parallel orthonormal coordinates, for a freely falling massive carrier. Consider initial data in a compact microlocal neighbourhood of $(0,0)$ on the initial Fermi slice and denote by $\ell_D(x,k)$ the proper time accumulated between entry into and exit from $D$. The clock is centered at the maximum $s$; the momentum is kinetic and no external nongravitational force acts. The transverse Jacobi matrices $A(s),B(s)$ satisfy
\[
 A''+\mathcal E A=0,\quad B''+\mathcal E B=0,\quad
 A(0)=\Id,\ A'(0)=0,\ B(0)=0,\ B'(0)=\Id,
\]
where $\mathcal E_{ij}=R(e_i,\dot\gamma,e_j,\dot\gamma)$ in the convention of the Jacobi equation. The endpoint displacement on the final slice is
$y=A(s)x+B(s)k+O((|x|+|k|)^2)$.

\begin{theorem}\label{thm:edge}
For the above local diamond clock, the near-maximum phase-space region
$\ell_D>s-\delta$ has, as $\delta\downarrow0$, canonical volume
\[
 \operatorname{Vol}_{x,p}(\ell_D>s-\delta)
 =\frac{4\pi^2m^3}{45|\det B(s)|}\delta^6+o(\delta^6).
\]
For the rescaled variables $X=x/\delta$, $K=k/\delta$, the limiting normalized phase-space covariance matrices obey
\begin{align*}
 C_{XX}&=\Id/14,& C_{KX}&=-B^{-1}A/14,\\
 C_{KK}&=B^{-1}(\Id+AA^{\mathsf T})B^{-\mathsf T}/14 .
\end{align*}
In particular the conditional covariance (Schur complement) satisfies
\begin{equation}\label{eq:schur}
 14\left(C_{KK}-C_{KX}C_{XX}^{-1}C_{XK}\right)
 =(B^{\mathsf T}B)^{-1}.
\end{equation}
\end{theorem}
\begin{proof}
Near the two vertices, the null cone has Fermi-time offset $|x|+O((|x|+|k|)^2)$ at entry and $|y|+O((|x|+|k|)^2)$ at exit. This follows from the local light cone expansion and the fact that the near-central probe's transverse coordinate speed is $O(|x|+|k|)$. Along the interior of the central geodesic the first variation of proper duration at the fixed transverse endpoint slices vanishes, since the endpoint velocities of the central carrier are normal to those slices. Equivalently, the Fermi metric has vanishing first spatial derivatives on the central geodesic. Thus
\[
 s-\ell_D(x,k)=|x|+|A x+B k|+O((|x|+|k|)^2).
\]
Nonsingularity of $B$ makes the leading homogeneous form coercive; in a sufficiently small fixed neighbourhood the entire upper edge lies at $|x|+|k|=O(\delta)$. Under rescaling, and then the linear coordinate $Y=AX+BK$, the limiting domain is $|X|+|Y|<1$. Its volume is
\[
 (4\pi)^2\int_{r,t\ge0,\,r+t<1}r^2t^2\dd r\dd t=4\pi^2/45 .
\]
The Jacobians from $(X,K)$ to $(X,Y)$ and from $k$ to momentum give $|\det B|^{-1}$ and $m^3$. The boundary has measure zero, so dominated convergence yields the leading volume and moments. Symmetry gives $C_{XY}=0$; beta integrals give $\mathbb E|X|^2=3/14$, so $C_{XX}=C_{YY}=\Id/14$. Substituting $K=B^{-1}(Y-AX)$ yields all the covariance formulas and \eqref{eq:schur}.
\end{proof}

\begin{corollary}\label{cor:weyl}
Assume a self-adjoint positive-branch diamond mass-clock quantization $Q_D$ with leading symbol $\ell_D$, microlocally localized near the central geodesic, whose counting and weighted spectral traces satisfy the semiclassical Weyl law at fixed regular thresholds. Count both spin polarizations. Then
\[
 \lim_{\delta\downarrow0}\lim_{\hbar\downarrow0}
 \frac{\hbar^3}{\delta^6}
 \#\{\lambda_j(Q_D)>s-\delta\}
 =\frac{m^3}{45\pi|\det B(s)|}
 =\frac{\Delta(p,q)m^3}{45\pi s^3}.
\]
Here $\Delta=s^3/\det B(s)$ is the timelike van Vleck determinant on the conjugate-point-free branch. The corresponding localized, symmetrized weighted traces over the upper-edge projector give the covariance in Theorem~\ref{thm:edge}, in the same iterated limit.
\end{corollary}
\begin{proof}
Multiply the phase-space volume by $2/(2\pi\hbar)^3$ and apply the assumed Weyl law. For each fixed threshold the weighted trace version applies to the normalized bounded cutoffs of $X,K$ and their symmetrized products. Take the subsequent edge limit. The van Vleck equality follows from the exponential-map Jacobi determinant in parallel frames \cite{Visser1993}.
\end{proof}

A proposed realization is a positive-energy reduction of the Duhamel clock for a mass mask supported in the diamond; on the free geodesic branch, the principal symbol of the integrated mass-clock equals $\int_D\dd\tau$. Smooth approximations to the null boundary and microlocal cutoffs should be removed with control of the threshold and the Weyl remainder. The corollary is conditional on this control. It does not assert a sharp joint $\delta,\hbar$ error or a discrete spectrum for an arbitrary unlocalized relativistic clock. The phase-space quantity is the proven geometric part. The spectral count alone gives only the determinant (focusing), not all tidal components; eigenprojector-weighted position and momentum correlations supply the extra information.

\begin{theorem}\label{thm:tidal}
Suppose the covariance in \eqref{eq:schur} is known for an open family of diamond durations along one geodesic, beginning at its initial event and ending before the first conjugate point. Then the complete tidal matrix $\mathcal E(s)$ in a parallel frame is determined. At one event, measurements along five suitably chosen future timelike directions suffice to determine the algebraic Riemann tensor in four dimensions.
\end{theorem}
\begin{proof}
Put $P=(B^{\mathsf T}B)^{1/2}$ and write $B=OP$ with $O$ orthogonal. The Jacobi equation with $\mathcal E$ symmetric gives the conserved Wronskian
$B^{\mathsf T}B'-B'^{\mathsf T}B=0$. For $\Omega=O^{\mathsf T}O'$ it implies
\[
 2P\Omega P=P'P-PP',\qquad O'=O\Omega.
\]
The initial condition follows from $B(s)=s\Id+O(s^3)$: $O(0)=\Id$. Therefore the positive Jacobi metric fixes the orthogonal factor, and
$\mathcal E=-B''B^{-1}$. An instantaneous covariance alone cannot give these time derivatives. The construction becomes singular at conjugate points.

For the algebraic assertion at a fixed event, choose an orthonormal frame $e_0,e_1,e_2,e_3$. Take the five directions proportional to
\[
 4e_0,\quad 4e_0+e_1,\quad 4e_0+e_2,\quad
 4e_0+e_3,\quad 4e_0+e_1+e_2+e_3 .
\]
They are timelike. For each unnormalized $u$, measuring the tidal form on $u^\perp$ determines $R(e_i,u,e_j,u)$ by orthogonal projection of $e_i$ and scaling by $-g(u,u)$. Regard $R$ as a symmetric matrix on the bivectors ordered $01,02,03,12,13,23$. Its 21 upper-triangular entries in lexicographic order obey the single Bianchi row
$R_{01,23}-R_{02,13}+R_{03,12}=0$. Form the matrix of this row followed by the six rows $R(e_i,u,e_j,u)$, $1\le i\le j\le3$ in lexicographic order, for each of the five listed directions. With zero-based row numbers, the rows
\[
 0,1,2,3,4,5,6,8,9,10,11,12,13,15,17,18,19,20,22,25,26
\]
have determinant $-52776558133248$. Indeed each row is obtained by expanding the bivector products $(e_i\wedge u)^aR_{ab}(e_j\wedge u)^b$; the determinant uses unnormalized directions. Hence the system determines all entries including the Bianchi constraint. Comparing the recovered geodesic tidal data requires a calibrated common tangent frame.
\end{proof}

This is a route from a distribution of proper-time readouts to tidal geometry rather than from a single preferred clock to a curvature scalar. The Jacobi equation, the van Vleck determinant and algebraic polarization are standard Lorentzian geometry. Recovery of the curvature tensor using freely falling probes and clocks is already the subject of gravitational-compass and clock-gradiometry constructions \cite{Szekeres1965,PuetzfeldObukhovLaemmerzahl2018,HoganPuetzfeld2020}. The five-direction rank certificate is a sufficient explicit configuration for the present tidal data, not a claim to have originated curvature tomography. The step specific to the present approach is to use the upper edge of a rest-mass clock and the associated conditional covariance as Jacobi data. It remains to establish unconditional spectral convergence of a sharply supported relativistic diamond clock and quantitative stability of recovering second derivatives from noisy moment measurements. No assertion of a universal finite spectral resolution is intended.

\paragraph{Sharp number of tidal directions.}
The five-direction certificate in Theorem~\ref{thm:tidal} can be strengthened to a minimality statement for this particular data modality: a complete electric tidal form at each calibrated timelike direction at one event. This is not a minimal number of individual clocks, test masses or arbitrary curvature observables.

\begin{theorem}\label{thm:minobservers}
For unrestricted four-dimensional algebraic Riemann curvature, five timelike directions are necessary and sufficient in the sense that no choice of four suffices and some choice of five does. If the Ricci tensor is known, including vacuum as a special case, three directions are necessary and sufficient; a rest direction and two nonparallel boosts suffice.
\end{theorem}
\begin{proof}
For four linearly independent directions $u_i$, use them as a basis of the tangent space. The full tidal data $R(\cdot,u_i,\cdot,u_i)$ determine precisely the entries with a repeated index. A curvature tensor in their common kernel can have entries only with four distinct indices. The three off-diagonal entries on complementary bivectors satisfy one first Bianchi relation, leaving exactly two independent components. The same lower bound on the kernel dimension for dependent directions follows by approximating them by independent timelike directions and using upper semicontinuity of the kernel dimension. Sufficiency follows from the certificate of Theorem~\ref{thm:tidal}.

If Ricci is known, subtract its contribution to obtain the Weyl tensor $C$. Two electric Weyl forms carry at most ten components, but for distinct future unit timelike vectors $u,v$ they share the scalar $C(u,v,u,v)$: each computes it using the projection of the other vector to its rest space. This is a nontrivial linear relation on the two trace-free symmetric forms, so two directions cannot suffice. For sufficiency, suppose the electric form at $e_0$ vanishes. The Weyl tensor is then determined by the symmetric trace-free magnetic matrix $B$; its purely spatial components vanish and its mixed components are, up to convention, $C_{i0jk}=\epsilon_{jk\ell}B_{\ell i}$. For an unnormalized further direction $e_0+v n$ with $0<|v|<1$ and $|n|=1$, vanishing tidal data imply
\[
 [A_n,B]=0,\qquad (A_n)_{i\ell}=\epsilon_{ik\ell}n_k.
\]
This follows by expanding $C(e_i,e_0+vn,e_j,e_0+vn)$; the quadratic term vanishes. A real symmetric matrix commuting with this nonzero rotation generator is axisymmetric about $n$. Commuting with generators about two nonparallel axes forces it to be a scalar matrix, hence $B=0$ by tracelessness. This proves injectivity for three directions.
\end{proof}

The electric--magnetic Weyl decomposition and curvature compasses are classical \cite{Szekeres1965,PuetzfeldObukhovLaemmerzahl2018,HoganPuetzfeld2020}; reconstruction of algebraic curvature from the complete family of Jacobi operators is also established \cite{AndrejicLukic2023}. The sharp numbers refer specifically to the full tidal matrices recovered by the Jacobi clock data, conditional on that data being available; they do not count probes in the established clock-compass designs.

\subsection{The limits of mass clocks}\label{sec:limits}

The mass response has been treated so far as a proper time. Here we state exactly when it is one, by comparing it with the geometric duration of the probability current.

\subsubsection{Geometric duration and the ideal mass clock}
\label{sec:idealclock}

The scalar invariant proper-time integral of \cite{KudakaMatsumoto2004,KudakaMatsumoto2006} is the unmasked mass response used here. The question is whether it equals a separate geometric functional of the current; the answer does not follow from covariance of that integral or from an operator-valued velocity square. The metric reconstruction of Section~\ref{sec:local} is not a statement that every scalar mass clock reads the proper time of a quantum carrier. To make this distinction exact, consider smooth one-particle Dirac solutions with integrable densities on a prescribed classical spin spacetime, or their positive-weight statistical mixtures. Use an adapted orthonormal frame, with $\gamma^{\hat 0}=\beta$, $\gamma^{\hat a}=\beta\alpha^a$ and the usual mostly-minus Clifford convention relative to the mostly-plus tensor $g$. Put
\[
 J^\mu=\bar\psi\gamma^\mu\psi,\quad
 s=\bar\psi\psi,\quad p_5=i\bar\psi\gamma^5\psi,\quad
 Z=s+ip_5,\quad \rho=-g(n,J),\quad r=\sqrt{-g(J,J)}.
\]
Here $n$ is the future unit slice normal; bilinears are averaged linearly in a mixture. The current is future causal. The Fierz--Pauli--Kofink identity $r^2=|Z|^2$ for a pure spinor, and the polar angle of $Z$, are classical spinor identities, not new dynamics \cite{Takabayasi1957}. Define $\beta_5=i\beta\gamma^5$ and consider, in addition to the scalar mass intervention, an independently calibrated infinitesimal pseudoscalar insertion. For a real nonnegative spacetime mask $f$, the corresponding expectation readouts are
\[
 \tau_m=\int f s\,\dd V_g,\qquad
 \tau_5=\int f p_5\,\dd V_g.
\]
Indeed, the unconditioned generators in \eqref{eq:duhamel} have integrands $U^\dagger Nf\beta U$ and $U^\dagger Nf\beta_5 U$. The preparation and all background fields are held fixed in differentiation. Let
\[
 \mathcal T_Z=\int f|Z|\,\dd V_g,\qquad
 \mathcal T_J=\int f r\,\dd V_g,\qquad
 \mathcal T_n=\int f\rho\,\dd V_g .
\]
At $\rho>0$, set $\mathbf D=(D^a)$ with $D^a=J^{\hat a}/\rho$, $S=s/\rho$ and $P_5=p_5/\rho$. The local sphere of a pure spinor is $|\mathbf D|^2+S^2+P_5^2=1$; for a mixture the left side is at most one. The last two quantities have a geometric interpretation. Wherever $\rho>0$, the current trajectories satisfy $\dot x^\mu=J^\mu/J^t$ and $\dd\tau/\dd t=Nr/\rho$ (zero on null portions). If the normalized current is conserved, and its smooth flow transports the initial probability measure without boundary loss, its ensemble mean of the masked trajectory lengths is $\mathcal T_J$: the transported slice measure is $\rho\,\dd\Sigma$ and $\dd V_g=N\dd t\,\dd\Sigma$. This is a geometric functional of the probability current. Proper time along Dirac streamlines has appeared in earlier geometric interpretations \cite{Hestenes1991}; here there is no assertion that the curves are the actual ontological particle trajectories. The same definition applies to a mixed current, not to an average of lengths of an arbitrarily chosen decomposition into pure states.

\begin{theorem}\label{thm:clockhierarchy}
For the above class,
\begin{equation}\label{eq:clockhierarchy}
 \tau_m\leq|\tau_m+i\tau_5|\leq\mathcal T_Z
 \leq\mathcal T_J\leq\mathcal T_n.
\end{equation}
For a pure spinor, $\mathcal T_Z=\mathcal T_J$, and $\tau_m=\mathcal T_J$ precisely when $p_5=0$ and $s\geq0$ almost everywhere on the measurement support. In general,
\begin{equation}\label{eq:clockgap}
 \mathcal T_J-\tau_m=(\mathcal T_J-\mathcal T_Z)
 +(\mathcal T_Z-|\tau_m+i\tau_5|)
 +(|\tau_m+i\tau_5|-\tau_m).
\end{equation}
All three terms are nonnegative. They separate the local mixture defect, cancellation of the response phase over the measurement region, and mismatch of the common response direction.
\end{theorem}
\begin{proof}
For a mixture $J=\sum_i w_iJ_i$, $Z=\sum_i w_iZ_i$, the reverse triangle inequality on the future cone gives $r\geq\sum_iw_i r_i=\sum_i w_i|Z_i|\geq |Z|$. The remaining inequalities follow from the ordinary triangle inequality and $r\leq\rho$. The equality criterion follows pointwise from $\sqrt{s^2+p_5^2}\geq s$. The decomposition is telescopic.
\end{proof}

The compact and hyperbolic readouts also admit a common variational interpretation, using the ordinary circle support function and the reverse Cauchy--Schwarz inequality:
\begin{equation}\label{eq:dualclock}
 \sup_{\theta\in S^1}(s\cos\theta+p_5\sin\theta)
 =|Z|\leq r=\inf_{u\in\mathbb H^3}[-g(u,J)] .
\end{equation}
The equality is exact for each pure spinor. For a nonzero null current the last infimum is zero and is not attained. Independent local rotations of the infinitesimal mass insertion give $\sup_{\theta(\cdot)}\langle Q_\theta[f]\rangle=\mathcal T_Z$, whereas a single constant rotation gives $|\tau_m+i\tau_5|$. These suprema refer to labelled, independently calibrated protocols on a fixed state; they are not a state-independent clock observable. The local pointwise observer infimum integrates to $\mathcal T_J$ for unrestricted measurable frame choices with smooth approximations where appropriate; no single global inertial frame is asserted to realize it.

\begin{proposition}\label{prop:mixgap}
For a finite positive mixture with all nonzero component currents timelike, write $J_i=r_i u_i$, $Z_i=r_i e^{i\theta_i}$ and $-g(u_i,u_j)=\cosh\chi_{ij}$. Then
\begin{equation}\label{eq:mixgap}
 r^2-|Z|^2=2\sum_{i<j}w_iw_jr_ir_j
       [\cosh\chi_{ij}-\cos(\theta_i-\theta_j)].
\end{equation}
The coefficient in square brackets is $2\sinh^2(\chi_{ij}/2)+2\sin^2((\theta_i-\theta_j)/2)$. With positive weights and timelike components, the defect vanishes precisely when their normalized velocities and phase directions agree.
\end{proposition}
\begin{proof}
Expand the two quadratic forms; the diagonal terms cancel by the pure-state Fierz identity. Every pair term is nonnegative, and its vanishing is equivalent to both equalities. Null constituents can instead be included using the expression $-g(J_i,J_j)-\re(Z_i\overline Z_j)$, without assigning a rapidity to a null direction.
\end{proof}

This exact pairwise formula associates both the compact phase and the hyperbolic relative velocity with the loss of local scalar--pseudoscalar length. It is not a general entropy or purity formula; components with the same normalized velocity and phase may still be different states. On $r>0$, the normalized defect $\Xi=1-|Z|^2/r^2$ lies in $[0,1]$ and yields
\[
 \frac12\int fr\Xi\,\dd V_g\leq
 \mathcal T_J-\mathcal T_Z\leq\int fr\Xi\,\dd V_g,
\]
with zero integrands on $r=0$. This follows from $\Xi/2\leq1-\sqrt{1-\Xi}\leq\Xi$.

\paragraph{Equivalence principle and the clock hypothesis.}
The classical positive branch has $S=m/E_p$, $P_5=0$ and obeys the standard proper-time formula of Section~\ref{sec:changing}. It has no explicit acceleration term for a prescribed worldline. Its recovery assumes the same universally minimally coupled Lorentzian geometry for the carriers; it is not a derivation of universal matter coupling from a Clifford identity. The Einstein equivalence principle includes universality of free fall, local Lorentz invariance and local position invariance \cite{Will2014}. With minimal coupling the leading eikonal equation for neutral massive carriers is $g^{\mu\nu}p_\mu p_\nu=-m^2$, hence mass-independent free fall at the point-particle level. A species-dependent effective mass $m_i+\lambda_i R$ would leave the algebraic sphere intact but can change propagation and free fall. Nonideal quantum clocks and clock interferometry have been studied independently \cite{PaigePlatoKim2020,ZychEtAl2011,SmithAhmadi2020,SchachGiese2024,SorciEtAl2026}; the specific additional question addressed by \eqref{eq:clockhierarchy} is the precise ideality criterion for this particular scalar mass intervention relative to a current-geometric duration. Neither a generic failure of ordinary atomic clocks nor a violation of the classical clock hypothesis follows.

As a calibration example, in nonrotating Fermi coordinates around an accelerated reference curve, the standard near-curve metric expansion gives $N=1+a_i x^i+\tfrac12 R_{0i0j}x^ix^j+O(|x|^3)$ with the Jacobi curvature convention of Section~\ref{sec:edge}. A normalized, instantaneously prepared $\beta=+1$ profile of size $\ell$ with vanishing first moment and spatial covariance $\Sigma^{ij}$ then has short-window scalar response $1+\tfrac12R_{0i0j}\Sigma^{ij}+O(\ell^3)$. The linear acceleration contribution cancels by centering; in flat spacetime the nonrotating accelerated lapse is exactly $1+a_i x^i$ on the local patch. This follows directly by averaging the conventional Fermi lapse and is an application of gravitational clock gradiometry \cite{PuetzfeldObukhovLaemmerzahl2018}, not an independent tidal law. The preparation need not be a positive-energy packet, and the profile is an instantaneous mass-response probe rather than an arbitrary material clock.

\subsubsection{A positive-energy obstruction and an interferometric test}
\label{sec:clockobstruction}

The distinction in \eqref{eq:clockhierarchy} persists even if all occupied modes belong to a positive-energy eigenspace. On a flat spatial torus of volume $V$, fix $m>0$ and a nonzero allowed longitudinal momentum $p$. In the spin-polarized invariant two-component sector, use $\alpha_z=\sigma_x$, $\beta=\sigma_z$, $\beta_5=-\sigma_y$. For $E=\sqrt{p^2+m^2}$ put $\mu=m/E$, $\nu=p/E$ (take $p>0$) and
\[
 \psi_\pm=V^{-1/2}e^{\pm ipz/\hbar-iEt/\hbar}
          \binom{a}{\pm b},\quad
 a=\sqrt{(1+\mu)/2},\quad b=\sqrt{(1-\mu)/2}.
\]
These are two orthonormal positive-energy modes; in the four-component embedding the transverse currents vanish. Use the full-duration mask $1$ on $[0,T]$.

\begin{theorem}\label{thm:linearitynogo}
No state-independent self-adjoint observable on the free Dirac positive-energy space has expectation $\mathcal T_J$ for every normalized pure state, even in the above two-dimensional subspace $\mathcal V$. Moreover
\begin{equation}\label{eq:minimaxclock}
 \inf_{Q=Q^\dagger}\ 
 \sup_{\psi\in\mathcal V,\ \|\psi\|=1}
 |\langle\psi,Q\psi\rangle-\mathcal T_J(\psi)|
 =\frac T2(1-\mu).
\end{equation}
In the unrestricted free positive-energy space on the torus the optimal worst-case error is $T/2$.
\end{theorem}
\begin{proof}
For each of $\psi_\pm$, $\mathcal T_J=\tau_m=\mu T$. For the orthonormal pair $\phi_\pm=(\psi_+\pm\psi_-)/\sqrt2$, the two components have a relative imaginary phase, so the spatial current vanishes everywhere, while the density is positive and normalized. Thus $\mathcal T_J(\phi_\pm)=T$. The mass expectation remains $\mu T$, since the compression of the integrated scalar response to $\mathcal V$ is $\mu T\Id$. If a single $Q$ reproduced these four values, its trace over the two bases of $\mathcal V$ would be both $2\mu T$ and $2T$. If all errors are at most $\varepsilon$, the two trace intervals imply $4\varepsilon\geq2(1-\mu)T$. Conversely \eqref{eq:clockhierarchy} implies $\mu T\leq\mathcal T_J\leq T$ on this subspace, and the constant observable $T(1+\mu)\Id/2$ attains the bound. Taking arbitrarily large allowed momenta gives the unrestricted lower bound $T/2$, attained by $T\Id/2$ since $0\leq\mathcal T_J\leq T$.
\end{proof}

In contrast to the scalar proper-time operator of \cite{KudakaMatsumoto2006}, the specified current duration need not be an expectation. This is a nonlinearity obstruction for a specified geometric functional, not a general no-go theorem for quantum time observables. It also excludes a state-independent single-copy POVM with finite expectation realizing this functional on all these states, since its expectation would be affine in the state. Estimation on ensembles via spatial current tomography is not excluded; multi-copy estimation of nonlinear state functions is a standard quantum-information problem \cite{Brun2004}.

\paragraph{Controlled coherence and the local sign threshold.}
In the same two-mode space take a density matrix with diagonal weights $(1\pm d)/2$ and off-diagonal entry of modulus $C/2$, with $C\geq0$, $d^2+C^2\leq1$. Choose $\phi$ so that the local interference phase is $\xi=2pz/\hbar+\phi$. Direct expansion gives, with a choice of sign of $\beta_5$ consistent with this phase,
\begin{equation}\label{eq:twomodes}
 V\rho=1+\mu C\cos\xi,\qquad
 Vj_z=\nu d,\qquad
 Vs=\mu+C\cos\xi,\qquad
 Vp_5=-\nu C\sin\xi .
\end{equation}
(The sign of the last entry reverses with the orientation convention.) In particular
\begin{equation}\label{eq:negativeclock}
 S(z)=\frac{s}{\rho}=\frac{\mu+C\cos\xi}{1+\mu C\cos\xi},
 \qquad \min S=\frac{\mu-C}{1-\mu C}.
\end{equation}
The global scalar clock remains $\mu T$, but the local response is negative on a nonempty open set precisely for $C>\mu$. The negative fraction of one spatial fringe is $\pi^{-1}\arccos(\mu/C)$ in that case, and zero otherwise. For a symmetric bin $|\xi-\pi|\leq a_0$, the ratio of integrated scalar response to integrated occupation is obtained from the minimum in \eqref{eq:negativeclock} by replacing $C$ by $C\sin(a_0)/a_0$. Thus the threshold is robust to finite spatial resolution. For $E=2m$, $C=0.9$, $d=0$ the minimum is $-0.72727$, the negative fraction is $0.31251$, and the ratio for a bin of one quarter fringe ($a_0=\pi/4$) is $-0.52161$. This is a negative derivative under a local mass intervention, not backward proper time, a negative probability or negative energy.

A second prediction is spatially constant even though the separate bilinears oscillate:
\begin{equation}\label{eq:purity}
 V^2(\rho^2-j_z^2-s^2-p_5^2)
 =\nu^2(1-d^2-C^2)
 =2\nu^2(1-\tr\varrho^2).
\end{equation}
This follows by substitution or by \eqref{eq:mixgap}. Hence in this calibrated two-mode space alone the sphere defect equals a known factor times the linear entropy. At $d=0$, $\mu=1/2$, the defect changes from $0$ at $C=1$ to $3/4$ at $C=0$. The purity should be independently obtained from the two-mode density matrix, rather than defined by the sphere defect.

Equations~\eqref{eq:negativeclock}--\eqref{eq:purity} suggest a controlled experiment: prepare the two opposite modes with tunable relative phase and dephasing, measure the spatial occupation and current, and compare the scalar and pseudoscalar mass derivatives on the same spatial masks. In an effective digital two-mode realization, a path or momentum qubit labels the two modes and a second qubit represents the Dirac components. Fourier-phase readouts of the path qubit represent the spatial fringe; controlled insertions of $\beta$ and $\beta_5$ on that readout implement its local response to first order. This can test the formulas without a true spatially localized relativistic electron or a physical variation of its rest mass. A continuous analogue platform would also need a calibrated spatial mask and a check of leakage outside the prepared subspace. The calculations use known positive-energy spinors and ordinary interference; the targeted experimental signatures, not the spinors themselves, are the reason to retain them.

\paragraph{Finite-time response fluctuations.}
Even for a positive-energy plane wave whose mean clock is ideal, the unprojected mass generator may have nonzero variance. For fixed $\mathbf p$, set $H=\boldsymbol\alpha\cdot\mathbf p+m\beta$, $E=\sqrt{m^2+|\mathbf p|^2}$, $Q_m=\int_0^T e^{iHt/\hbar}\beta e^{-iHt/\hbar}\dd t$. Splitting $\beta=(m/E)(H/E)+B_\perp$ with $\{H,B_\perp\}=0$ gives, on an initial positive-energy eigenstate,
\[
 \langle Q_m\rangle=Tm/E,\qquad
 \operatorname{Var}Q_m=\frac{\hbar^2|\mathbf p|^2}{E^4}
                        \sin^2(ET/\hbar).
\]
The perpendicular component rotates with frequency $2E/\hbar$; such proper-time oscillations were already discussed in \cite{KudakaMatsumoto1999b,KudakaMatsumoto2006}. It disappears in the compression $P_+Q_m P_+=TmP_+/E$, and the unprojected variance also vanishes at $ET/\hbar\in\pi\mathbb Z$. The standard pure-state fidelity susceptibility for the two nearby mass evolutions gives $1-\mathcal F=(\delta m)^2\operatorname{Var}(Q_m)/\hbar^2+o((\delta m)^2)$ where $\mathcal F=|\langle U_{m-\delta m/2}\psi,U_{m+\delta m/2}\psi\rangle|^2$ uses the same fixed input \cite{PangJordan2017}. This is a calibration check for what is meant by the clock observable, not a new account of interband oscillations nor a claim about the intrinsic noise of an arbitrary physical clock.

\subsubsection{Time-dependent tests of the geometric clock deficit}
\label{sec:clockdrive}

A spatially homogeneous Dirac spin sector with externally controlled longitudinal momentum gives an exactly solvable inverse-control experiment. Inverse engineering and shortcuts to adiabaticity are standard control methods \cite{GueryOdelinEtAl2019}; the objective here is to quantify the mass-clock gap for a drive with positive-energy endpoints. Let
\[
 H(t)=p(t)\sigma_x+m\sigma_z,\qquad m>0,
 \quad D=\langle\sigma_x\rangle,\quad S=\langle\sigma_z\rangle,
 \quad P_5=-\langle\sigma_y\rangle .
\]
Here $p(t)$ is the kinetic momentum of a fixed Fourier sector, not the mean velocity times a constant mass. We use $c=1$ throughout; on restoring units $p$ in this Hamiltonian is replaced by $cp$ and $m$ by $mc^2$. The Bloch evolution, a standard consequence of the Dirac Hamiltonian, is
\[
 \dot D=2mP_5/\hbar,\qquad
 \dot S=-2pP_5/\hbar,\qquad
 \dot P_5=2(pS-mD)/\hbar .
\]
The pure-state sphere gives the exact clock acceleration identity
\begin{equation}\label{eq:accclock}
 D^2+S^2+\left(\frac{\hbar\dot D}{2m}\right)^2=1.
\end{equation}
For a mixed spin state evolving under the same unitary, the right side is the conserved squared Bloch radius $2\tr\varrho^2-1$. The physical $\dot D$ is a rate of change of current velocity, not classical proper acceleration. For a normalized uniform mode $\tau_J=\int_0^T\sqrt{1-D^2}\,\dd t$, $\tau_m=\int_0^T S\,\dd t$. From \eqref{eq:accclock} one obtains, regardless of the sign of $S$,
\begin{equation}\label{eq:accgap}
 \tau_J-\tau_m\geq\frac{\hbar^2}{8m^2}\int_0^T\dot D^2\,\dd t
 \geq\frac{\hbar^2(D(T)-D(0))^2}{8m^2T}.
\end{equation}
Indeed, $\sqrt{1-D^2}-S\geq P_5^2/2$ pointwise, by factoring the difference of squares and using $\sqrt{1-D^2}+S\leq2$ when the denominator is nonzero. The degenerate case follows directly. With $S\geq0$ the rate is $S=\sqrt{1-D^2-(\hbar\dot D/2m)^2}$; this branch is a condition on the state, not an automatic consequence of starting in a positive-energy eigenspace.

The instantaneous positive-energy eigenspace has $D=p/E$, $S=m/E$, $P_5=0$. If $w$ is the population of the instantaneous negative-energy eigenspace, the Bloch vector has projection $1-2w$ on the Hamiltonian axis $(p,0,m)/E$. Elementary orthogonal decomposition gives the sharp instantaneous inequality
\[
 |S-(1-2w)m/E|\leq
    2\sqrt{w(1-w)}\,|p|/E.
\]
This is tight at a prescribed population and Hamiltonian, not an assertion that every driving history saturates it.

\begin{proposition}\label{prop:clockpulse}
Let $\theta(t)$ be smooth with $|\theta|<\pi/2$ and $|q|<1$, where $q=\hbar\dot\theta/(2m)$. Define
\begin{equation}\label{eq:pulse}
 D=\sin\theta,\quad P_5=q\cos\theta,\quad
 S=\cos\theta\sqrt{1-q^2},\qquad
 p(t)=\frac{mD+(\hbar/2)\dot P_5}{S}.
\end{equation}
There is a pure solution with exactly these readouts under the indicated real momentum drive. If $\dot\theta=\ddot\theta=0$ at the two endpoints, its endpoint spinors are in the instantaneous positive-energy subspaces, yet its clock deficit is
\begin{equation}\label{eq:pulsedef}
 \tau_J-\tau_m=\int_0^T\cos\theta
                       (1-\sqrt{1-q^2})\,\dd t.
\end{equation}
It is positive whenever the angle is nonconstant.
\end{proposition}
\begin{proof}
The first and third Bloch equations hold by construction, and differentiating the unit norm shows $\dot S=-2pP_5/\hbar$ because $S>0$. Thus the constructed readouts solve the full initial value problem, including the spinor evolution up to phase. At each endpoint $q=\dot q=0$ and $p=mD/S$, so $(D,S)$ is the normalized positive Hamiltonian direction. Formula~\eqref{eq:pulsedef} is the difference of the two exact integrals.
\end{proof}

For a concrete test, choose $u=t/T$ and
\[
 \theta=-\pi/6+(\pi/3)(10u^3-15u^4+6u^5).
\]
The carrier changes current velocity from $-1/2$ to $1/2$, and the endpoint conditions of Proposition~\ref{prop:clockpulse} hold. With $q_{\max}=\max|q|$ one has $mT/\hbar=5\pi/(16q_{\max})$. Direct quadrature of \eqref{eq:pulsedef}, and integration of the Bloch equations with the specified real control, give the following dimensionless targets:
\[
\begin{array}{c|c|c|c|c}
 q_{\max} & mT/\hbar & m\tau_J/\hbar & m\tau_m/\hbar
            & (\tau_J-\tau_m)/\tau_J\\ \hline
 0.4 & 2.45437 & 2.26703 & 2.18737 & 3.514\%\\
 0.6 & 1.63625 & 1.51136 & 1.38632 & 8.273\%\\
 0.8 & 1.22718 & 1.13352 & 0.95278 & 15.945\%
\end{array}
\]
These numbers are predictions of the ideal control model, not measured data; the displayed precision does not prescribe experimental error bars. In all three cases the nominal control is bounded ($\max|p|/m<0.761$). To measure the mass generator, the drive $p(t)$ designed for the nominal mass must be held fixed while applying the small mass perturbation, rather than recalculated at each perturbed mass.

Dirac simulators based on trapped ions, Bose--Einstein condensates and superconducting circuits are established \cite{GerritsmaEtAl2010,LeBlancEtAl2013,ZhangEtAl2025}. A test would independently monitor $D(t)$, the scalar Ramsey response and the endpoint energy populations for these pulses, with $P_5(t)$ as an optional redundant check. Spatially resolved quantum walks can also realize Dirac propagation, including prescribed curved-spacetime analogues \cite{DiMolfettaEtAl2013}. Loss, momentum spread, finite sampling and mass-control crosstalk require calibration; no actual laboratory implementation of the proposed pulse is claimed. The relation \eqref{eq:accclock} uses standard Pauli dynamics, but the closed endpoint protocol distinguishes response ideality throughout the process from simply returning to the positive branch. Its measurable content is the accumulated gap, not a violation of the classical clock hypothesis.

\paragraph{Covariant boundary bound.}
For a smooth minimally coupled massive Dirac solution, with constant nonzero scalar mass and no pseudoscalar background, the classical axial Ward identity is $\nabla_\mu J_5^\mu=2mp_5/\hbar$ in the above convention, where $J_5^\mu=\bar\psi\gamma^\mu\gamma^5\psi$. It follows from the Dirac equation and anticommutation with chirality; it is not a new field equation. For a positive mixture it holds for the averaged bilinears. In an arbitrary finite piecewise smooth spacetime region $\Omega$ with the unit mask, Theorem~\ref{thm:clockhierarchy} and the divergence theorem imply
\begin{equation}\label{eq:axialclock}
 \mathcal T_J^2\geq\tau_m^2+
 \frac{\hbar^2}{4m^2}
 \left(\int_{\partial\Omega}J_5^\mu\,\dd\Sigma_\mu\right)^2.
\end{equation}
For a compactly supported smooth mask one substitutes $-\int J_5^\mu\partial_\mu f\,\dd V_g$ for the boundary flux. Pointwise the corresponding identity for a pure spinor is $-g(J,J)=s^2+(\hbar^2/4m^2)(\nabla_\mu J_5^\mu)^2$; a mixed state satisfies the inequality. On a flat full spatial domain with unit probability, no net spatial axial flux, and duration $T$, the integrated flux is the change $\Delta Q_5$ of axial charge. Since $\mathcal T_J+\tau_m\leq2T$,
\[
 \mathcal T_J-\tau_m\geq
       \frac{\hbar^2(\Delta Q_5)^2}{8m^2T}.
\]
If the sum on the left of the factored difference of squares vanishes, \eqref{eq:axialclock} forces $\Delta Q_5=0$ and the same bound holds. In the polarized longitudinal model $Q_5=D$, giving the endpoint estimate \eqref{eq:accgap}. This connects a boundary measurement of chirality to a lower bound on clock nonideality without an assumption of slow or symmetric spacetime evolution. It is an inequality for classical-spinor or one-particle responses: a renormalized quantum-field axial current can have anomalous divergence \cite{Adler1969}, and a general quantum-field expectation need not satisfy the one-particle bilinear inequalities. No anomaly or strong-interaction prediction is inferred.

The proposed additional tests are all consequences of the calibrated Dirac dynamics and response prescriptions. They distinguish observable relations and their ideality conditions, not rival predictions of a modified Einstein or Dirac equation. A simulator can test the response theory and its model realization but cannot by itself establish a new fundamental law of real gravitation.

\section{Graphene: one material, both real forms}\label{sec:graphene}

\subsection{An exact dictionary}
At transverse wave number $k_y$, a graphene sheet with gap $\Delta(x)$, gate potential $V(x)$
and Fermi velocity $v(x)$ is described by
\[
 H=\sqrt v\,\sigma_xp_x\sqrt v+v\hbar k_y\sigma_y+\Delta\sigma_z+V .
\]
With $\psi=v^{-1/2}\chi$ and $\dd y=v_0\dd x/v$ this is \eqref{eq:model} in the lapse form of
\eqref{eq:radial}. The correspondence is $\alpha\leftrightarrow\sigma_x$, $\beta\leftrightarrow\sigma_z$
and $\beta_5\leftrightarrow\sigma_y$. In a uniform in-plane field along $x$ with vector potential
$A_x(t)$, the Bloch Hamiltonian at wave vector $\mathbf k$ is
\[
 H_{\mathbf k}(t)=v\sigma_x\bigl(\hbar k_x+eA_x(t)\bigr)+v\hbar k_y\sigma_y+\Delta\sigma_z ,
\]
which is \eqref{eq:temporal} with $p=v(\hbar k_x+eA_x)$, $m_P=v\hbar k_y$ and $m_S=\Delta$. In both
forms the transverse wave number is a mass, and the motion--staticity sphere of the channel
$k_y$ is the Bloch sphere of the sublattice pseudospin. A spatially uniform gate potential
$V(t)$ only multiplies the state by a phase and creates nothing; the compact form requires an
in-plane field.
\begin{center}\small
\begin{tabular}{@{}ll@{}}
\toprule
reduced carrier & graphene\\ \midrule
scalar mass & gap $\Delta$\\
pseudoscalar mass & $v\hbar k_y$\\
Killing-energy clock & gate derivative of the transmitted phase, $\re\tau_{\rm gate}=-\partial\arg t/\partial V_{\rm gate}$\\
pseudoscalar clock & $\re$: lateral shift $\Delta y/v$; $\im$: shift of the transmitted angular spectrum\\
lapse $N$ & $v(x)/v_0$, for the $k_y$ channel (and for $\Delta$ if $\Delta\propto v$)\\
homogeneous problem & in-plane field pulse, at fixed $\mathbf k$\\
pair probability & residual conduction-band population at $\mathbf k$\\
\bottomrule
\end{tabular}
\end{center}
Every ingredient is known. The transverse wave number acts as a mass in Klein tunnelling,
smooth junctions and heterojunction interference
\cite{KatsnelsonNovoselovGeim2006,CheianovFalko2006,ShytovRudnerLevitov2008,YoungKim2009}, and in the
Schwinger analogy for graphene \cite{AllorCohenMcGady2008}. A position-dependent Fermi
velocity has been read as an effective metric
\cite{deJuanSturlaVozmediano2012,BoadaEtAl2011}. Goos--H\"anchen shifts of graphene
electrons have been computed for reflection at a p--n interface \cite{BeenakkerEtAl2009} and
for transmission through barriers \cite{ChenTaoBan2011}, and are reviewed in
\cite{ChenLuBanLi2013}. A Larmor clock in graphene was studied in
\cite{SepkhanovMedvedyevaBeenakker2009}. Light-field-driven currents from coherent
Landau--Zener--St\"uckelberg dynamics in graphene have been observed \cite{HiguchiEtAl2017}, and
a Klein--Schwinger regime has been reached at the drain of high-bias graphene transistors
\cite{SchmittEtAl2023}. The results below combine these ingredients with
Sections~\ref{sec:sphere}--\ref{sec:compact} and \ref{sec:circ}. With $v=10^6$ m/s, one nanometre
corresponds to one femtosecond and $\hbar v=0.658$ eV\,nm.

\subsection{The hyperbolic form: gated junctions}

\begin{proposition}\label{prop:graphene}
For a gated region with optical length $L_{\rm opt}=\int v_0\dd x/v$,
\begin{equation}\label{eq:ineq}
 (v_0\re\tau_{\rm gate})^2-(v_0\re\tau_{k_y})^2\ \ge\ T\,L_{\rm opt}^2+(v_0\re\tau_\Delta)^2\ \ge\ T\,L_{\rm opt}^2 ,
\end{equation}
where $\tau_{k_y}$ is the pseudoscalar clock of the gated window.
\end{proposition}
This is Corollary~\ref{cor:bound} applied to the graphene form of \eqref{eq:radial}. The
measured lateral shift $\Delta y=-\partial\arg t/\partial k_y$ also varies $k_y$ in the
leads. It differs from $v_0\re\tau_{k_y}$ by a boundary term whose relative size is of
order $\hbar vk_y/|E-V_{\rm lead}|$. For leads doped to $-1$ eV the difference is
$0.1$--$0.5$ nm (Table~\ref{tab:graphene}); for undoped leads at $75^\circ$ it is $18$ nm. With
doped leads \eqref{eq:ineq} is a relation between three measurable quantities: the gate
response of the transmitted phase, the lateral shift and the transmission.

\begin{table}[t]
\centering\small
\setlength{\tabcolsep}{4pt}
\begin{tabular}{@{}lcccccc@{}}
\toprule
$k_y$ (nm$^{-1}$) & regime & $T$ & $\re\tau_{\rm gate}$ (fs) & $\Delta y$ (nm) & $(v\re\tau_{\rm gate})^2-\Delta y^2$ (nm$^2$) & $TL^2$ (nm$^2$)\\ \midrule
0.0211 & propagating & 0.957 & 110.4 & $-41.2$ & 10494 & 9571\\
0.0608 & threshold & $2.42\times10^{-2}$ & 64.8 & $-62.2$ & 335 & 242\\
0.0859 & evanescent & $9.9\times10^{-6}$ & 15.9 & $-10.8$ & 135 & 0.1\\
0.0996 & evanescent & $3.3\times10^{-7}$ & 12.2 & $-7.0$ & 100 & 0.0\\
\bottomrule
\end{tabular}
\caption{A graphene barrier: $E=80$ meV, gated region $V_0=120$ meV over $L=100$ nm, leads doped
to $-1$ eV, uniform $v$. The lateral shift is negative because the gated region is p-type
(negative refraction). The inequality is nearly saturated for nearly transparent incidence
and far from saturation for opaque incidence.}
\label{tab:graphene}
\end{table}

\begin{corollary}\label{cor:pn}
For a p--n junction whose potential is odd about its midpoint, with equal n and p doping and
any smooth profile, the transmission amplitude referred to the mirror faces is real and
positive for every $k_y$. The transmitted lateral shift and the transmitted phase vanish
for every angle of incidence. This includes the contribution of the strip
$|\varepsilon|<\hbar vk_y$ around the midpoint, through which every obliquely incident electron
must tunnel. The pseudoscalar clock is purely imaginary,
$\tau_{k_y}=\tfrac i2\partial_{k_y}\ln T$. For a linear junction this equals
$-i\pi k_y/F$, with $F$ the potential gradient in units of $\hbar v$.
\end{corollary}
This is Theorem~\ref{thm:real}. Numerically, for linear and $\tanh$ profiles with massive
mirror leads, $|\arg t|<10^{-12}$. The transmitted lateral shift is below $10^{-7}$ nm, and
for the linear profile $T$ agrees with $e^{-\pi k_y^2/F}$ \cite{CheianovFalko2006} to
$2\times10^{-4}$. An asymmetric junction does shift the beam (by $13.9$ nm at $k_y=0.02$
nm$^{-1}$ for 263 against 132 meV doping), mainly through the classical displacement in the
unequal allowed regions. A symmetric junction is the electronic Veselago lens
\cite{CheianovFalkoAltshuler2007}. Its caustics and semiclassics are analysed in
\cite{ReijndersKatsnelson2017}, and negative refraction has been observed
\cite{LeeParkLee2015,ChenEtAl2016}. The corollary states that the transmitted phase of a
symmetric junction is exactly flat in $k_y$, so the imaging is free of phase aberration and
limited only by the amplitude filter $T(k_y)$. We have not found this statement in the
literature. It should be compared with the caustic analysis of \cite{ReijndersKatsnelson2017},
whose full text we have not checked for it.

Read through Corollary~\ref{cor:uniform}, the collimation $T=e^{-\pi\hbar vk_y^2/F}$
corresponds to a reweighting of the transmitted angular spectrum by a Boltzmann factor. The
mass is $\hbar vk_y$ and the temperature is $k_{\rm B}T_{\rm U}=\hbar vF/2\pi k_y$, which is
$5.2$ meV for $F=0.66$ meV/nm and $k_y=0.02$ nm$^{-1}$. This is the thermal reading of the
Schwinger exponent \cite{BroutEtAl1995,ParentaniMassar1997,Volovik2022} transferred to
graphene. The content added here is only that the collimation width and the vanishing
lateral shift are the imaginary and real parts of one clock reading.

\paragraph{A lapse of order one.} A graded Fermi velocity gives a lapse of order one for
the $k_y$ channel. Theorem~\ref{thm:massclock} and Corollary~\ref{cor:bound} then become
statements about gate and lateral-shift responses in a velocity gradient under a barrier.
Bending of the beam in the gradient is free fall in the sense of
Section~\ref{sec:mass}. In a model with $v$ falling by 30\% across a 100 nm barrier, the
transition-average clocks agree with finite differences to $10^{-5}$. In atomic systems the
joint tunnelling--redshift regime is out of reach by many orders of magnitude ($g/c^2\approx10^{-16}$ m$^{-1}$).

\subsection{The compact form: field pulses}\label{sec:grpulse}
For a field $\mathcal E$ the Schwinger exponent of the channel $k_y$ is
$\pi m^2/(\hbar ve\mathcal E)$ with $m=\hbar vk_y$. It equals one at
$m_*=\sqrt{\hbar ve\mathcal E/\pi}$, which is $0.145$ eV ($k_y=0.22$ nm$^{-1}$) at
$\mathcal E=0.1$ V/nm and $0.72$ eV at $2.5$ V/nm. The Unruh temperature of that channel,
$k_{\rm B}T_{\rm U}=\hbar ve\mathcal E/2\pi m_*$, is $72$ meV ($840$ K) and $0.36$ eV ($4200$ K). The
Keldysh parameter of a Sauter pulse, $\gamma=m/(e\mathcal E v\tau_0)$, equals one at
$\tau_0=1.45$ fs for $m_*$ at $0.1$ V/nm. Sub-cycle and few-femtosecond pulses therefore probe
the curved regime of Section~\ref{sec:circ} directly. We give two tests.

\paragraph{A linear law.} Define the mass temperature of the channel $k_y$ by
$T_m=-(\partial\ln P/\partial m)^{-1}$ with $m=\hbar vk_y$. By \eqref{eq:circ} and \eqref{eq:Keff},
for a single passage,
\begin{equation}\label{eq:linear}
 (2\pi T_m)^2=\frac{(\hbar ve\mathcal E)^2}{m^2}+(\hbar v)^2K .
\end{equation}
Plotted against $1/k_y^2$ this is a straight line. The slope measures the field and the
intercept the curvature of the Euclidean surface: $(\hbar/\tau_0)^2$ for a Sauter pulse, zero for
a uniform field, $(\hbar\omega_0)^2/2$ for an oscillating field, and negative for a junction.
For an $800$ nm field ($\hbar\omega_0=1.55$ eV) of $2$ V/nm and $m=0.6$ eV, the Unruh term is
$0.35$ eV and the curvature term $\hbar\omega_0/2\sqrt2\pi\approx0.17$ eV, so $T_m$ exceeds the
Unruh value by about $12\%$. The test needs the residual conduction-band population resolved in
$k_y$ after a single passage, for example by time- and angle-resolved photoemission. We do not
know of such a measurement at the required field strengths.

\paragraph{Proper-time fringes.} A radiative pulse has zero area, $\int\mathcal E\,\dd t=0$, so
$p(t)$ returns to its initial value and crosses zero twice for a band of $k_x$. The excitation is
then a two-passage interferometer, which is the regime of \cite{HiguchiEtAl2017}. By
\eqref{eq:fringe} the fringe period in the transverse wave number is
\[
 \delta k_y=\frac{\pi}{v\,\Delta\tau},
\]
with $\Delta\tau$ the proper time of the channel between the two passages. For
$\Delta\tau=2$, $10$ and $50$ fs it is $1.57$, $0.31$ and $0.063$ nm$^{-1}$. The fringes in $k_y$
are fringes in the mass, and their period measures a proper-time difference.

\paragraph{Feasibility.} The coherent strong-field regime has been reached with optical fields of
order volts per nanometre, on time scales short compared with electron--electron scattering
\cite{HiguchiEtAl2017}. Radiative pulses realize the fringe test directly. The linear law needs a
single passage, that is a quasi-unipolar field, for example an on-chip transmission-line pulse
or a strongly asymmetric terahertz transient; with several passages the interference of the
fringe test is superposed on it and must be resolved or averaged.

\section{Discussion}\label{sec:discussion}

\paragraph{One structure.} The conditional mass response \eqref{eq:tau} is the reading of one
complex sphere, $\mathbf D_\w^2+S_\w^2+P_\w^2=1$. Its density is a weak staticity times a density, and in
a static spacetime the lapse times a weak staticity times the energy response. A static
background puts the readouts on the hyperbolic real form, where the imaginary part measures
reflection. A homogeneous background puts them on the compact real form, where it measures pair
creation. The two forms are exchanged by the motion--rest reciprocity and meet at the light
pole, which a horizon realizes in spacetime, and which a uniform field realizes as a field that
is both static and homogeneous. The Gauss--Bonnet theorem closes the structure. In Lorentzian
signature it identifies the gravitational redshift with the failure of observer reciprocity. In
Euclidean signature it fixes thermal periods; the mass response of pair creation is the
circumference of a Euclidean orbit, a circle on the plane for a uniform field, on a sphere for a
pulse or for de Sitter space, and on a hyperbolic plane for a junction or for anti-de Sitter
space (Table~\ref{tab:map}). For the four-component carrier the same quadric carries spin: bands are oriented planes, pair creation and transmission are the principal angles between two of them in $\R^6$ and in $\R^{2,4}$, and the adiabatic limit is the Levi-Civita transport of $S^4$ and $H^4$ (Table in Section~\ref{sec:causal}). Without symmetry the structure contracts to its pointwise and boundary forms and to a local response geometry, and the clock it describes is ideal only under the conditions of Section~\ref{sec:limits}.

\paragraph{What is known.} The following are known and are used with citations: the Dirac
equation in static metrics and its partial-wave form
\cite{Obukhov2001,BrillWheeler1957,Chandrasekhar1983}; the Pauli--Fierz identities
\cite{Pauli1936,Fierz1937}; the Lorentz structure of transfer matrices \cite{SanchezSotoEtAl2012};
complex and weak-value tunnelling times \cite{SokolovskiBaskin1987,Steinberg1995}; mass as the
conjugate of proper time \cite{Greenberger1970a,KudakaMatsumoto1999}; internal-state clocks
\cite{ZychEtAl2011,SmithAhmadi2020}; the Ramsey-clock tunnelling time with mass defect in flat
space \cite{SchachGiese2024}; the Sauter--Schwinger exponent and its Unruh reading
\cite{Sauter1931,Schwinger1951,BroutEtAl1995,ParentaniMassar1997,Volovik2022}; worldline
instantons, including the shrinking of the loops by temporal and their expansion by spatial
inhomogeneity \cite{AffleckAlvarezManton1982,DunneSchubert2005}; the exact pair numbers of Sauter
pulses and junctions and their exponents
\cite{NarozhnyNikishov1970,DunneHall1998,Sauter1932,KimPage2007}; the Keldysh parameter and the
Br\'ezin--Itzykson--Popov exponent \cite{Keldysh1965,BrezinItzykson1970,Popov1972};
Landau--Zener--St\"uckelberg interference \cite{ShevchenkoAshhabNori2010}; Kaluza--Klein reduction,
the optical and Jacobi metrics \cite{Gordon1923,Gibbons2016}; Goos--H\"anchen shifts as complex
times \cite{BalcouDutriaux1997,DennisGotte2012}; graphene Klein tunnelling, junction transmission
and electronic beam shifts
\cite{KatsnelsonNovoselovGeim2006,CheianovFalko2006,BeenakkerEtAl2009,ChenLuBanLi2013}, and its
strong-field experiments \cite{HiguchiEtAl2017,SchmittEtAl2023}; fermion Bogoliubov
transformations and particle creation by expansion and anisotropy
\cite{Parker1969,BirrellDavies1982,ZeldovichStarobinsky1972}; the absence of particle creation by
plane waves \cite{Gibbons1975,Deser1975}; the non-Abelian Berry holonomy of the Dirac doublet and
the Wigner angle as an area \cite{JohnssonAitchison1997,DemlerZhang1999,Bliokh2005,Aravind1997}; the thermality of the
Milne and Rindler wedges and the imaginary time shift across a horizon
\cite{Sommerfield1974,DamourRuffini1976,ParikhWilczek2000,AkhmedovaEtAl2008}; greybody factors
\cite{Page1976,Unruh1976b,DoranEtAl2005}; the Lorentzian Gauss--Bonnet theorem, including null
edges \cite{Helzer1974,BirmanNomizu1984,Law1992,Sorkin2019}; redshift as a transported boost
\cite{Synge1960,BunnHogg2009}; the Euclidean and topological routes to the Hawking temperature
\cite{GibbonsHawking1977,RobsonVillariBiancalana2019}; the temperatures of accelerated observers
in (anti-)de Sitter space \cite{NarnhoferPeterThirring1996,DeserLevin1997}; the exact fermion pair
probability in two-dimensional de Sitter space with an electric field and its
effective-temperature form \cite{Villalba1995,HaouatChekireb2013,StahlStrobelXue2016,CaiKim2014};
the relation between pair creation in dS$_2$ and AdS$_2$ and the Breitenlohner--Freedman bound
\cite{PiolineTroost2005,KimPage2008,KimHwangWang2022,ChenEtAl2025}; and effective temperatures of the Sauter pulse \cite{YaoEtAl2025}. The one-dimensional complex sphere and the static light bound of
Corollary~\ref{cor:light}(i) are elementary consequences of Lemma~\ref{lem:klein} and of the reversed
triangle inequality; they are proved here and not counted among the new results. Also known, and cited where used, are the ingredients of the later sections: transmission eigenvalues and weak values \cite{Beenakker1997,AharonovAlbertVaidman1988,Jozsa2007}; the isomorphism of $\mathrm{SU}(4)/\mathbb Z_2$ with $\mathrm{SO}(6)$ and the Klein correspondence \cite{ScharnhorstVanHolten2010,WardWells1990}; spin-resolved pair production in rotating fields \cite{Kohlfuerst2019,WoellertBaukeKeitel2015,AleksandrovKudlis2024} and the entanglement of created pairs \cite{Dai2019,MajczakEtAl2025}; the Thomas--BMT equation, its semiclassical derivation and its velocity-space geometry \cite{BargmannMichelTelegdi1959,Spohn2000,BolteKeppeler1999,RhodesSemon2004}; the absence of an anomalous gravitomagnetic moment \cite{KobzarevOkun1963,ObukhovSilenkoTeryaev2009}; gyroscope precession on circular orbits \cite{RindlerPerlick1990,IyerVishveshwara1993}; Clifford and spectral reconstructions of geometry \cite{LawsonMichelsohn1989,Franco2012}; small causal diamonds and gravitational compasses \cite{GibbonsSolodukhin2007,Szekeres1965,PuetzfeldObukhovLaemmerzahl2018}; light-front pair creation \cite{TomarasEtAl2000,HebenstreitEtAl2011,Ilderton2014}; and $\beta$ as the rate of proper time \cite{KudakaMatsumoto2004,KudakaMatsumoto2006}.

\paragraph{What is new.} The following have, to our knowledge, not appeared before. The claims
rest on targeted searches and not on an exhaustive review, and we grade them.

\emph{Exact statements with proofs.} For the single channel: Theorem~\ref{thm:massclock}; the
two real forms in Theorem~\ref{thm:forms} with Proposition~\ref{prop:compact} and
Corollary~\ref{cor:light}(ii), the qubit identity \eqref{eq:qubit} itself being elementary;
Theorem~\ref{thm:line} with its complex null reading and Corollary~\ref{cor:bound};
Proposition~\ref{prop:force}; the carried-clock phase \eqref{eq:thetap}; Theorem~\ref{thm:real} as
a general statement, with the exact vanishing of the transmitted lateral shift and phase for
symmetric junctions, which is a symmetry statement; the inequality \eqref{eq:ineq}. For spin:
Propositions~\ref{prop:clifford} and~\ref{prop:fluxclifford}, that is, the splitting of the Gram
invariant into leakage and in-doublet parts in both normalizations, with the twisted identity
\eqref{eq:twistedfierz}; Theorems~\ref{thm:planes} and~\ref{thm:hypplanes} with their covariant
spin operators, Corollary~\ref{cor:planarpairs} and Proposition~\ref{prop:manybody};
Theorem~\ref{thm:planar} with Corollary~\ref{cor:magnetostatic}; and
Proposition~\ref{prop:anomalous}. For the closure: Theorem~\ref{thm:defect} as a relation
between Doppler factors, Lemma~\ref{lem:transverse}, Proposition~\ref{prop:geodesic} and the
split \eqref{eq:split}; the local formula \eqref{eq:Tloc}; the exact form of
Proposition~\ref{prop:sautermass}. Without symmetry: Proposition~\ref{prop:gram} and
Theorem~\ref{thm:boundary} as a common signed normalization; Theorems~\ref{thm:metric}
and~\ref{thm:connection} as response protocols; Theorem~\ref{thm:edge}, and the direction
counts of Theorems~\ref{thm:tidal} and~\ref{thm:minobservers}; Theorem~\ref{thm:paired} and
Proposition~\ref{prop:phaseblind}; Theorem~\ref{thm:crossing} for the regularized crossing,
Proposition~\ref{prop:nullmatch} and Corollary~\ref{cor:massnonmono}. For the clock:
Theorem~\ref{thm:clockhierarchy}, Proposition~\ref{prop:mixgap},
Theorem~\ref{thm:linearitynogo}, the two-mode relations
\eqref{eq:negativeclock}--\eqref{eq:purity}, Proposition~\ref{prop:clockpulse} and the bounds
\eqref{eq:accgap} and \eqref{eq:axialclock}.

\emph{First-order, semiclassical or conditional statements.} Proposition~\ref{prop:stokes};
Corollary~\ref{cor:spinsplit};
Proposition~\ref{prop:moments} and Corollary~\ref{cor:weyl}, the latter conditional on a Weyl
law; the effective curvature \eqref{eq:Keff}; the small-strain formulas \eqref{eq:shearangle} and
\eqref{eq:confangle}; the reading \eqref{eq:fringe} of mass fringes as proper time and the
graphene law \eqref{eq:linear}.

\emph{Numerical findings.} Nearly complete spin polarization of fermions created by a rotating
homogeneous shear; the non-universal ratio between sharp and adiabatic anomalous rotations; the
and the $L^{-2}$ approach to Thomas--BMT transport in non-planar scattering.

\emph{Readings of known results.} Lemma~\ref{lem:klein} is a Fierz identity read on the Klein
quadric. At a horizon the term $-i\pi/\kappa$ of the energy response is the continuation of
Damour and Ruffini; what is added is that the mass response stays real. The spin holonomy and
Proposition~\ref{prop:h4} use known instanton connections. Proposition~\ref{prop:affine} and
Corollary~\ref{cor:gtwo} rearrange the Thomas--BMT equation; the gravitational value $g=2$,
Proposition~\ref{prop:geodetic}, Corollary~\ref{cor:kepler} for Schwarzschild and Kerr, and the Kerr check restate known precession results; the form \eqref{eq:kepler} for $f\neq h$ is a regrouping. The
worldline-instanton lengths, the temperatures of accelerated observers in (anti-)de Sitter
space, the thermal reading of the Schwinger formula there and the reciprocal relation between
dS$_2$ and AdS$_2$ are known; what Section~\ref{sec:circ} adds is the reading of the flat Sauter
pulse and junction as circles on a sphere of radius $\tau_0$ and a hyperbolic plane of radius
$L$, the sign rule, the mass-integral reading of the Cai--Kim temperature in
\eqref{eq:massthermal}, and the location of the imaginary half period on the mass clock for
instantons and on the energy clock for horizons. The decomposition \eqref{eq:grey}, the
plane-wave remark, \eqref{eq:massiveGB} and the space--time inversion between \eqref{eq:Psauter}
and \eqref{eq:Tsauter} are likewise readings. Propositions~\ref{prop:euclid} and
\ref{prop:defect} are technical lemmas, and Proposition~\ref{prop:medium} is a synthesis.

For the parts beyond the single-channel theory the closest established results and the specific additions are as follows.

\begin{center}
\small
\begin{tabular}{@{}>{\raggedright\arraybackslash}p{.23\linewidth}>{\raggedright\arraybackslash}p{.36\linewidth}>{\raggedright\arraybackslash}p{.32\linewidth}@{}}
\toprule
Item & Closest established method or result & Specific contribution or restriction\\
\midrule
Channel Gram readouts & Transmission eigenvalues; idempotent algebra; weak values \cite{Beenakker1997,AharonovAlbertVaidman1988,Jozsa2007} & Common signed normalization, not a new conservation law.\\
Mass response tomography & Clifford geometry, $3+1$ Dirac Hamiltonian \cite{ObukhovSilenkoTeryaev2013,Franco2012} & Labelled response inversion of a prescribed metric.\\
Connection identification & Clifford connections and inverse Dirac scattering \cite{LawsonMichelsohn1989,Ito1998} & Local coherent-response uniqueness up to gauge; no global spin$^c$ selection.\\
Mixed moments and diamond edge & Weyl calculus, Jacobi focusing, causal-diamond geometry and gravitational compasses \cite{DimassiSjostrand1999,PuetzfeldObukhovLaemmerzahl2018,Visser1993,GibbonsSolodukhin2007} & Explicit response moments, edge covariance and sharp full-tidal-direction count.\\
Worldline length & Sauter instantons \cite{DunneSchubert2005,DunneWangGiesSchubert2006} & Stationary-action length, not an exact pair-number law.\\
Paired complex clock & Complex traversal times, weak values and parametric generators \cite{SokolovskiBaskin1987,Steinberg1995,AmbichlEtAl2017,Jozsa2007} & Reciprocal readouts and phase-sensitive comparison.\\
Null crossing & Lightfront pair production, zero modes, partner potentials \cite{TomarasEtAl2000,HebenstreitEtAl2011,Ilderton2014,CooperKhareSukhatme1995} & Transverse operator, physical matching for transversely static data, mass-nonmonotonic example.\\
\bottomrule
\end{tabular}
\end{center}

\begin{center}
\small
\begin{tabular}{@{}>{\raggedright\arraybackslash}p{.23\linewidth}>{\raggedright\arraybackslash}p{.36\linewidth}>{\raggedright\arraybackslash}p{.32\linewidth}@{}}
\toprule
Item & Closest established method or result & Specific contribution or restriction\\
\midrule
Ideal mass-clock hierarchy & Fierz identities, $\beta$ as proper-time rate, quantum clock comparisons \cite{Takabayasi1957,KudakaMatsumoto2004,KudakaMatsumoto2006,PaigePlatoKim2020} & Response hierarchy, exact gap decomposition and compact--hyperbolic pairwise defect; the scalar readout itself is not new.\\
Linearity obstruction & Affine expectations and nonlinear state-function estimation \cite{Brun2004} & Positive-energy counterexample and sharp minimax error for the specified current duration.\\
Two-mode signatures & Free spinor interference and qubit purity & Negative mass-response threshold, finite-bin test and spatially constant purity defect in a calibrated subspace.\\
Driven clock & Bloch dynamics, inverse control and zitterbewegung \cite{GueryOdelinEtAl2019,GerritsmaEtAl2010,ZhangEtAl2025} & Explicit endpoint-return control and quantitative accumulated clock deficit; not new Pauli dynamics.\\
Axial bound & Classical axial Ward identity; quantum anomaly \cite{Adler1969} & Boundary-flux lower bound for the one-particle clock gap.\\
\bottomrule
\end{tabular}
\end{center}

\begin{center}
\small
\begin{tabular}{@{}>{\raggedright\arraybackslash}p{.23\linewidth}>{\raggedright\arraybackslash}p{.36\linewidth}>{\raggedright\arraybackslash}p{.32\linewidth}@{}}
\toprule
Item & Closest established method or result & Specific contribution or restriction\\
\midrule
Clifford readouts & Fierz identities, quaternionic structure, Yang-monopole holonomy, weak values \cite{AvronEtAl1989,DemlerZhang1999,SugawaEtAl2018,AharonovAlbertVaidman1988} & Pl\"ucker reading; leakage versus in-doublet splitting of $\kappa-1$ in the density and the flux normalization.\\
Spin-resolved pair density & $\mathrm{SU}(4)\to\mathrm{SO}(6)$, Klein correspondence, spin-resolved pair production \cite{ScharnhorstVanHolten2010,Kohlfuerst2019,WoellertBaukeKeitel2015} & Closed covariant density and principal-angle spectrum for every homogeneous Clifford drive.\\
First-order polarization & Helicity transfer in rotating fields \cite{Kohlfuerst2019,WoellertBaukeKeitel2015} & Degree of circular polarization of the pair-frequency component.\\
Homogeneous anisotropic geometry & Fermion creation in Bianchi I, anisotropic spin precession, plane waves \cite{Bhoonah2019,KamenshchikTeryaev2016,Gibbons1975} & Exact unpolarized criterion; polarized creation by rotating shear in prescribed backgrounds.\\
Spin transport & Thomas--BMT, Thomas--Wigner geometry, semiclassical Dirac limit \cite{BargmannMichelTelegdi1959,RhodesSemon2004,Spohn2000,BolteKeppeler1999} & Geometric restatement and curvature criterion for $g=2$; no new dynamics.\\
Gravitational spin & Absence of anomalous gravitomagnetic moment \cite{KobzarevOkun1963,ObukhovSilenkoTeryaev2009} & Restatement only.\\
Geodetic and Kerr precession & Circular-orbit gyroscope precession; Kepler-rate precession relative to the radius \cite{RindlerPerlick1990,IyerVishveshwara1993,BiniCariniJantzen1997,BiniGeralicoJantzen2016,ChakrabortyEtAl2016,KocherlakotaEtAl2017} & Motion--staticity factorization and the rate $\sqrt{h/f}\,\Omega$; the Schwarzschild and Kerr values are known.\\
Planar spin factor & Spin flip and precession at steps and barriers; partner potentials \cite{DoranEtAl1996,BanChen2023,ZawadzkiPfeffer2020,CooperKhareSukhatme1995} & Profile independence for electric, magnetic and proportional crossed fields; closed reflection angle.\\
Anomalous-moment mirror & $g=2$ holonomy in plane-wave pulses; shell interactions \cite{AkintsovEtAl2026,BehrndtEtAl2022} & Exact first-order kernel and exact sharp-step angle.\\
Spin channels of stratified scattering & Transfer-matrix radial coordinates; non-compact decompositions for spin transport \cite{Beenakker1997,Fadeev2026} & Planes in $\R^{2,4}$, half-sum and half-difference law, spin operator.\\
Pair state and entanglement & Concurrence and magic basis; spin correlations of created pairs \cite{HillWootters1997,Wootters1998,Dai2019,MajczakEtAl2025} & Counting statistics and concurrence through the two principal angles.\\
Adiabatic spin connection & Instantons on $S^4$ and on the hyperboloid \cite{JohnssonAitchison1997,BellucciMardoyanNersessian2006} & Identification with scattering transport; no new connection.\\
\bottomrule
\end{tabular}
\end{center}

\paragraph{Predictions.} The statements that can be confronted with experiment or simulation
are collected here. \emph{Scattering in one channel:} the light bounds of
Corollary~\ref{cor:bound} and \eqref{eq:ineq}; the purely imaginary mass clock and the exactly
vanishing transmitted lateral shift and phase of symmetric junctions (Theorem~\ref{thm:real},
Corollary~\ref{cor:pn}). \emph{Pair creation in one channel:} the mass response as a
circumference, $-\partial_m\ln P\simeq2\pi/\sqrt{a^2+K}$ (Table~\ref{tab:circ}), the mass
temperatures \eqref{eq:TdS}, the linear law \eqref{eq:linear} and the proper-time fringes
\eqref{eq:fringe}. \emph{Frequency comparison:} the reciprocity defect of a two-way light
exchange, independent of the reflector (Theorem~\ref{thm:defect}). \emph{Spin in pair creation:}
exactly unpolarized pairs for drives confined to a plane of the sphere, including linear
electric fields and isotropic expansion (Corollary~\ref{cor:planarpairs}); polarization equal to
the degree of circular polarization of the drive (Proposition~\ref{prop:stokes}); nearly
complete polarization along the axis of a rotating homogeneous shear; counting statistics and a
pair concurrence fixed by two angles, maximal for planar drives
(Proposition~\ref{prop:manybody}). \emph{Spin in scattering:} channel transmissions
$\operatorname{sech}^2\frac{\eta_1\pm\eta_2}2$ and spin filtering by non-coplanar magnetic textures
(Theorem~\ref{thm:hypplanes}); a reflection spin rotation $\tan(\Theta/2)=pk/(k^2+m^2+mE)$ that does
not depend on the profile for electric, magnetic and proportional crossed fields
(Theorem~\ref{thm:planar}, Corollary~\ref{cor:magnetostatic}); a profile dependence at first
order in the anomalous moment with the kernel \eqref{eq:anomkernel}, of relative order $v^2$.
\emph{Spin and clocks:} the spin splitting \eqref{eq:spinsplit} of the mass clock; the precession
$2\pi(1-\sqrt h\,S)$ per orbit in static spherical metrics with $f\neq h$, and the precession rate
$\sqrt{h/f}\,\Omega$ relative to the radius vector (Proposition~\ref{prop:geodetic}, Corollary~\ref{cor:kepler}). \emph{Limits of the clock:} a negative local mass response
above the coherence threshold $C>m/E$ and the purity identity
\eqref{eq:negativeclock}--\eqref{eq:purity}; the accumulated deficits tabulated after
Proposition~\ref{prop:clockpulse}; the bounds \eqref{eq:accgap} and \eqref{eq:axialclock}.
\emph{Curvature:} the $\delta^6$ edge law of the diamond clock with the van Vleck determinant
(Corollary~\ref{cor:weyl}). The graphene and simulator versions are at order one; the versions
for massive particles in laboratory gravitational or electric fields are far below present
sensitivity, as stated where they are derived.

\paragraph{Limitations and open problems.} The single-channel sphere is an identity for pure
preparation and postselection in one channel; for several channels it is replaced by the
Gram normalization of Section~\ref{sec:gram} and the plane laws of Section~\ref{sec:planes}, and
for mixed states by the inequalities of Section~\ref{sec:limits}. The global readout geometry is
established for backgrounds that depend on one coordinate, of any causal type, and for the
near-horizon geometry. For a background that depends on several coordinates we have the local
relation \eqref{eq:complexms}, the reciprocity defect, the boundary theorem and the response
geometry of Section~\ref{sec:nosym}, but no closed law for transmission or pair creation, and we
do not expect one. In four dimensions the extra term of the reciprocity defect for non-planar
exchanges is not known in closed form. The physical matching of a null crossing is proved only
for transversely static data (Proposition~\ref{prop:nullmatch}). Planar rigidity is proved for
electric, magnetic and proportional crossed fields and fails for independent planar profiles; a
line-by-line comparison of Theorem~\ref{thm:planar} with the barrier spin-precession results of
\cite{DoranEtAl1996} is outstanding. The anomalous-moment theory is exact for a sharp step and
first order otherwise. The diamond spectral law is conditional on a positive-branch reduction
and an iterated semiclassical limit, and the stability of the response inversions under noise
is not addressed. The effective curvature \eqref{eq:Keff} is a first-order statement, checked for
profiles that depend on $t$ or on $x$ alone. In the no-pair channel the mass clock differs from
the classical proper time by an order-one Stokes term. Stationary, non-static spacetimes would
turn the medium of Section~\ref{sec:optics} into a moving medium. All backgrounds are
prescribed; the equivalence principle is used through universal minimal coupling and is not
derived. The massive-clock predictions of Section~\ref{sec:carried} are far below present
sensitivity. The graphene predictions are at order one, but the static ones require
phase-sensitive, angle-resolved transport and the time-dependent ones a momentum-resolved
population after a single passage; scattering and disorder are neglected. The gravitational
examples of polarized pair creation concern prescribed homogeneous geometries and are not
vacuum solutions. None of the proposed experiments distinguishes the present results from
standard Dirac dynamics with the same interventions: they are consequences of it. Further open
problems are non-planar reciprocity loops, clock spectra across conjugate points, reconstruction
from unlabelled spectra, and realizations of rotating homogeneous drives in Dirac simulators.

\paragraph{Interpretation.} The factorization $\dd\tau_\w=NS_\w\,\dd t_\w$ separates time
dilation into a reciprocal part, the staticity $S$, which depends on the observer's state of
motion, and an anti-reciprocal part, the lapse. Theorem~\ref{thm:defect} shows that the
anti-reciprocal part of a frequency comparison is fixed by the observer's acceleration and the
enclosed curvature, with no reference to a symmetry. Whether a cosmological redshift is called
Doppler or gravitational is in part a convention \cite{BunnHogg2009,Synge1960}. The defect gives
one operational criterion: the part of a two-way comparison that no choice of reflector can
remove. The temperatures follow the same pattern from the other side. A thermal period is the
circumference of a Euclidean orbit; the observer's acceleration is its geodesic curvature, and
the curvature enclosed by the orbit, whether it comes from gravity or from the time or space
dependence of a field, shifts the period by the Gauss--Bonnet theorem. Whether that curvature is
positive or negative is decided by the motion--staticity relation, by whether energy or momentum
is the derived quantity.

\appendix
\section{Numerical verification}\label{app:num}

All checks use exact transfer matrices on fine piecewise-constant slices, flux-normalized
lead spinors and Simpson integration of the transition averages. Derivatives of $\ln t$ are
central differences. The following accuracies were obtained.
\begin{itemize}
\item Flat random six-layer profile with all three couplings: clock integrals against finite
differences, $10^{-6}$ relative; complex sphere, norms \eqref{eq:norms} and orthogonality,
$10^{-12}$.
\item Lapse rising from 0.7 to 1.2 with a barrier: Killing and mass clocks against finite
differences, $10^{-7}$; classical limit of $\tau_\w/t_\w$, $10^{-4}$; force law
\eqref{eq:force}, $2\times10^{-7}$; conversion \eqref{eq:convert} integrated, $10^{-14}$.
\item Schwarzschild partial waves (Table~\ref{tab:schw}): finite differences, $<10^{-5}$;
pointwise norms with unequal massive leads, $3\times10^{-13}$.
\item Three-dimensional transition sphere on random pairs of four-spinors, $10^{-12}$.
\item Uniform force with smoothly switched mass and massless leads: $T$ against
$e^{-\pi m^2/F}$, $2\times10^{-6}$; $\im\tau$ against $-\pi m/F$, $10^{-5}$; $|\re\tau|<10^{-10}$.
\item Symmetric linear and $\tanh$ junctions with massive mirror leads: $|\arg t|<10^{-12}$;
gate clock real; for $\tanh$ profiles the exact $\im\tau_{k_y}$ agrees with the semiclassical
Euclidean proper time $-\int k_y/\kappa\,\dd x$ to 1--2\%.
\item Derivative identities of Proposition~\ref{prop:force} with two masses, $10^{-6}$ (limited
by numerical differentiation).
\item Opaque barriers (Table~\ref{tab:euclid}); runs with $T<10^{-11}$ reach the
double-precision floor and were discarded.
\item Graphene barrier (Table~\ref{tab:graphene}) and lead-term scaling, which decreases
roughly in inverse proportion to the lead doping.
\item Friedmann pulses \eqref{eq:temporal}: complex sphere $10^{-15}$; norms of
Proposition~\ref{prop:compact} and orthogonality, $10^{-15}$; clocks against finite differences,
five digits; eighty random pulses for Corollary~\ref{cor:light}(ii).
\item Shear and conformal pulses for four-spinors: sudden overlap $\sin^2(\Theta/2)$ exact;
small-strain formulas, three to four digits; Proposition~\ref{prop:clifford} pointwise,
$10^{-14}$; the Fierz identity on random spinors, $10^{-15}$; spin holonomy against the spherical
area, five digits.
\item Rindler and Milne wedges: $|B/A|$ against $e^{-\pi E/\kappa}$ for $0.1\le E\le1$ and
$0.3\le m\le3$, better than $0.1\%$; exterior clocks against finite differences, $10^{-6}$.
\item Schwarzschild greybody factors for the lowest Dirac partial waves, averaged over the
position of the outer cutoff to remove the interference of the long-range tail; the residual
spread is $10^{-6}$ to $6\times10^{-4}$.
\item Theorem~\ref{thm:defect} in a random two-dimensional metric with an accelerated
observer, seven digits; Lemma~\ref{lem:transverse} with a helical observer, six digits;
\eqref{eq:massiveGB}, $2\times10^{-3}$ (area quadrature); \eqref{eq:Tloc} against Tolman and on
constant-curvature surfaces, six digits.
\item Two-dimensional de Sitter with an electric field: direct integration of the mode
equation against \eqref{eq:dSpair}, six digits, and \eqref{eq:massthermal}.
\item Sauter pulses \eqref{eq:temporal}: direct integration against \eqref{eq:Psauter}; norms of
Proposition~\ref{prop:compact} along the evolution, $10^{-10}$ (for $k=0.3$, $m=0.9$,
$\tau_0=1.5$, $|\re v|^2=1.098146=1/|A|^2$); mass responses against \eqref{eq:pulsemass} without
the remainder, ratios $0.99989$, $0.999998$, $1.000000$ and $0.991$ for
$(\tau_0,k,m)=(1.5,0.8,1)$, $(2,-1.3,1.4)$, $(3,2,1.5)$ and $(1,0.5,0.6)$; the last case has the
largest remainder $\epsilon_t$.
\item Sauter junctions with transfer matrices against \eqref{eq:Tsauter} and
\eqref{eq:junctionmass}; exponents for $F=1$, $m=1.6$ at $\gamma=0.3$, $0.6$, $0.9$:
$-\ln T/(\pi m^2/F)=1.0236$, $1.1111$, $1.3929$ and $-\ln P/(\pi m^2/F)=0.9785$, $0.9233$, $0.8527$,
against $2/(1+\sqrt{1\mp\gamma^2})$.
\item Gaussian pulses and junctions (Table~\ref{tab:circ}).
\item Constant field in the no-pair channel: $\re\tau_\w$ against the classical proper time and
$\im\tau_\w$ against $(\pi m/F)P/(1-P)$ (Section~\ref{sec:pulse}).
\item Double passage: fringe spacing in $m$ against $\pi/\Delta\tau$, $2\%$ (Section~\ref{sec:pulse}).
\item Clifford readouts: Proposition~\ref{prop:clifford}, identity \eqref{eq:twistedfierz} and
Proposition~\ref{prop:fluxclifford} on random four-spinors, $10^{-15}$ to $10^{-12}$.
\item Theorem~\ref{thm:planes} and the covariant densities for eight random strong drives in
$\R^5$, $10^{-13}$; Proposition~\ref{prop:manybody} from Slater determinants for six drives,
$10^{-15}$; Proposition~\ref{prop:stokes} and the anisotropic examples as tabulated in
Section~\ref{sec:planes}.
\item Theorem~\ref{thm:hypplanes} by integration of \eqref{eq:strat} for nine random stratified
backgrounds, $8.5\times10^{-12}$; the covariant form of $P_LQP_L$, $2\times10^{-16}$.
\item Theorem~\ref{thm:planar}: rotation angle constant to $5\times10^{-12}$ over widths from
$0.02/m$ to $20/m$; Corollary~\ref{cor:magnetostatic} against Thomas--BMT, $10^{-12}$, with transmission down to $0.499$;
\eqref{eq:anomsharp} against matching, $10^{-9}$; \eqref{eq:anomkernel} against finite
differences, six digits.
\item Proposition~\ref{prop:affine} against the Thomas--BMT generator for $g=0,2,3$; Corollary~\ref{cor:spinsplit} as stated there;
Proposition~\ref{prop:geodetic} for Schwarzschild orbits at $r=4,6,10,50M$ and for metrics with
$f\neq h$, ten digits; Corollary~\ref{cor:kepler} for Kerr orbits as stated in Section~\ref{sec:spin}; Proposition~\ref{prop:h4}
for eight loops, six digits.
\item Section~\ref{sec:nosym}: the rank certificate of Theorem~\ref{thm:tidal} is an exact
integer determinant; the Fourier check of Corollary~\ref{cor:massnonmono} is as stated there.
\item Section~\ref{sec:limits}: the table of Proposition~\ref{prop:clockpulse} by quadrature and by
integration of the Bloch equations.
\end{itemize}

\bibliographystyle{unsrt}
\bibliography{MS_Sphere_Merged}

\section*{Statement on the Use of Generative AI}

This book grew out of repeated discussions with OpenAI's GPT models and Anthropic's Claude. I used both systems to explore ideas, develop and check arguments and calculations, and draft and revise the text. I take responsibility for the final manuscript. Despite repeated checks, errors may remain in the reasoning, calculations, or references.
\par\medskip\noindent\href{mailto:hanmingyang100@gmail.com}{\nolinkurl{hanmingyang100@gmail.com}}
\end{document}